\documentclass[preprint,10pt,a4paper]{elsarticle}
\biboptions{numbers,sort&compress}

\usepackage[utf8]{inputenc}
\usepackage[T1]{fontenc}
\usepackage{amssymb}
\usepackage{amsthm}
\usepackage{graphicx}
\usepackage{subcaption}
\usepackage{amsmath}
\usepackage{amsfonts}
\usepackage{caption}
\usepackage{microtype}
\usepackage{csquotes}
\usepackage{xcolor}
\usepackage{float}
\usepackage{hyperref}
\usepackage{tikz}
\usepackage{amsmath,amssymb}
\usetikzlibrary{arrows.meta,backgrounds,shapes.geometric,fit,positioning,calc,decorations.pathreplacing}
\usepackage{cleveref}
\usepackage{color}
\usepackage{mathrsfs} 
\usepackage{microtype}
\usepackage{algorithm}
\usepackage{algpseudocode}
\usepackage{pdflscape}
\usepackage[margin=2.1cm]{geometry}
\usepackage{nomencl}
\makenomenclature
\usepackage{framed}
\usepackage{multicol}
\usepackage{booktabs}
\usepackage{lineno}
\usepackage{comment}
\usepackage{placeins}
\usepackage{adjustbox}
\usepackage{url}

\renewcommand*\nompreamble{\begin{multicols}{2}}
	\renewcommand*\nompostamble{\end{multicols}}

\renewcommand\nomgroup[1]{%
	\item[\bfseries
	\ifstrequal{#1}{A}{Constants and parameters}{%
		\ifstrequal{#1}{B}{State variables}{%
			\ifstrequal{#1}{C}{Superscripts}{
				\ifstrequal{#1}{D}{Acronyms}{}}}}%
	]}

\theoremstyle{remark}
\newtheorem{remark}{Remark}

\newcommand{\begeq}{\begin{equation}\begin{gathered}}
\newcommand{\eqend}{\end{gathered}\end{equation}}
\newcommand{\begal}{\begin{equation}\begin{aligned}}
\newcommand{\alend}{\end{aligned}\end{equation}}

\newcommand{\p}{\partial}
\newcommand{\pd}[2]{\frac{\p #1}{\p #2}}

\begin{document}
	
	\begin{frontmatter}

		\title{Curvature- and stabilization-informed neural mesh
adaptation for finite element formulations}

        \author[ABU,UU]{S\"uleyman Cengizci\corref{cor1}}
        \cortext[cor1]{Corresponding author}
        \ead{suleyman.cengizci@antalya.edu.tr}

        \author[UU]{B. Emek Abali}
        \ead{b.emek.abali@angstrom.uu.se}

        \address[ABU]{Department of Computer Technologies,
Antalya Bilim University, Antalya 07190, Turkey}

        \address[UU]{Division of Applied Mechanics,
Uppsala University, Box 524, 751 20, Uppsala, Sweden}

\begin{abstract}
Numerical simulation of convection-dominated problems is computationally costly, especially problems with sharp gradients may necessitate mesh adaptation. We propose stabilization terms to be added as a metric to neural mesh-adaptation framework that relocates existing mesh vertices using a pretrained Universal Mesh Movement Network (UM2N). The adaptation indicators combine recovered solution curvature with shock-capturing activity for transport problems and with stabilization-weighted momentum and incompressibility residuals for incompressible flows. The network is employed without retraining or fine-tuning, preserving mesh connectivity and the number of degrees of freedom. By using the curvature and stabilization terms, we demonstrate a significant increase in the accuracy with the same degrees of freedom that is assessed on four two-dimensional benchmarks: stationary convection-diffusion, transient viscous Burgers flow, stationary incompressible flow, and unsteady flow past a circular cylinder. For the two transport problems, mesh movement reduces the stationary and final-time global root-mean-square errors (RMSEs) of the Streamline-Upwind/Petrov--Galerkin (SUPG) solutions by 62.1\% and 57.8\%, respectively. For the Burgers problem, periodic online adaptation reduces the space-time RMSE of the standard Galerkin and SUPG solutions by 35.8\% and 30.3\%, respectively. For stationary incompressible flow, hybrid adaptation reduces the velocity and pressure RMSE values by 28.1\% and 4.3\%, respectively, and the discrete continuity residual norm by 30.9\%. For cylinder flow, final-time-informed adaptation reduces the relative error in the maximum surface-based drag coefficient from 2.248\% to 0.035\%, whereas online adaptation improves the lift and temporal continuity-residual measures. Sensitivity and ablation studies examine individual indicator contributions and the trade-off between solution accuracy and mesh quality. Comparisons with classical Monge--Amp\`ere (MA) mesh adaptation assess accuracy, mesh quality, robustness, and computational cost. Memory-efficient GPU inference and mesh-topology reuse reduce adaptation costs, with controlled experiments showing 24--34-fold inference speedups over the original CPU implementation. Stabilization-related quantities provide useful adaptation signals, although the benefits of neural mesh redistribution depend on the underlying formulation, adaptation strategy, and quantity of interest.
\end{abstract}

    
\end{frontmatter}

\section{Introduction}
\label{sec:introduction}
Convection-dominated transport phenomena arise in a broad range of scientific and engineering applications, including fluid dynamics, heat and mass transfer, reactive transport, and environmental and biological flows. Their numerical approximation remains challenging because small diffusion relative to convection may result in thin boundary and/or interior layers, propagating fronts, and other localized structures that may not be sufficiently resolved on computationally affordable meshes. The standard Galerkin finite element method (GFEM) is particularly susceptible to spurious oscillations under such conditions, motivating the development of stabilized formulations that introduce additional numerical control in convection-dominated regions~\cite{Hughes89a, Franca1992, Hughes1995, Hughes2004, gravemeier2006variational}. Among these approaches, the Streamline-Upwind/Petrov--Galerkin (SUPG)~\cite{Hughes79a,Brooks82a, Tezduyar82a, Tezduyar83a, Hughes84a} method is one of the most widely used stabilized finite element formulations for convection-dominated problems even in multiphysics \cite{bauer2012stabilized}. The underlying idea is to supplement the GFEM formulation with residual-based stabilization acting primarily along the streamline direction. Related developments have extended this framework to incompressible flow computations by combining SUPG with Pressure-Stabilizing/Petrov--Galerkin (PSPG) and least-squares on the incompressibility constraint (LSIC)~\cite{Tezduyar91b, Tezduyar91c, Tezduyar00a}. For brevity, the combined SUPG/PSPG/LSIC formulation is hereafter referred to as SUPS (Streamline-Upwind/Pressure-Stabilizing), following the terminology introduced in~\cite{Takizawa2011}.

Although SUPG stabilization is effective in suppressing convection-driven oscillations, localized over- and undershoots may persist in the vicinity of sharp solution layers. This limitation has motivated the development of discontinuity- or shock-capturing (SC) operators that provide additional numerical stabilization selectively in regions of rapid solution variation~\cite{bazilevs_yzb_2007,john2006,john2008}. The YZ$\beta$ shock-capturing technique~\cite{Tezduyar04o,Tezduyar05d} constitutes one such approach and was developed for both compressible-flow and scalar-transport settings. Its combination with SUPG (hereafter referred to as SUPG-YZ$\beta$) has been investigated for several convection-dominated problems~\cite{Cengizci2024time,  Cengizci2024_mhd, Cengizci2024_heston, Cengizci2024_3d, Cengizci2026} and the references therein. Despite these developments, stabilization and shock-capturing formulations cannot fully compensate for insufficient spatial resolution. A stable discrete solution may still provide a diffuse or under-resolved representation of the physical layer if the available mesh is locally  coarse (see, e.g.,~\cite{Fries2004,John2008b,Knobloch2019,Barrenechea2022}).

Higher resolution is needed in the mesh for resolving sharp gradient and there exists mesh adaptation techniques offering a redistribution of computational resources according to certain metrics related to the solution itself. Adaptive strategies may alter the local mesh resolution through refinement and coarsening of the elements ($h$-adaptation), modify the interpolation order of the shape functions ($p$-adaptation), or relocate existing mesh vertices while preserving the mesh connectivity ($r$-adaptation)~\cite{Huang2011}. In particular, $r$-adaptation preserves the mesh
connectivity and the number of degrees of freedom,
allowing the existing matrix sparsity pattern to be
retained. The effectiveness of such methods depends critically on the information used to guide the mesh movement. Classical adaptive methods commonly employ error estimators, solution gradients, recovered derivatives, Hessian information, or metric-based descriptions of the desired mesh density. Hessian-based approaches are particularly useful for solutions with localized sharp features, since second-derivative information provides a natural measure of solution curvature. Metric-based adaptation further permits local mesh size and anisotropy to be related to interpolation or discretization errors~\cite{Huang2011,Fidkowski2021}. For moving-mesh methods, monitor functions provide an analogous description of the desired spatial distribution of mesh resolution. Optimal-transport-based formulations, including approaches based on Monge--Amp\`ere (MA) equations, may then be used to construct a mapping from an initial computational mesh onto an adapted physical mesh~\cite{Budd2009,McRae2018}. Solving the associated nonlinear auxiliary problem, however, introduces additional computational overhead, particularly when mesh adaptation is performed repeatedly such as in every time step in a transient problem~\cite{Zhang2024UM2N}.

Machine learning technology may provide a solution in this regard since this technique (once weights are set) is faster than solving an equation numerically. Existing approaches have investigated learned mesh-density fields, data-driven error indicators and metrics, reinforcement-learning strategies for adaptive refinement, and direct neural manipulation of mesh coordinates~\cite{Fidkowski2021,Foucart2023}. Graph-based representations are well-suited for mesh adaptation because a finite element mesh has the same structure as a graph, with vertices and edges encoding its geometric connectivity. This observation has led to graph-neural-network-based approaches for both mesh-based physical simulation and adaptive mesh manipulation~\cite{Pfaff2021,SongM2N2022}. For $r$-adaptation, Song et al. introduced the Mesh Movement Network (M2N)~\cite{SongM2N2022} based on graph-based learning to predict mesh movement. Zhang et al. subsequently proposed the Universal Mesh Movement Network (UM2N)~\cite{Zhang2024UM2N}, a two-stage architecture that combines a graph transformer encoder with a Graph Attention Network (GAT)-based decoder~\cite{GraphAt}. UM2N is trained using PDE-independent generic fields and Monge--Amp\`ere-generated reference meshes, thereby decoupling the training procedure from any particular underlying problem. Once trained, the network is applied in a zero-shot manner for arbitrary partial differential equations (PDEs), mesh sizes, and boundary conditions. This property makes UM2N particularly useful as a non-intrusive mesh-movement operator that may be coupled with existing numerical solvers. More recently, Wang et al.~\cite{Wang2025UGM2N} introduced the Unsupervised and Generalizable Mesh Movement Network (UGM2N), which employs local node-patch representations and an M-Uniform loss function to promote mesh equidistribution without requiring pre-adapted reference meshes during training. 

In convection-dominated problems, spurious oscillations associated with under-resolved sharp layers may contaminate solution-derived adaptation indicators, particularly those based on recovered derivatives. Stabilization and shock-capturing mechanisms alleviate this problem by improving the quality of the discrete solution from which the indicators are constructed. Moreover, the stabilization-related quantities themselves may serve as local indicators for mesh adaptation. Machine-learning tools have increasingly been used to augment rather than replace numerical discretizations. For example, the Physics-Informed Neural Network-Augmented SUPG with Shock-Capturing (PASSC) framework~\cite{cengizci_pinn, cengizci2026_pinns_time} employs physics-informed neural networks (PINNs)~\cite{Raissi2019} to enhance stabilized finite element solutions.  In this work, we exploit the local information available from stabilized finite element computations for a different purpose: to guide neural mesh movement. In SUPG-YZ$\beta$ computations, the shock-capturing parameter provides information associated with the local residual and under-resolved solution features. Similarly, in SUPS computations, the PSPG- and LSIC-related quantities provide information associated with the discrete momentum and incompressibility residuals, respectively. These quantities are conventionally employed within stabilized finite element formulations to control numerical instabilities and enforce discrete constraints. 

We propose a curvature- and stabilization-informed neural mesh-adaptation framework in which recovered solution curvature and local stabilization-related quantities are combined to form a hybrid adaptation indicator. Rather than training a neural network to approximate the solution of the governing PDE, we retain the finite element method as the physical solver and employ a pretrained UM2N model exclusively for $r$-adaptation. For the transport problems, the stabilization-informed contribution is derived from the YZ$\beta$ shock-capturing parameter, whereas for incompressible-flow problems, it is constructed from PSPG- and LSIC-related quantities. When a stabilization term is not included in the discrete formulation, the corresponding indicator is evaluated a posteriori and used solely for mesh adaptation. The adaptation indicators are constructed from the discrete solution, and the same finite element formulation is retained after mesh movement. For time-dependent problems, we consider a single mesh redistribution based on either the final-time solution or temporally aggregated information collected from multiple time levels. We also investigate periodic (online) mesh movement at every $k$ time step during the transient computation and examine the effect of these adaptation strategies on solution accuracy and computational cost. The same pretrained UM2N model is employed for all benchmark problems without retraining or fine-tuning. 

The roles of the curvature- and stabilization-informed contributions are examined through sensitivity and ablation studies, with particular attention to the trade-off between solution accuracy and mesh quality. Comparisons with classical Monge--Amp\`ere mesh adaptation are performed to assess solution accuracy, mesh quality, robustness, and computational cost. Computational efficiency is further investigated through memory-efficient GPU inference and mesh-topology reuse. In order to facilitate reproducibility, the mathematical definitions and numerical specifications of the four benchmark problems are documented in a companion GitHub repository, as detailed in Section~\ref{sec:implementation}.

The remainder of the paper is organized as follows. Section~\ref{sec:fem} presents the governing equations and stabilized finite element formulations. Section~\ref{sec:framework} introduces the curvature- and stabilization-informed neural mesh-adaptation framework, including the pretrained UM2N model and the proposed adaptation indicators. Section~\ref{sec:computational} describes the computational setup and assessment measures. Numerical results for the considered benchmark problems are presented in Section~\ref{sec:numerical}, followed by the main conclusions and outlook in Section~\ref{sec:conclusions}.

\section{Model problems and stabilized finite element formulations}
\label{sec:fem}
This section presents the governing equations and the stabilized finite
element formulations employed throughout the study. The
convection-dominated transport problems and their SUPG-YZ$\beta$
discretization are described in
Sections~\ref{sec:scalar_problem}--\ref{sec:supg_yzb}, while the incompressible Navier--Stokes equations and the
associated SUPS formulation are presented in
Sections~\ref{sec:ns}--\ref{sec:supg_pspg_lsic}. The stabilization
mechanisms introduced in these formulations also provide the local
information used to construct the stabilization-informed mesh-adaptation
indicators described in Section~\ref{sec:framework}.

\subsection{Convection-dominated transport}
\label{sec:scalar_problem}

Let $\Omega\subset\mathbb{R}^{n_\mathrm{sd}}$, $n_\mathrm{sd}\in\{2,3\}$, be a
bounded domain with boundary
$\partial\Omega=\Gamma_D\cup\Gamma_N$, where $n_\mathrm{sd}$ denotes
the number of spatial dimensions and
$\Gamma_D\cap\Gamma_N=\emptyset$. The subscripts $D$ and
$N$ indicate the portions of the boundary on which Dirichlet-
and Neumann-type boundary data are prescribed, respectively. As a model convection-dominated transport problem, we first consider the transient scalar convection-diffusion equation
\begin{equation}
	\frac{\partial u}{\partial t}
	-\varepsilon\Delta u
	+\mathbf{b}\cdot\nabla u
	=f
	\qquad \text{in } \Omega\times(0,t_\mathrm{f}],
	\label{eq:scalar_strong}
\end{equation}
subject to
\begal
	u &= u_D
	&& \text{on } \Gamma_D\times(0,t_\mathrm{f}],
	\\
	\varepsilon\nabla u\cdot\mathbf{n} &= g_N
	&& \text{on } \Gamma_N\times(0,t_\mathrm{f}],
	\\
	u(\mathbf{x},0) &= u_0(\mathbf{x})
	&& \text{in } \Omega,
	\label{eq:scalar_initial}
\alend
where $\varepsilon>0$ is the diffusion coefficient, $\mathbf{b}$ is the
prescribed velocity, $f$ is the source term, $u_D$ and $g_N$
denote the prescribed Dirichlet- and Neumann-type boundary data,
respectively, $u_0$ is the prescribed initial condition, $t_\mathrm{f}$ is the final simulation time, and $\mathbf{n}$
denotes the outward unit normal vector on $\partial\Omega$. The
corresponding stationary problem is obtained by omitting the
time-derivative term in Eq.~\eqref{eq:scalar_strong} and the initial condition given in Eq.~\eqref{eq:scalar_initial}.

\subsection{SUPG-YZ$\beta$ formulation}
\label{sec:supg_yzb}
For the convection-dominated problem given by Eq.~\eqref{eq:scalar_strong}, let $\mathcal{T}_h$ denote a conforming finite element partition of the spatial computational domain $\Omega$. Associated with $\mathcal{T}_h$, we define the scalar trial and
test spaces as
\begal
	S^h
	&=
	\left\{
	u^h \in H^1(\Omega):
	\left.u^h\right|_K \in \mathbb{P}_1(K)
	\ \forall K\in\mathcal{T}_h,\;
	u^h \doteq u_D^h \text{ on }\Gamma_D
	\right\},
	\\
	V^h
	&=
	\left\{
	w^h \in H^1(\Omega):
	\left.w^h\right|_K \in \mathbb{P}_1(K)
	\ \forall K\in\mathcal{T}_h,\;
	w^h \doteq 0 \text{ on }\Gamma_D
	\right\},
	\label{eq:scalar_test_space}
\alend
where $\mathbb{P}_1(K)$ denotes the space of first-order polynomials on
element $K$, $u_D^h$ denotes the finite element interpolation of the
prescribed Dirichlet data $u_D$, and the symbol $\doteq$ indicates
equality in the finite element interpolation sense. The semi-discrete SUPG-YZ$\beta$ formulation of the
convection-dominated scalar transport problem is stated as follows:
find \(u^h \in S^h\) such that, for all \(w^h \in V^h\),
\begin{align}
    &
    \int_{\Omega}
    w^h
    \frac{\partial u^h}{\partial t}
    \,\mathrm{d}\Omega
    +
    \int_{\Omega}
    w^h\,
    \mathbf{b}\cdot\nabla u^h
    \,\mathrm{d}\Omega
    +
    \int_{\Omega}
    \varepsilon\,
    \nabla w^h\cdot\nabla u^h
    \,\mathrm{d}\Omega
    -
    \int_{\Omega}
    w^h f
    \,\mathrm{d}\Omega
    -
    \int_{\Gamma_N}
    w^h g_N
    \,\mathrm{d}\Gamma
    \nonumber\\
    &\quad
    +
    \int_{\Omega}
    \tau_{\mathrm{SUPG}}\,
    \mathbf{b}\cdot\nabla w^h\,
    R^h
    \,\mathrm{d}\Omega
    +
    \int_{\Omega}
    \nu_{\mathrm{SHOC}}\,
    \nabla w^h\cdot\nabla u^h
    \,\mathrm{d}\Omega
    =0,
    \label{eq:supg_yzb}
\end{align}
where $\mathrm{d}\Omega$ and $\mathrm{d}\Gamma$ denote the domain and boundary integration measures, respectively. The stabilization parameters and the discrete strong residual are evaluated element-wise, although these contributions are expressed as integrals over the entire computational domain. In Eq.~\eqref{eq:supg_yzb},
\begin{equation}
    R^h
    =
    \frac{\partial u^h}{\partial t}
    +
    \mathbf{b}\cdot\nabla u^h
    -
    \varepsilon\Delta u^h
    -
    f
    \label{eq:scalar_residual}
\end{equation}
is the strong residual of the scalar transport equation,
\(\tau_{\mathrm{SUPG}}\) denotes the element-wise SUPG stabilization
parameter, and \(\nu_{\mathrm{SHOC}}\) denotes the shock-capturing
parameter associated with the YZ$\beta$ mechanism. The standard Galerkin formulation is recovered by omitting
both the SUPG and YZ$\beta$ contributions in
Eq.~\eqref{eq:supg_yzb}, whereas the SUPG formulation is
obtained by omitting only the YZ$\beta$ contribution.
The same finite element trial and test spaces are employed
for all three formulations. The SUPG parameter $\tau_\text{SUPG}$ is defined following
\cite{Shakib88, Tezduyar91c}:
\begin{equation}
	\tau_{\mathrm{SUPG}}
	=
	\left[
	\left(\frac{2}{\varDelta t}\right)^2
	+
	\left(\frac{2\|\mathbf{b}\|}{h_K}\right)^2
	+
	\left(\frac{4\varepsilon}{h_K^2}\right)^2
	\right]^{-1/2},
	\label{eq:tau_supg_transient}
\end{equation}
for transient problems, where $\varDelta t$ denotes the time-step size and
$h_K$ denotes the characteristic element length associated with element
$K$, taken as the element diameter in the present study. In simpler words, $\tau_{\mathrm{SUPG}}$ converges zero as $h_K$ gets smaller. Where a large $\tau_{\mathrm{SUPG}}$ is observed, mesh may need an adaptation. For stationary
problems, the temporal contribution is omitted, yielding
\begin{equation}
	\tau_{\mathrm{SUPG}}
	=
	\left[
	\left(\frac{2\|\mathbf{b}\|}{h_K}\right)^2
	+
	\left(\frac{4\varepsilon}{h_K^2}\right)^2
	\right]^{-1/2}.
	\label{eq:tau_supg_stationary}
\end{equation}
The YZ$\beta$ operator introduces additional numerical control
in regions containing under-resolved sharp solution
features. Following the residual-based scalar formulation,
the element-wise shock-capturing parameter can be defined
as~\cite{Tezduyar05d,bazilevs_yzb_2007}
\begin{equation}
    \nu_{\mathrm{SHOC}}
    =
    \left|\frac{\text{Z}}{\text{Y}}\right|
    \left(
        \frac{\|\nabla u^h\|^2}{\text{Y}^2}
    \right)^{\frac{\beta}{2}-1}
    \left(
        \frac{h_{\mathrm{SHOC}}}{2}
    \right)^\beta,
    \label{eq:nu_shoc}
\end{equation}
where
\begin{equation}
	\text{Y}=u_{\mathrm{ref}},
	\qquad
	\text{Z}=R^h,
	\label{eq:yzbeta_YZ}
\end{equation}
and
\begin{equation}
	h_{\mathrm{SHOC}}
	=
	2
	\left(
	\sum_{a=1}^{n_{\mathrm{shl}}}
	\left|
	\mathbf{j}\cdot\nabla N_a
	\right|
	\right)^{-1},
	\qquad
	\mathbf{j}
	=
	\frac{\nabla u^h}{\|\nabla u^h\|}.
	\label{eq:h_shoc}
\end{equation}
Here, $N_a$ denotes an element basis (shape) function,
$n_{\mathrm{shl}}$ is the number of element basis functions
($n_{\mathrm{shl}}=3$ for the linear triangular elements
used in this study), Y provides a positive reference scale
for the transported scalar, and $h_{\mathrm{SHOC}}$ represents
an element length scale measured in the direction of the
discrete solution gradient. The sharpness parameter $\beta$ controls
the character of the added shock-capturing diffusion. The conventional
choices $\beta=1$ and $\beta=2$ correspond to smoother and sharper layer
representations, respectively. A compromise between $\beta=1$ and $\beta=2$ is
also possible and can be defined as an averaged expression~\cite{Tezduyar05f}.
The residual-based definition
$\text{Z}=R^h$, which is introduced in~\cite{bazilevs_yzb_2007}, ensures that the shock-capturing parameter is driven by the
local residual of the governing equation. For stationary problems,
Eq.~\eqref{eq:scalar_residual} reduces to
\begin{equation}
	R^h
	=
	\mathbf{b}\cdot\nabla u^h
    -\varepsilon\Delta u^h
	-f.
	\label{eq:scalar_residual_stationary}
\end{equation}
In addition to its role in the stabilized finite element formulation,
the resulting shock-capturing activity provides local information for
the stabilization-informed mesh-adaptation indicator introduced in
Section~\ref{sec:framework}.

\begin{remark}
The reference value $u_{\mathrm{ref}}$ is selected as a positive
characteristic scale representative of the expected range of the
solution. When estimates of the minimum and maximum solution values
are available and their average is nonzero, a convenient choice can be
\begeq
    u_{\mathrm{ref}}
    =
    \left|\frac{u_{\max}+u_{\min}}{2}\right|.
\eqend
Otherwise, an alternative positive characteristic scale should be used.
For time-dependent problems, the initial condition may alternatively
be used to define an appropriate reference scale.
The particular value of $u_{\mathrm{ref}}$ is problem dependent
and is specified for each numerical example where necessary.
The midpoint choice is only a convenient characteristic scaling
and is not required by the formulation.
\end{remark}
\begin{remark}
Different definitions of Z can be employed in the YZ$\beta$
shock-capturing operator. In particular, both advection-based
and residual-based forms have been investigated by
Bazilevs et al.~\cite{bazilevs_yzb_2007}.
Here, we adopt the residual-based definition $\text{Z}=R^h$.
Since the element-wise Laplacian vanishes for the linear
triangular elements employed in this study, this definition
reduces to the advection-based form for stationary problems
without a source term, whereas the time-derivative
contribution is retained for transient problems.
\end{remark}
\begin{remark}
	Following our previous stabilized finite element computations (see, for example, \cite{cengizci_pinn, cengizci2026_pinns_time}), we set
	$\beta=2$ and approximate the shock-capturing length scale by the
	characteristic element size $h_{\rm SHOC}=h_K$.
The choice \(\beta=2\) is suitable for problems involving steep solution
gradients, while replacing the direction-dependent shock-capturing length
scale with \(h_K\) simplifies the implementation and avoids additional
geometric computations. This simplified choice has provided stable and
accurate results in our previous computations. With these
selections, the shock-capturing parameter reduces to
\[
\nu_{\mathrm{SHOC}}
=
\frac{|\text{Y}^{-1}\text{Z}|h_K^2}{4}.
\]
\end{remark}

\subsection{Incompressible viscous fluid flow}
\label{sec:ns}
Let $\Omega\subset\mathbb{R}^{n_\mathrm{sd}}$, $n_\mathrm{sd}\in\{2,3\}$, denote the flow
domain with boundary $\partial\Omega$. With the Navier--Stokes
equations, we model incompressible flow of viscous fluids as
\begal
	\nabla\cdot\mathbf{u}
	&=0
	&&\text{in }\Omega\times(0,t_\mathrm{f}],
	\\
	\rho
	\frac{\partial\mathbf{u}}{\partial t}
	+
	\rho\mathbf{u}\cdot \nabla \mathbf{u}
	-\nabla\cdot\boldsymbol{\sigma}
	&=\rho\mathbf{f}
	&&\text{in }\Omega\times(0,t_\mathrm{f}],
	\label{eq:ns_momentum}
\alend
where $\mathbf{u}$ and $p$ denote the velocity and pressure,
respectively; $\rho$ is the fluid density, and $\mathbf{f}$ is the body
force per unit mass. For a Newtonian fluid, the Cauchy stress tensor is
given by
\begin{equation}
	\boldsymbol{\sigma}
	=
	-p\mathbf{I}
	+
	2\rho\nu\boldsymbol{\epsilon}(\mathbf{u}),
	\qquad
	\boldsymbol{\epsilon}(\mathbf{u})
	=
	\frac{1}{2}
	\left(
	\nabla\mathbf{u}
	+
	\nabla\mathbf{u}^{T}
	\right),
	\label{eq:ns_stress}
\end{equation}
with $\nu$ denoting the kinematic viscosity, where $\mathbf{I}$ is the identity tensor. The boundary conditions are represented generally as
\begal
	\mathbf{u} &= \mathbf{g}
	&&\text{on }\Gamma_D\times(0,t_\mathrm{f}],\\
	\boldsymbol{\sigma}\cdot\mathbf{n} &= \mathbf{h}
	&&\text{on }\Gamma_N\times(0,t_\mathrm{f}],
\alend
where $\partial\Omega=\Gamma_D\cup\Gamma_N$. For transient problems,
the system is supplemented by the initial condition
\begin{equation}
	\mathbf{u}(\mathbf{x},0)=\mathbf{u}_0(\mathbf{x}).
	\label{eq:ns_initial}
\end{equation}
The steady form is obtained by omitting the time-derivative term in
Eq.~\eqref{eq:ns_momentum}.

\subsection{SUPS formulation}
\label{sec:supg_pspg_lsic}

For the Navier--Stokes equations of incompressible flows defined by Eq.~\eqref{eq:ns_momentum}, let $\mathcal{T}_h$ denote a conforming finite element partition of
$\Omega$. Associated with $\mathcal{T}_h$, we define the finite-dimensional
velocity trial and test spaces and the pressure space as
\begal
	\mathbf{S}^h
	&=
	\left\{
	\mathbf{u}^h\in[H^1(\Omega)]^{n_\mathrm{sd}}:
	\left.\mathbf{u}^h\right|_K
	\in[\mathbb{P}_1(K)]^{n_\mathrm{sd}}
	\ \forall K\in\mathcal{T}_h,\;
	\mathbf{u}^h \doteq \mathbf{g}^h
	\ \text{on }\Gamma_D
	\right\},
	\\
	\mathbf{V}^h
	&=
	\left\{
	\mathbf{w}^h\in[H^1(\Omega)]^{n_\mathrm{sd}}:
	\left.\mathbf{w}^h\right|_K
	\in[\mathbb{P}_1(K)]^{n_\mathrm{sd}}
	\ \forall K\in\mathcal{T}_h,\;
	\mathbf{w}^h \doteq \mathbf{0}
	\ \text{on }\Gamma_D
	\right\},
	\\
	Q^h
	&=
	\left\{
	q^h\in H^1(\Omega):
	\left.q^h\right|_K\in\mathbb{P}_1(K)
	\ \forall K\in\mathcal{T}_h
	\right\}.
\alend
Here, $\mathbf{g}^h$ denotes the finite element interpolation of the
prescribed velocity data $\mathbf{g}$ on $\Gamma_D$, and the symbol
$\doteq$ denotes equality in the finite element interpolation sense.  The stabilized finite element formulation employed for the incompressible
flow problems combines the SUPG, PSPG, and LSIC terms. Following~\cite{Tezduyar91c},
the semi-discrete problem is to find
$(\mathbf{u}^h,p^h)\in\mathbf{S}^h\times Q^h$ such that, for all
$(\mathbf{w}^h,q^h)\in\mathbf{V}^h\times Q^h$,
\begal
    &
    \int_{\Omega}
    \mathbf{w}^h\cdot
    \rho\frac{\partial\mathbf{u}^h}{\partial t}
    \,\mathrm{d}\Omega
    +
    \int_{\Omega}
    \mathbf{w}^h\cdot
    \rho(\mathbf{u}^h\cdot\nabla)\mathbf{u}^h
    \,\mathrm{d}\Omega
    \\
    &\quad
    +
    \int_{\Omega}
    \boldsymbol{\epsilon}(\mathbf{w}^h)
    :
    2\rho\nu\boldsymbol{\epsilon}(\mathbf{u}^h)
    \,\mathrm{d}\Omega
    -
    \int_{\Omega}
    p^h\,\nabla\cdot\mathbf{w}^h
    \,\mathrm{d}\Omega
    \\
    &\quad
    -
    \int_{\Omega}
    \rho\mathbf{f}\cdot\mathbf{w}^h
    \,\mathrm{d}\Omega
    -
    \int_{\Gamma_N}
    \mathbf{h}\cdot\mathbf{w}^h
    \,\mathrm{d}\Gamma
    +
    \int_{\Omega}
    q^h\,\nabla\cdot\mathbf{u}^h
    \,\mathrm{d}\Omega
    \\
    &\quad
    +
    \int_{\Omega}
    \tau_{\mathrm{SUPG}}\,
    (\mathbf{u}^h\cdot\nabla)\mathbf{w}^h
    \cdot
    \mathbf{R}^{M,h}
    \,\mathrm{d}\Omega
    \\
    &\quad
    +
    \int_{\Omega}
    \frac{\tau_{\mathrm{PSPG}}}{\rho}\,
    \nabla q^h\cdot
    \mathbf{R}^{M,h}
    \,\mathrm{d}\Omega
    \\
    &\quad
    +
    \int_{\Omega}
    \tau_{\mathrm{LSIC}}\,
    \rho\,
    (\nabla\cdot\mathbf{w}^h)
    (\nabla\cdot\mathbf{u}^h)
    \,\mathrm{d}\Omega
    =0.
    \label{eq:supg_pspg_lsic}
\alend
Here, the discrete momentum residual is defined as
\begin{equation}
	\mathbf{R}^{M,h}
	=
	\rho
	\frac{\partial\mathbf{u}^h}{\partial t}
	+
	\rho \mathbf{u}^h\cdot \nabla \mathbf{u}^h
	-\nabla\cdot\boldsymbol{\sigma}^h
	-\rho\mathbf{f},
	\label{eq:momentum_residual}
\end{equation}
with
\begin{equation}
	\boldsymbol{\sigma}^h
	=
	-p^h\mathbf{I}
	+
	2\rho\nu\boldsymbol{\epsilon}(\mathbf{u}^h),
	\label{eq:discrete_stress}
\end{equation}
while the discrete incompressibility residual is
\begin{equation}
	R^{C,h}
	=
	\nabla\cdot\mathbf{u}^h.
	\label{eq:continuity_residual}
\end{equation}

The GFEM formulation is obtained by omitting
the SUPG, PSPG, and LSIC contributions in
Eq.~\eqref{eq:supg_pspg_lsic}. The same finite element trial
and test spaces are employed for both the GFEM and
stabilized formulations.
The three stabilization contributions play distinct roles. The SUPG term
provides stabilization primarily along the local flow direction, whereas
the PSPG term stabilizes the velocity--pressure coupling and permits the
use of equal-order velocity--pressure interpolation without satisfying
the classical inf--sup condition. The LSIC term penalizes violations of
the incompressibility constraint through the discrete incompressibility
residual \(R^{C,h}=\nabla\cdot\mathbf{u}^h\). The 
element-wise stabilization parameters are denoted by
\(\tau_{\mathrm{SUPG}}\), \(\tau_{\mathrm{PSPG}}\), and
\(\tau_{\mathrm{LSIC}}\), respectively. Depending on whether the problem
is transient or stationary, the SUPG parameter is evaluated according to
Eq.~\eqref{eq:tau_supg_transient} or
Eq.~\eqref{eq:tau_supg_stationary}, respectively. For the incompressible
Navier--Stokes equations, the local discrete velocity \(\mathbf{u}^h\)
serves as the advective velocity, while the kinematic viscosity, \(\nu\),
is used as the diffusivity in the evaluation of
\(\tau_{\mathrm{SUPG}}\). The PSPG parameter can be defined following Tezduyar et al.~\cite{Tezduyar92c} as
\begin{equation}
    \tau_{\mathrm{PSPG}}
    =
    \frac{h_K^\#}{2U_{\mathrm{ref}}}
    z(\mathrm{Re}_K^\#),
    \label{eq:tau_pspg}
\end{equation}
where
\begin{equation}
    \mathrm{Re}_K^\#
    =
    \frac{U_{\mathrm{ref}}h_K^\#}{2\nu},
    \qquad
    z(\mathrm{Re}_K^\#)
    =
    \min\left(\frac{\mathrm{Re}_K^\#}{3},1\right).
    \label{eq:pspg_reynolds}
\end{equation}
Here, $U_{\mathrm{ref}}>0$ denotes a constant global
characteristic velocity. For the two-dimensional elements
considered in this study, $h_K^\#$ denotes the diameter
of the circle having the same area as element $K$, i.e.,
\begin{equation}
    h_K^\#
    =
    2\sqrt{\frac{|K|}{\pi}},
    \label{eq:h_pspg}
\end{equation}
with $|K|$ denoting the area of element $K$.
Unlike the SUPG parameter, which depends on the local
discrete velocity and the element diameter $h_K$, the PSPG
parameter is based on a global velocity scale and an
area-equivalent element length scale. The same definition
of $\tau_{\mathrm{PSPG}}$ is employed for both stationary
and transient incompressible flow problems. The LSIC  parameter is defined
as~\cite{Tezduyar00a,Tezduyar02a,Cengizci2024c}
\begin{equation}
    \tau_{\mathrm{LSIC}}
    =
    \tau_{\mathrm{SUPG}}
    \Vert\mathbf{u}^h\Vert^2.
    \label{eq:tau_lsic}
\end{equation}
Both element length scales, $h_K$ and $h_K^\#$, are evaluated
on the current mesh geometry, ensuring that the stabilization
parameters account for the changes in element geometry
induced by mesh adaptation. Of particular relevance to the proposed mesh-adaptation
framework are the PSPG and LSIC contributions,
\begin{equation}
    \int_{\Omega}
    \frac{\tau_{\mathrm{PSPG}}}{\rho}
    \nabla q^h\cdot\mathbf{R}^{M,h}
    \,\mathrm{d}\Omega,
    \label{eq:pspg_contribution}
\end{equation}
and
\begin{equation}
    \int_{\Omega}
    \tau_{\mathrm{LSIC}}\,
    \rho\,
    (\nabla\cdot\mathbf{w}^h)
    R^{C,h}
    \,\mathrm{d}\Omega,
    \label{eq:lsic_contribution}
\end{equation}
respectively. Motivated by these contributions, we
introduce the local quantities
\begin{equation}
    \tau_{\mathrm{PSPG}}
    \Vert\mathbf{R}^{M,h}\Vert
    \qquad\text{and}\qquad
    \tau_{\mathrm{LSIC}}\lvert R^{C,h}\rvert,
    \label{eq:pspg_lsic_activities}
\end{equation}
which characterize the weighted momentum and
incompressibility residuals, respectively. These
quantities are subsequently used to construct the
stabilization-informed indicator for the
incompressible-flow problems in
Section~\ref{sec:stabilization_indicator}.

\begin{remark}
    In the GFEM formulation of the incompressible
    Navier--Stokes equations, the discrete velocity and pressure
    spaces must satisfy the Ladyzhenskaya--Babu\v{s}ka--Brezzi
    (LBB), or inf--sup, stability condition
    \cite{babuska_1973,brezzi_1974}.
    A classical inf--sup-stable choice is the
    $\mathbb{P}_2/\mathbb{P}_1$ (Taylor--Hood)
    element pair~\cite{taylor_hood_1973}.
    In this work, however, equal-order
$\mathbb{P}_1/\mathbb{P}_1$ interpolation is deliberately
adopted for the primary incompressible-flow computations. We stress the main objective of reducing the computational cost herein. 
The PSPG stabilization permits the use of such equal-order
spaces while suppressing the associated pressure instability.
The same stabilized formulation and finite element
approximation spaces are employed on both the original
and adapted meshes, allowing the effects of mesh movement
to be assessed without changing the approximation order
or the number of degrees of freedom.
\end{remark}
		
\section{Curvature- and stabilization-informed neural mesh adaptation}
\label{sec:framework}
This section presents the proposed curvature- and
stabilization-informed neural mesh-adaptation framework.
The approach combines finite element computations with
a pretrained UM2N model by constructing monitor functions
from recovered solution curvature and local
stabilization-related quantities.

\subsection{Pretrained UM2N mesh movement}
\label{sec:um2n}

The mesh-movement component of the proposed framework is based on the UM2N of Zhang et al.~\cite{Zhang2024UM2N} that is moving the position of vertices (nodes) by keeping the connectivity. Let $\mathcal{T}_h$ denote the original mesh with
vertex coordinates $\boldsymbol{\xi}$, and let $m$
denote a positive scalar monitor function prescribing
the desired spatial distribution of mesh resolution.
In classical optimal-transport-based mesh movement, the adapted
coordinates $\mathbf{x}$ are sought such that the monitor is approximately
equidistributed over the moved mesh. This condition may be expressed as~\cite{Budd2009, McRae2018}
\begin{equation}
	m(\mathbf{x})\det(\mathbf{J})=\theta_m,
	\label{eq:equidistribution}
\end{equation}
where
$\mathbf{J}=\partial\mathbf{x}/\partial\boldsymbol{\xi}$
is the Jacobian of the mapping from the original to the adapted
coordinates, and $\theta_m$ is a normalization constant. Under an
optimal-transport constraint, the mapping relation is written as~\cite{Budd2009, McRae2018}
\begin{equation}
	\mathbf{x}(\boldsymbol{\xi})
	=
	\boldsymbol{\xi}
	+\frac{\partial \phi(\boldsymbol{\xi}) }{\partial \boldsymbol{\xi} },
	\label{eq:ot_mapping}
\end{equation}
where $\phi=\phi(\boldsymbol{\xi})$ is a scalar mesh potential. Substitution into Eq.~\eqref{eq:equidistribution}
leads to the following Monge--Amp\`ere-type auxiliary
problem for mesh movement:
\begin{equation}
    m\Big(
    	\boldsymbol{\xi}
	+\frac{\partial \phi }{\partial \boldsymbol{\xi} }
    \Big)
    \, 
    \det\Big(
        \mathbf{I}
        +\frac{\partial^2 \phi}{\partial \boldsymbol{\xi} \partial \boldsymbol{\xi}}
    \Big)
    =\theta_m.
    \label{eq:monge_ampere}
\end{equation}
The latter is a highly nonlinear PDE
for the mesh potential $\phi$, whose numerical solution
introduces additional computational costs. UM2N replaces the repeated numerical solution of this
auxiliary mesh-movement problem with a pretrained neural
mapping, without guaranteeing exact equidistribution. Its architecture
consists of a Graph Transformer (GT) encoder and a GAT-based decoder. The encoder processes the original vertex coordinates and monitor values, while the decoder combines the
resulting latent representation with the mesh connectivity to predict the
adapted vertex coordinates. Importantly, UM2N predicts the mesh movement
rather than the solution of the underlying PDE.

The UM2N model is trained independently of a particular governing PDE.
Its training data are generated from generic synthetic fields, from which
monitor functions and corresponding reference moved meshes are obtained.
Consequently, after training, the same network is used with different monitor
functions constructed from different PDE solutions without retraining.
Here, the publicly available pretrained UM2N model~\cite{Zhang2024UM2N} is used
throughout all numerical experiments in a strictly zero-shot setting:
the network parameters are neither retrained nor fine-tuned for any of
the considered benchmark problems. This separation between monitor
construction and mesh movement is central to the present framework.
We do not modify the UM2N architecture or its training procedure.
Instead, the contribution of the present work lies in constructing
monitor functions that combine recovered solution curvature with
local stabilization-related quantities.

\subsection{Hessian-informed monitor}
\label{sec:hessian_indicator}
As a solution-based measure of spatial variation, we first consider a
Hessian-informed indicator constructed from recovered solution.
Since the finite element solutions used for mesh adaptation are continuous piecewise-linear functions, their element-wise second derivatives vanish yet they are needed to form the Hessian. Therefore,
the Hessian can be recovered from the discrete finite element solution using
the Cl\'ement recovery procedure~\cite{Clement1975} or a double projection method introduced  \cite{pain2001tetrahedral}. We use the latter, let $u^h$ denote a scalar finite element field that we want to use as a metric, and let
\begeq
H^h_{ij} = \pd{^2 u^h}{x_i \p x_j}
\eqend
denote its Hessian that we represent by taking the derivative of $u^h$ and then projecting to the same (linear) space and using this projection smoothed by the linear elements we take the second derivative. Indeed, this representation is not exact and tensor character may be lost such that we have a pointwise $n_{\mathrm{sd}}\times n_{\mathrm{sd}}$ matrix. Then the scalar
Hessian-informed indicator is defined as
\begin{equation}
	I_H(\mathbf{x})
	=
	\left\|
	\mathbf{H}^h(u^h)(\mathbf{x})
	\right\|_F^2,
	\label{eq:hessian_indicator}
\end{equation}
where the squared Frobenius norm is
\begin{equation}
	\left\|
	\mathbf{H}^h(u^h)
	\right\|_F^2
	=
	\sum_{i=1}^{n_{\mathrm{sd}}}
	\sum_{j=1}^{n_{\mathrm{sd}}}
	\left[
	\mathbf{H}^h(u^h)
	\right]_{ij}^{\,2}.
	\label{eq:hessian}
\end{equation}
For a vector-valued finite element field
$\mathbf{u}^h$, the recovered Hessian information is combined into a single spatially varying scalar
indicator. In particular, for the two-component velocity fields considered in
\textit{Tests~2--4}, Eq.~\eqref{eq:hessian_indicator} reads
\begin{equation}
    I_H(\mathbf{x})
    =
    \left\|\mathbf{H}^h(u^h)(\mathbf{x})\right\|_F^2
    +
    \left\|\mathbf{H}^h(v^h)(\mathbf{x})\right\|_F^2,
    \label{eq:hessian_indicator_velocity}
\end{equation}
where $u^h$ and $v^h$ denote the two velocity components.
The pressure Hessian is not included in the curvature-informed
indicator. Pressure-related information is instead incorporated
via the stabilization-informed indicator through the
PSPG-weighted momentum residual introduced in
Section~\ref{sec:stabilization_indicator}.

In order to reduce the influence of isolated extreme values, the raw
Hessian-informed indicator is clipped at its $99$th percentile,
computed from the indicator values at the mesh vertices,
and normalized using the procedure described in
Section~\ref{sec:stabilization_indicator}.
For vector-valued fields, this procedure is applied after
combining the component-wise Hessian contributions.
The resulting normalized indicator is denoted by
$\widehat{I}_H(\mathbf{x})$, with
$0\leq\widehat{I}_H(\mathbf{x})\leq1$.
The Hessian-informed monitor is then defined as
\begin{equation}
	m_H(\mathbf{x})
	=
	1
	+
	\alpha
	\left[
	\widehat{I}_H(\mathbf{x})
	\right]^{\tilde{p}},
	\qquad
	\alpha>0,\quad \tilde{p}>0,
	\label{eq:hessian_monitor}
\end{equation}
where $\alpha$ controls the overall monitor amplitude and $\tilde{p}$ controls the
contrast between regions with different levels of curvature activity.

\subsection{Stabilization-informed indicator}
\label{sec:stabilization_indicator}
For convection-dominated transport problems, the
stabilization-informed indicator is constructed from the
YZ$\beta$ shock-capturing parameter introduced in
Section~\ref{sec:supg_yzb}. For a scalar finite element field,
we define
\begin{equation}
	I_{\mathrm{SC}}
	=
	\nu_{\mathrm{SHOC}},
	\label{eq:sc_indicator}
\end{equation}
where $\nu_{\mathrm{SHOC}}$ denotes the local YZ$\beta$
shock-capturing parameter. Here, this parameter is evaluated from the computed finite element solution, regardless of whether the
YZ$\beta$ term is included in the discrete formulation. For the GFEM
and SUPG solutions, the parameter is evaluated a posteriori
and used solely as a mesh-adaptation indicator.
For the SUPG-YZ$\beta$ solution, the same quantity also
appears in the discrete formulation as the shock-capturing
parameter.
For the coupled Burgers equations considered in \textit{Test~2},
the shock-capturing parameters associated with $u^h$ and $v^h$
are evaluated separately and combined into a single scalar
indicator according to
\begin{equation}
	I_{\mathrm{SC}}
	=
	\left(
	\nu_{\mathrm{SHOC},u}^{\,2}
	+
	\nu_{\mathrm{SHOC},v}^{\,2}
	\right)^{1/2}.
	\label{eq:sc_indicator_vector}
\end{equation}
For transient transport problems, the shock-capturing
parameters are evaluated from the residual at time
$t_n$, with the time derivative approximated by
\[
    \left.\frac{\partial u^h}{\partial t}\right|_{t_n}
    \approx
    \frac{u^{h,n}-u^{h,n-1}}{\varDelta t}.
\]
Thus, the evaluation of the shock-capturing parameter
requires the discrete solutions at two consecutive time
levels. The same procedure is applied to $v^h$
in the coupled Burgers equations.

For incompressible Navier--Stokes problems, the
stabilization-informed indicator is constructed from
the PSPG-weighted momentum residual and the
LSIC-weighted incompressibility residual introduced in
Section~\ref{sec:supg_pspg_lsic}. To that end, we define
the PSPG-informed indicator as
\begin{equation}
    I_{\mathrm{PSPG}}
    =
    \tau_{\mathrm{PSPG}}
    \left\|\mathbf{R}^{M,h}\right\|,
    \label{eq:pspg_indicator}
\end{equation}
and the LSIC-informed indicator as
\begin{equation}
    I_{\mathrm{LSIC}}
    =
    \tau_{\mathrm{LSIC}}
    \left|R^{C,h}\right|
    =
    \tau_{\mathrm{LSIC}}
    \left|\nabla\cdot\mathbf{u}^h\right|,
    \label{eq:lsic_indicator}
\end{equation}
where $\tau_{\mathrm{PSPG}}$ and $\tau_{\mathrm{LSIC}}$
are defined in Eqs.~\eqref{eq:tau_pspg}
and~\eqref{eq:tau_lsic}, respectively.
The two indicators provide complementary information
about the local behavior of the discrete solution.
The PSPG-informed indicator characterizes the weighted
momentum residual, including contributions from the
pressure gradient, whereas the LSIC-informed indicator
characterizes the weighted local violation of the
incompressibility constraint.
For transient problems, the PSPG-informed indicator
is evaluated using the time-discrete momentum residual
associated with the stabilized formulation.
Each stabilization-informed indicator is projected
onto the continuous piecewise-linear scalar finite
element space using $L^2$-projection. 

Since the raw Hessian- and stabilization-informed indicators
may differ substantially in magnitude and may contain a
small number of localized extreme values, each indicator is
normalized using percentile-based scaling.
Any negative nodal values arising from the projection
procedure are first set to zero.
For the resulting non-negative nodal indicator $I(\mathbf{x})$,
let $Q_{99}(I)$ denote its $99$th percentile over the
mesh vertices. Its normalized form is defined as
\begin{equation}
	\widehat{I}(\mathbf{x})
	=
	\frac{
		\min\!\left(I(\mathbf{x}),Q_{99}(I)\right)
	}{
		Q_{99}(I)
	},
	\label{eq:robust_indicator_normalization}
\end{equation}
so that
\begin{equation}
	0\leq \widehat{I}(\mathbf{x})\leq1.
\end{equation}
Here, the normalization is
performed only when $Q_{99}(I)$ is finite and greater
than $10^{-30}$; otherwise, the indicator
construction is rejected.
The clipping-and-normalization procedure limits the
influence of isolated large indicator values on the
monitor construction. 
The normalization procedure is applied independently
to each indicator before their combination.
For the convection-dominated transport problems,
the normalized stabilization-informed indicator is
obtained directly from the shock-capturing indicator.
For incompressible-flow problems, the independently
normalized PSPG- and LSIC-informed indicators are
combined with equal weights. The normalized
stabilization-informed indicator is defined as follows:
\begin{equation}
    \widehat{I}_S(\mathbf{x})
    =
    \begin{cases}
        \widehat{I}_{\mathrm{SC}}(\mathbf{x}),
        & \text{transport problems},\\[4pt]
        \displaystyle
        \frac{1}{2}
        \left(
            \widehat{I}_{\mathrm{PSPG}}(\mathbf{x})
            +
            \widehat{I}_{\mathrm{LSIC}}(\mathbf{x})
        \right),
        & \text{incompressible-flow problems}.
    \end{cases}
    \label{eq:stabilization_indicator_combined}
\end{equation}
Let $\widehat{I}_H$ and $\widehat{I}_S$ denote the normalized
Hessian-informed and stabilization-informed indicators, respectively.
The hybrid indicator is then defined as
\begin{equation}
    I_{\omega}(\mathbf{x})
    =
    \omega\,\widehat{I}_H(\mathbf{x})
    +
    (1-\omega)\,\widehat{I}_S(\mathbf{x}),
    \qquad
    0\leq\omega\leq1,
    \label{eq:hybrid_indicator}
\end{equation}
where $\omega$ controls the relative contributions of solution curvature
and stabilization activity. The limiting cases $\omega=1$ and
$\omega=0$ recover the purely Hessian-informed and purely
stabilization-informed indicators, respectively. In particular, for incompressible-flow problems, substitution of Eq.~\eqref{eq:stabilization_indicator_combined}
into Eq.~\eqref{eq:hybrid_indicator} yields
\begin{equation}
    I_{\omega}(\mathbf{x})
    =
    \omega\,\widehat{I}_H(\mathbf{x})
    +
    (1-\omega)
    \widehat{I}_S(\mathbf{x})
   , \qquad
    \widehat{I}_S(\mathbf{x}) = \frac12 \big( \widehat{I}_{\mathrm{PSPG}}(\mathbf{x})
    +
    \widehat{I}_{\mathrm{LSIC}}(\mathbf{x})
    \big).
    \label{eq:hybrid_indicator_ns}
\end{equation}
Thus, $\omega$ controls the balance between
curvature and stabilization information, while
the PSPG- and LSIC-informed indicators contribute
equally to the stabilization-informed component.
The resulting indicator is transformed into the monitor field through
the power-law mapping
\begin{equation}
    m_{\omega}(\mathbf{x})
    =
    1
    +
    \alpha
    \left[
    I_{\omega}(\mathbf{x})
    \right]^{\tilde{p}},
    \qquad
    \alpha>0,\quad \tilde{p}>0,
    \label{eq:hybrid_monitor}
\end{equation}
which is supplied to the pretrained UM2N model.  

\begin{remark}
The monitor parameters $\omega$, $\alpha$, and
$\widetilde{p}$ influence both the spatial redistribution
of the mesh vertices and the resulting solution accuracy.
Their selection therefore involves a trade-off between
solution accuracy and mesh quality.
Based on the sensitivity investigations presented in
Section~5, a common parameter configuration of
$(\omega,\alpha,\widetilde{p})=(0.25,2.0,0.30)$
is adopted for the main hybrid-indicator computations
across all four benchmark problems.
This choice is not intended to represent a
formulation-specific or universally optimal setting.
\end{remark}

\subsection{Zero-shot mesh adaptation algorithms}
\label{sec:zero_shot_algorithm}

The preceding components are combined into two zero-shot
mesh-adaptation procedures: single-pass mesh adaptation
and periodic online mesh adaptation. Both procedures employ the same pretrained UM2N
model and preserve the original mesh connectivity
and prescribed boundary geometry.

Let $\mathcal{T}_h$ denote the original mesh and let
$\mathcal{U}^h$ represent the complete finite element
solution computed on this mesh, including the scalar or
vector solution components for transport problems and the
velocity and pressure fields for incompressible-flow problems.
Depending on the governing problem, the solution is obtained
using either the GFEM formulation or one of the
stabilized finite element formulations described in
Section~\ref{sec:fem}. The discrete solution is then used to construct
the Hessian-informed, stabilization-informed, or hybrid
indicator. For stationary problems, the indicator is constructed
from the computed stationary solution. For transient problems,
two single-pass strategies are considered: Final-Time (FT)
and Time-Aggregated (TA) mesh adaptation.

In the FT strategy, the indicator is constructed from the
solution at the final time. In the TA strategy, the individual
indicator contributions are evaluated and normalized
independently at prescribed sampling times. The hybrid
indicator is constructed at each sampled time, and the nodal
maximum of the resulting hybrid indicators is subsequently
taken over the sampled times. In both strategies, the
indicators are constructed on the original mesh.
The selected indicator is converted into a nodal monitor
field and supplied, together with the original mesh
coordinates, connectivity information, and boundary-node mask,
to the pretrained UM2N model. The candidate adapted mesh is
checked for geometric validity after restoring the prescribed
boundary coordinates. The governing problem is then recomputed
on the adapted mesh using the same finite element formulation
as on the original mesh. For transient problems, this
recomputation is performed over the complete time interval.
The overall single-pass procedure can therefore be summarized as:
\begin{equation}
    \mathcal{T}_h
    \longrightarrow
    \mathcal{U}^h
    \longrightarrow
    I_h
    \longrightarrow
    m_h
    \longrightarrow
    \mathrm{UM2N}
    \longrightarrow
    \mathcal{T}_h^*
    \longrightarrow
    \mathcal{U}_*^h,
    \label{eq:overall_workflow}
\end{equation}
where $I_h$ denotes the selected indicator, $m_h$ is the corresponding
monitor field, $\mathcal{T}_h^*$ is the adapted mesh, and
$\mathcal{U}_*^h$ is the finite element solution recomputed on that mesh. The complete procedure
is summarized in Algorithm~\ref{alg:zero_shot_adaptation}.

\begin{algorithm}[!htbp]
    \caption{Single-pass zero-shot curvature- and
    stabilization-informed neural mesh adaptation.}
    \label{alg:zero_shot_adaptation}
    \small
    \begin{algorithmic}[1]

        \Statex \textbf{Input:}
        Original mesh $\mathcal{T}_h$;
        governing problem with boundary and initial data, where applicable;
        finite element formulation;
        pretrained UM2N model;
        monitor parameters $\omega\in[0,1]$, $\alpha>0$,
        and $\tilde{p}>0$;
        adaptation strategy and sampling times, where applicable.

        \Statex \textbf{Output:}
        Adapted mesh $\mathcal{T}_h^*$ and finite element
        solution $\mathcal{U}_*^h$, or failure if the
        procedure cannot be completed.

        \Statex \textit{Initial finite element computation}
        \State Solve the governing problem on $\mathcal{T}_h$
        to obtain the discrete solution $\mathcal{U}^h$.

        \Statex \textit{Indicator and monitor construction}

        \ForAll{selected solution states}

            \State Construct $I_H$ from the recovered
            Hessians of the relevant solution components.
            \State Normalize $I_H$ using
            Eq.~\eqref{eq:robust_indicator_normalization}
            to obtain $\widehat{I}_H$.

            \If{transport problem}
                \State Evaluate $I_{\mathrm{SC}}$ from
                the corresponding discrete solution using
                Eq.~\eqref{eq:sc_indicator} or
                Eq.~\eqref{eq:sc_indicator_vector},
                as appropriate.
                \State Project $I_{\mathrm{SC}}$ using
                $L^2$-projection.
                \State Normalize the projected indicator using
                Eq.~\eqref{eq:robust_indicator_normalization}
                to obtain $\widehat{I}_{\mathrm{SC}}$.
                \State Set
                $\widehat{I}_S=\widehat{I}_{\mathrm{SC}}$.
            \Else
                \State Evaluate $I_{\mathrm{PSPG}}$ and
                $I_{\mathrm{LSIC}}$ using
                Eqs.~\eqref{eq:pspg_indicator}
                and~\eqref{eq:lsic_indicator}, respectively.
                \State Project both indicators independently
                using $L^2$-projection.
                \State Normalize each projected indicator
                independently using
                Eq.~\eqref{eq:robust_indicator_normalization}
                to obtain $\widehat{I}_{\mathrm{PSPG}}$ and
                $\widehat{I}_{\mathrm{LSIC}}$.
                \State Construct the stabilization-informed
                indicator:
                $\widehat{I}_S=
                \frac{1}{2}
                (\widehat{I}_{\mathrm{PSPG}}+
                \widehat{I}_{\mathrm{LSIC}})$.
            \EndIf

            \State Construct the hybrid indicator using
            Eq.~\eqref{eq:hybrid_indicator}:
            $I_\omega=\omega\widehat{I}_H+
            (1-\omega)\widehat{I}_S$.

            \State Store the resulting hybrid indicator.

        \EndFor

        \If{time-aggregated adaptation}
            \State Set $I_h$ to the nodal maximum of the
            hybrid indicators over the sampled times.
        \Else
            \State Set $I_h=I_\omega$.
        \EndIf

        \State Construct the nodal monitor using
        Eq.~\eqref{eq:hybrid_monitor}:
        $m_h=1+\alpha I_h^{\tilde{p}}$.

        \Statex \textit{Neural mesh movement}

        \State Supply the original mesh coordinates,
        connectivity, boundary-node mask, and $m_h$
        to UM2N.
        \State Predict the adapted vertex coordinates
        using the pretrained model.
        \State Restore the prescribed boundary-vertex coordinates.
        \State Construct the candidate adapted mesh
        $\mathcal{T}_h^*$ using the original mesh connectivity.

        \If{$\mathcal{T}_h^*$ is geometrically invalid}
            \State Apply the prescribed validity safeguard,
            if available.
            \If{$\mathcal{T}_h^*$ remains invalid}
                \State \Return failure.
            \EndIf
        \EndIf

        \Statex \textit{Final finite element computation}

        \State Recompute the governing problem on
        $\mathcal{T}_h^*$ using the original finite
        element formulation to obtain $\mathcal{U}_*^h$.

        \If{the finite element computation fails}
            \State \Return failure.
        \EndIf

        \State \Return $\mathcal{T}_h^*,\,\mathcal{U}_*^h$.

    \end{algorithmic}
\end{algorithm}

For transient problems, an alternative strategy is to
perform mesh adaptation periodically during the time
integration, rather than recomputing the complete
transient problem on a single adapted mesh. To that end,
let $\mathcal{T}_h$ denote the original mesh, which
serves as a fixed reference mesh throughout the online
adaptation procedure. The time integration is initiated
on $\mathcal{T}_h$, and mesh adaptation is performed
after every $N_{\mathrm{adapt}}$ completed time steps.
For a constant time-step size $\varDelta t$, the
adaptation interval is
$\varDelta t_{\mathrm{adapt}}=N_{\mathrm{adapt}}\varDelta t$.
At each adaptation time, the monitor is constructed
from the current finite element solution. To maintain
a consistent reference geometry for neural mesh
movement, the relevant solution components are transferred
to the original mesh using $L^2$-projection whenever
the current computational mesh differs from the original mesh.
The Hessian-informed indicator is constructed on the
reference mesh using the resulting solution components.
For incompressible-flow problems, the LSIC-informed
indicator is also evaluated on the reference mesh
using the velocity field.

The residual-based SC- and PSPG-informed indicators,
as applicable, are evaluated using the discrete solution
and the corresponding temporal residual on the current
computational mesh before updating the previous time-level
solution or performing inter-mesh solution transfer.
The resulting indicator fields are subsequently projected
onto the reference mesh whenever the two meshes differ.
This procedure retains the residual information associated
with the actual finite element computation rather than
reconstructing the temporal residual from separately
transferred solution fields.
The individual indicator contributions are normalized
independently and combined according to
Eq.~\eqref{eq:hybrid_indicator}. The 
nodal monitor is constructed using
Eq.~\eqref{eq:hybrid_monitor}.
At each mesh adaptation, the original mesh coordinates,
connectivity information, boundary-node mask, and
newly constructed monitor are supplied to the pretrained
UM2N model. Thus, the adapted mesh is generated relative
to the fixed reference mesh rather than by accumulating
successive mesh displacements.
Following the geometric validity checks, the finite
element solution is transferred from the current
computational mesh to the newly adapted mesh using
$L^2$-projection. The prescribed boundary conditions
are subsequently imposed at the current physical time.
For incompressible-flow problems, when the pressure is determined only up to an additive
constant, the zero-mean pressure condition is additionally
enforced.

The finite element formulation and approximation spaces
remain unchanged, while the discrete problem is
reconstructed on the new mesh. Time integration then
continues from the transferred solution without
restarting the computation from the initial time.
The overall periodic online mesh-adaptation procedure
is summarized in Algorithm~\ref{alg:online_adaptation}.

\begin{algorithm}[!htbp]
    \caption{Periodic online zero-shot curvature- and
    stabilization-informed neural mesh adaptation.}
    \label{alg:online_adaptation}
    \small
    \begin{algorithmic}[1]

        \Statex \textbf{Input:}
        Original mesh $\mathcal{T}_h$;
        governing problem with boundary and initial data;
        finite element formulation;
        pretrained UM2N model;
        monitor parameters $\omega\in[0,1]$, $\alpha>0$,
        and $\tilde{p}>0$;
        time-step size $\varDelta t$;
        total number of time steps $N_t$;
        adaptation frequency $N_{\mathrm{adapt}}$.

        \Statex \textbf{Output:}
        Transient finite element solution and associated
        computational meshes, or failure if the computation
        cannot be completed.

        \Statex \textit{Initialization}

        \State Set the active computational mesh
        $\mathcal{T}_h^{\mathrm{act}}=\mathcal{T}_h$.
        \State Initialize the finite element solution
        from the prescribed initial data.

        \For{$n=1,\ldots,N_t$}

            \State Solve the discrete governing problem
            on $\mathcal{T}_h^{\mathrm{act}}$
            at $t_n=n\varDelta t$.

            \If{the finite element solve fails}
                \State \Return failure.
            \EndIf

            \State Record the required solution diagnostics
            on $\mathcal{T}_h^{\mathrm{act}}$ at $t_n$.

            \If{$n\bmod N_{\mathrm{adapt}}=0$}

                \Statex \textit{Indicator and monitor construction}

                \State Project the relevant solution components
                onto the original mesh $\mathcal{T}_h$,
                if necessary.

                \State Construct the Hessian-informed indicator
                on $\mathcal{T}_h$.

                \If{transport problem}
                    \State Evaluate the SC-informed indicator
                    on $\mathcal{T}_h^{\mathrm{act}}$ using
                    the corresponding temporal residual.
                    \State Project the resulting indicator
                    onto $\mathcal{T}_h$, if necessary.
                \Else
                    \State Evaluate the PSPG-informed indicator
                    on $\mathcal{T}_h^{\mathrm{act}}$ using
                    the corresponding temporal residual.
                    \State Project the resulting indicator
                    onto $\mathcal{T}_h$, if necessary.
                    \State Construct the LSIC-informed indicator
                    on $\mathcal{T}_h$ using the corresponding
                    velocity field.
                \EndIf

                \State Normalize the individual indicators using
                Eq.~\eqref{eq:robust_indicator_normalization}.

                \State Construct $\widehat{I}_S$ as in
                Algorithm~\ref{alg:zero_shot_adaptation}.

                \State Construct the hybrid indicator using
                Eq.~\eqref{eq:hybrid_indicator}:
                $I_\omega=\omega\widehat{I}_H+
                (1-\omega)\widehat{I}_S$.

                \State Construct the nodal monitor using
                Eq.~\eqref{eq:hybrid_monitor}:
                $m_h=1+\alpha I_\omega^{\tilde{p}}$.

                \Statex \textit{Neural mesh movement}

                \State Supply the original mesh coordinates,
                connectivity, boundary-node mask, and $m_h$
                to UM2N.

                \State Predict the adapted vertex coordinates
                using the pretrained model.

                \State Restore the prescribed
                boundary-vertex coordinates.

                \State Construct the candidate adapted mesh
                $\mathcal{T}_h^*$ using the original
                mesh connectivity.

                \If{$\mathcal{T}_h^*$ is geometrically invalid}
                    \State Apply the prescribed validity
                    safeguard, if available.
                    \If{$\mathcal{T}_h^*$ remains invalid}
                        \State \Return failure.
                    \EndIf
                \EndIf

                \Statex \textit{Solution transfer}

                \State Reconstruct the discrete finite element
                problem on $\mathcal{T}_h^*$.

                \State Transfer the current finite element
                solution onto $\mathcal{T}_h^*$
                using $L^2$-projection.

                \State Impose the prescribed boundary conditions
                at $t_n$ and enforce the zero-mean pressure
                condition, where applicable.

                \If{$n<N_t$}
                    \State Set
                    $\mathcal{T}_h^{\mathrm{act}}=\mathcal{T}_h^*$.
                    \State Use the transferred solution as the
                    previous time-level solution for the
                    subsequent time step.
                \Else
                    \State Retain the adapted mesh solely
                    for diagnostic purposes.
                    \State Preserve the recorded final-time
                    solution and its computational mesh.
                \EndIf

            \Else

                \State Update the previous time-level solution
                on $\mathcal{T}_h^{\mathrm{act}}$.

            \EndIf

        \EndFor

        \State \Return the transient finite element solution
        and associated computational meshes.

    \end{algorithmic}
\end{algorithm}

\section{Computational setup and assessment metrics}
\label{sec:computational}

This section describes the computational implementation of the
proposed framework and the measures used to assess the effect
of neural mesh adaptation.

\subsection{Computational implementation and open-source software}
\label{sec:implementation}

The numerical experiments are carried out using an open-source
computational workflow. The finite element formulations are implemented in
Firedrake~\cite{FiredrakeUserManual}, an automated finite
element framework for the numerical solution of (partial) differential
equations. The neural mesh-movement stage is performed using the publicly
available UM2N implementation. The pretrained UM2N model is employed
directly for inference, with the underlying neural-network operations
performed using PyTorch~\cite{Paszke2019}. For benchmark problems
requiring geometry-specific unstructured meshes, the computational
meshes are generated using Gmsh~\cite{Geuzaine2009}.

Following the finite element computation associated with the selected
adaptation strategy, the resulting indicator is converted into
a nodal monitor field. The nodal coordinates, mesh connectivity,
boundary-node mask, and monitor values are then supplied to the
pretrained UM2N model. The same pretrained \texttt{M2N\_T} model,
loaded from the checkpoint \texttt{model\_999.pth}, is used throughout
the study, and its network parameters remain fixed for all benchmark
problems. No additional training, fine-tuning, or problem-specific
optimization of the neural network is performed.

The computations are performed under Ubuntu 24.04.3 LTS on a
system equipped with an Intel Core Ultra 9 275HX processor,
64~GB of DDR5 memory, and an NVIDIA GeForce RTX 5070 Laptop GPU.
The computational workflow uses Python~3.12.3,
Firedrake~2026.4.0, PETSc/petsc4py~3.25.0,
PyTorch Geometric~2.8.0.post1, NumPy~2.4.4,
SciPy~1.17.1, Gmsh~4.15.2, and Animate~0.4~\cite{animate}.
The initial CPU-based investigations are performed using
PyTorch~2.4.1, whereas the subsequent CPU--GPU validation
experiments and optimized benchmark computations are performed
using PyTorch~2.7.1 with CUDA~12.8 support.

The finite element computations, indicator and monitor
construction, mesh-geometry processing, and inter-mesh
solution transfer are performed on the CPU. GPU acceleration
is employed only for neural-network inference.
The computational experiments are carried out in serial,
with CPU numerical-library and PyTorch intra-op
thread counts restricted to one. To assess the individual and combined effects of the
implementation-level optimizations, the computational cost
analysis distinguishes between the original CPU implementation,
the optimized CPU implementation with mesh-topology reuse,
and the optimized GPU implementation with mesh-topology reuse.
A GitHub repository for this study is available at
\url{https://github.com/scengizci/stabilized-fem-um2n}.

\subsection{Reference solutions and error measures}
\label{sec:error_measures}
The accuracy of the finite element solutions computed on the
original and adapted meshes is assessed against either an
analytical solution, when available, or a sufficiently resolved
numerical reference solution. Both cases are denoted generically by $u_{\mathrm{r}}$.
Since the original and adapted meshes have different
vertex locations, point-wise errors are evaluated on a
common set of $N_s$ uniformly distributed sampling points
$\left\{\mathbf{x}_i\right\}_{i=1}^{N_s}$, independent of
the computational meshes. This ensures that all finite
element solutions are compared against the reference
solution at the same physical locations.
For a scalar solution, the root-mean-square error (RMSE)
is defined as
\begin{equation}
	\mathrm{RMSE}
	=
	\left[
	\frac{1}{N_s}
	\sum_{i=1}^{N_s}
	\left(
	u^h(\mathbf{x}_i)
	-
	u_{\mathrm{r}}(\mathbf{x}_i)
	\right)^2
	\right]^{1/2},
	\label{eq:rmse}
\end{equation}
while the mean absolute error (MAE) is given by
\begin{equation}
	\mathrm{MAE}
	=
	\frac{1}{N_s}
	\sum_{i=1}^{N_s}
	\left|
	u^h(\mathbf{x}_i)
	-
	u_{\mathrm{r}}(\mathbf{x}_i)
	\right|.
	\label{eq:mae}
\end{equation}
The maximum point-wise error over the same sampling set is defined as
\begin{equation}
	E_{\infty}
	=
	\max_{1\leq i\leq N_s}
	\left|
	u^h(\mathbf{x}_i)
	-
	u_{\mathrm{r}}(\mathbf{x}_i)
	\right|.
	\label{eq:max_error}
\end{equation}
For vector-valued solutions, the error measures are
constructed from the Euclidean norm of the point-wise vector error.
Defining
\begin{equation}
	\mathbf{e}_i
	=
	\mathbf{u}^h(\mathbf{x}_i)
	-
	\mathbf{u}_{\mathrm{r}}(\mathbf{x}_i),
\end{equation}
the vector RMSE, MAE, and maximum point-wise error are given by
\begin{align}
	\mathrm{RMSE}_{\mathbf{u}}
	&=
	\left[
	\frac{1}{N_s}
	\sum_{i=1}^{N_s}
	\|\mathbf{e}_i\|_2^2
	\right]^{1/2},
	\\
	\mathrm{MAE}_{\mathbf{u}}
	&=
	\frac{1}{N_s}
	\sum_{i=1}^{N_s}
	\|\mathbf{e}_i\|_2,
	\\
	E_{\infty,\mathbf{u}}
	&=
	\max_{1\leq i\leq N_s}
	\|\mathbf{e}_i\|_2.
\end{align}
For quantifying the change produced by mesh adaptation relative to the
original-mesh computation, the relative reduction associated
with a given error measure $E$ is defined as
\begin{equation}
	\mathcal{R}_{E}
	=
	100
	\left(
	1-
	\frac{E_{\mathrm{adapted}}}
	{E_{\mathrm{original}}}
	\right)\%.
	\label{eq:error_reduction}
\end{equation}
Here, $\mathcal{R}_{E}>0$ indicates a reduction in the error after
mesh adaptation, whereas $\mathcal{R}_{E}<0$ indicates an increase.

\subsection{Mesh-quality measures}
\label{sec:mesh_quality}
In addition to solution accuracy, the geometric quality of the adapted
meshes is monitored to ensure that changes induced by mesh movement are
not accompanied by element distortions leading to numerical problems. 
The validity of each adapted mesh is first assessed by detecting changes
in element orientation. Let $J_K^{(0)}$ and $J_K^{(*)}$ denote the signed
geometric Jacobians of element $K$ on the original and adapted meshes,
respectively. An element is classified as invalid if its orientation
changes or its geometric Jacobian vanishes during mesh
movement. The number of inverted or degenerate elements
is therefore defined as
\begin{equation}
	N_{\mathrm{inv}}
	=
	\#\left\{
	K\in\mathcal{T}_h:
	J_K^{(0)}J_K^{(*)}\leq 0
	\right\}.
	\label{eq:inverted_elements}
\end{equation}
A valid adapted mesh consequently satisfies
\begin{equation}
	N_{\mathrm{inv}}=0.
	\label{eq:no_inversion}
\end{equation}
Element-shape
quality is additionally assessed using the normalized triangle-quality
measure
\begin{equation}
	q_K
	=
	\frac{4\sqrt{3}\,|K|}
	{\ell_1^2+\ell_2^2+\ell_3^2},
	\qquad
	0<q_K\leq1,
	\label{eq:triangle_quality}
\end{equation}
where $|K|$ denotes the area of element $K$, and
$\ell_1$, $\ell_2$, and $\ell_3$ denote its edge lengths. An equilateral
triangle satisfies $q_K=1$, whereas values approaching zero indicate
increasing element distortion. For a given mesh $\mathcal{T}$, the minimum and mean
element qualities are defined as
\begin{equation}
    q_{\min}
    =
    \min_{K\in\mathcal{T}}q_K,
    \qquad
    q_{\mathrm{mean}}
    =
    \frac{1}{n_\text{el}}
    \sum_{K\in\mathcal{T}}q_K,
    \label{eq:mesh_quality_statistics}
\end{equation}
where $n_\text{el}$ denotes the number of elements in
$\mathcal{T}$.

\subsection{Temporal discretization}
\label{sec:time_discretization}
Two temporal discretizations are employed for the transient benchmark
problems. For the viscous Burgers problem, the first-order backward
differentiation formula (BDF1) is used. Let $t_n=n\varDelta t$ and let
$u_n^h$ denote the finite element solution at $t_n$. The temporal
derivative at the new time level is approximated as
\begin{equation}
	\left.
	\frac{\partial u^h}{\partial t}
	\right|_{t=t_{n+1}}
	\approx
	\frac{u_{n+1}^h-u_n^h}{\varDelta t}.
	\label{eq:bdf1}
\end{equation}
The approximation is applied component-wise to the coupled
Burgers system. The nonlinear convective and diffusive terms
are evaluated at the new time level $t_{n+1}$, yielding a
fully implicit temporal discretization. The same time-discrete
residuals are used in both the stabilized finite element
formulation and the construction of the shock-capturing-informed
indicator.

For the unsteady incompressible cylinder-flow problem,
a Crank--Nicolson discretization is employed.
At the temporal midpoint
$t_{n+1/2}=(t_n+t_{n+1})/2$, the temporal derivative
is approximated as
\begin{equation}
	\left.
	\frac{\partial \mathbf{u}^h}{\partial t}
	\right|_{t=t_{n+1/2}}
	\approx
	\frac{\mathbf{u}_{n+1}^h-\mathbf{u}_n^h}{\varDelta t},
	\label{eq:cn_time_derivative}
\end{equation}
while the nonlinear convective and viscous contributions are evaluated
using trapezoidal averaging between the two consecutive time levels.
For a generic contribution $\mathcal{A}$, this averaging is written as
\begin{equation}
	\mathcal{A}^{n+1/2}
	=
	\frac{1}{2}
	\left(
	\mathcal{A}^{n+1}
	+
	\mathcal{A}^{n}
	\right).
	\label{eq:cn_average}
\end{equation}
The velocity entering the SUPG and LSIC stabilization
parameters is evaluated at the temporal midpoint as
\begin{equation}
	\mathbf{u}^{h,n+1/2}
	=
	\frac{1}{2}
	\left(
	\mathbf{u}_{n+1}^h
	+
	\mathbf{u}_n^h
	\right).
	\label{eq:cn_advective_velocity}
\end{equation}

\subsection{Solution of the discrete systems}
\label{sec:discrete_solution}
The YZ$\beta$ shock-capturing parameter depends on the
discrete solution through its residual. Consequently,
the SUPG-YZ$\beta$ formulation leads to a nonlinear
algebraic system even when the governing equation is linear,
as in~\textit{Test~1}.
For the coupled Burgers and incompressible Navier--Stokes
equations, nonlinearity also arises from the convective terms.
The nonlinear algebraic systems are solved using a Newton--Raphson
method with line search in Firedrake
through the Scalable Nonlinear Equations Solvers (SNES) interface of
the Portable, Extensible Toolkit for Scientific Computation
(PETSc)~\cite{petsc-user-ref}. 

For the stationary
convection-diffusion problem in \textit{Test~1}, the GFEM and SUPG formulations
lead to linear systems and are solved directly using LU factorization.
The nonlinear SUPG-YZ$\beta$ formulation is solved using a Newton
line-search method with relative and absolute tolerances of $10^{-10}$,
a step tolerance of $10^{-12}$, and a maximum of 50 Newton iterations;
the linearized systems are solved using LU factorization. For the transient viscous Burgers problem in \textit{Test~2}, the nonlinear
systems arising at each time step are likewise solved using a Newton
line-search method with relative and absolute tolerances of $10^{-10}$,
a step tolerance of $10^{-12}$, and a maximum of 50 Newton iterations.
The linearized systems are solved using LU factorization.
For the steady incompressible-flow problem in \textit{Test~3},
the relative and absolute nonlinear tolerances are set to
$10^{-8}$, the step tolerance to $10^{-10}$, and the maximum
number of Newton iterations to $50$. The Jacobian systems are solved using the Generalized Minimal Residual Algorithm (GMRES)~\cite{Saad86a} with
an LU preconditioner based on MUltifrontal Massively Parallel sparse direct Solver (MUMPS)~\cite{MUMPS}, with relative
and absolute linear solver tolerances of $10^{-8}$
and $10^{-10}$, respectively, and a maximum of
50 Krylov iterations. The constant-pressure nullspace of the mixed
velocity--pressure system is supplied explicitly to the solver.
For the unsteady cylinder-flow problem in \textit{Test~4}, the primary nonlinear
solver is a Newton method with backtracking line search, with relative
and absolute tolerances of $10^{-8}$, a step tolerance of $10^{-10}$,
and a maximum of 50 Newton iterations. The linearized systems are solved
using LU factorization through MUMPS.

\subsection{Mesh-adaptation workflow and implementation}
\label{sec:implementation_details}
\begin{figure}[!htbp]
    \centering
    \begin{adjustbox}{
        max width=\textwidth,
        max height=0.56\textheight,
        keepaspectratio
    }
    \begin{tikzpicture}[
        font=\small,
        >=Latex,
        node distance=4mm,
        flow/.style={
            -{Latex[length=2mm]},
            draw=black!70,
            line width=0.65pt
        },
        block/.style={
            rectangle,
            rounded corners=2pt,
            draw=black!55,
            line width=0.6pt,
            align=center,
            inner sep=5pt,
            text width=10.4cm,
            fill=blue!3
        },
        sensor/.style={
            block,
            text width=5.7cm,
            minimum height=2.1cm
        },
        monitor/.style={
            block,
            fill=cyan!7,
            draw=cyan!40!black
        },
        neural/.style={
            block,
            fill=blue!7,
            draw=blue!45!black
        },
        terminal/.style={
            block,
            fill=black!3
        },
        decision/.style={
            diamond,
            aspect=2.3,
            draw=black!65,
            fill=orange!8,
            align=center,
            inner sep=1.5pt,
            line width=0.6pt
        },
        reject/.style={
            block,
            text width=2.8cm,
            fill=red!4,
            draw=red!45!black
        },
        edgelabel/.style={
            font=\footnotesize,
            fill=white,
            inner sep=1.5pt
        }
    ]

        \node[terminal] (input) at (0,0)
        {\textbf{Input}\\
         Original mesh $\mathcal{T}_h$, problem data,\\
         finite element formulation, and monitor parameters};

        \node[block,below=of input] (solve)
        {\textbf{Initial finite element computation: $\mathcal{U}^h$}\\
         Transport: GFEM, SUPG, SUPG-YZ$\beta$\\
         Incompressible flow: SUPS};

        \coordinate (split) at ([yshift=-3mm]solve.south);

        \node[
            sensor,
            below=8mm of solve.south,
            xshift=-3.3cm,
            anchor=north
        ] (hessian)
        {\textbf{Hessian-informed}\\
         Recovered solution curvature\\
         Squared Frobenius norm\\
         Normalize:\\
         $I_H\longrightarrow\widehat{I}_H$};

        \node[
            sensor,
            below=8mm of solve.south,
            xshift=3.3cm,
            anchor=north
        ] (stab)
        {\textbf{Stabilization-informed}\\
         YZ$\beta$ (transport)\\
         PSPG and LSIC (incompressible flow)\\
         Project and normalize independently\\
         Construct $\widehat{I}_S$};

        \coordinate (mid) at
        ($(hessian.south)!0.5!(stab.south)$);

        \node[monitor,below=8mm of mid] (blend)
        {\textbf{Indicator and monitor construction}\\[2pt]
         $I_\omega
         =
         \omega\widehat{I}_H
         +
         (1-\omega)\widehat{I}_S$,
         \quad $0\leq\omega\leq1$\\[2pt]
         $m_\omega=1+\alpha I_\omega^{\tilde{p}}$};

        \node[neural,below=of blend] (um2n)
        {\textbf{Pretrained UM2N (zero-shot inference)}\\
         Mesh coordinates, connectivity, boundary mask,
         and $m_\omega$\\
         Predict candidate vertex coordinates};

        \node[block,below=of um2n] (check)
        {\textbf{Boundary restoration and mesh validation}\\
         Restore prescribed boundary vertices; retain connectivity.\\
         Apply a validity safeguard if needed and available.};

        \node[decision,below=of check] (valid)
        {Valid mesh?};

        \node[reject,right=16mm of valid] (failure)
        {Reject candidate\\mesh};

        \node[block,below=6mm of valid] (resolve)
        {\textbf{Final finite element computation: $\mathcal{U}_*^h$}\\
         Accept $\mathcal{T}_h^*$ and solve using
         the same formulation};

        \node[terminal,below=of resolve] (output)
        {\textbf{Output:} $\mathcal{T}_h^*$ and $\mathcal{U}_*^h$\\
         Error and mesh-quality assessment};

        \draw[flow]
        (input) -- (solve);

        \draw[draw=black!70,line width=0.65pt]
        (solve.south) -- (split);

        \draw[flow]
        (split) -| (hessian.north);

        \draw[flow]
        (split) -| (stab.north);

        \draw[flow]
        (hessian.south) -- ++(0,-3mm)
        -| ([xshift=-2.2cm]blend.north);

        \draw[flow]
        (stab.south) -- ++(0,-3mm)
        -| ([xshift=2.2cm]blend.north);

        \draw[flow]
        (blend) -- (um2n);

        \draw[flow]
        (um2n) -- (check);

        \draw[flow]
        (check) -- (valid);

        \draw[flow]
        (valid.east) --
        node[edgelabel,above]{no}
        (failure.west);

        \draw[flow]
        (valid.south) --
        node[edgelabel,left]{yes}
        (resolve.north);

        \draw[flow]
        (resolve) -- (output);

    \end{tikzpicture}
    \end{adjustbox}

    \caption{Computational workflow of the single-pass
    curvature- and stabilization-informed neural
    mesh-adaptation framework.}
    \label{fig:workflow_um2n}
\end{figure}
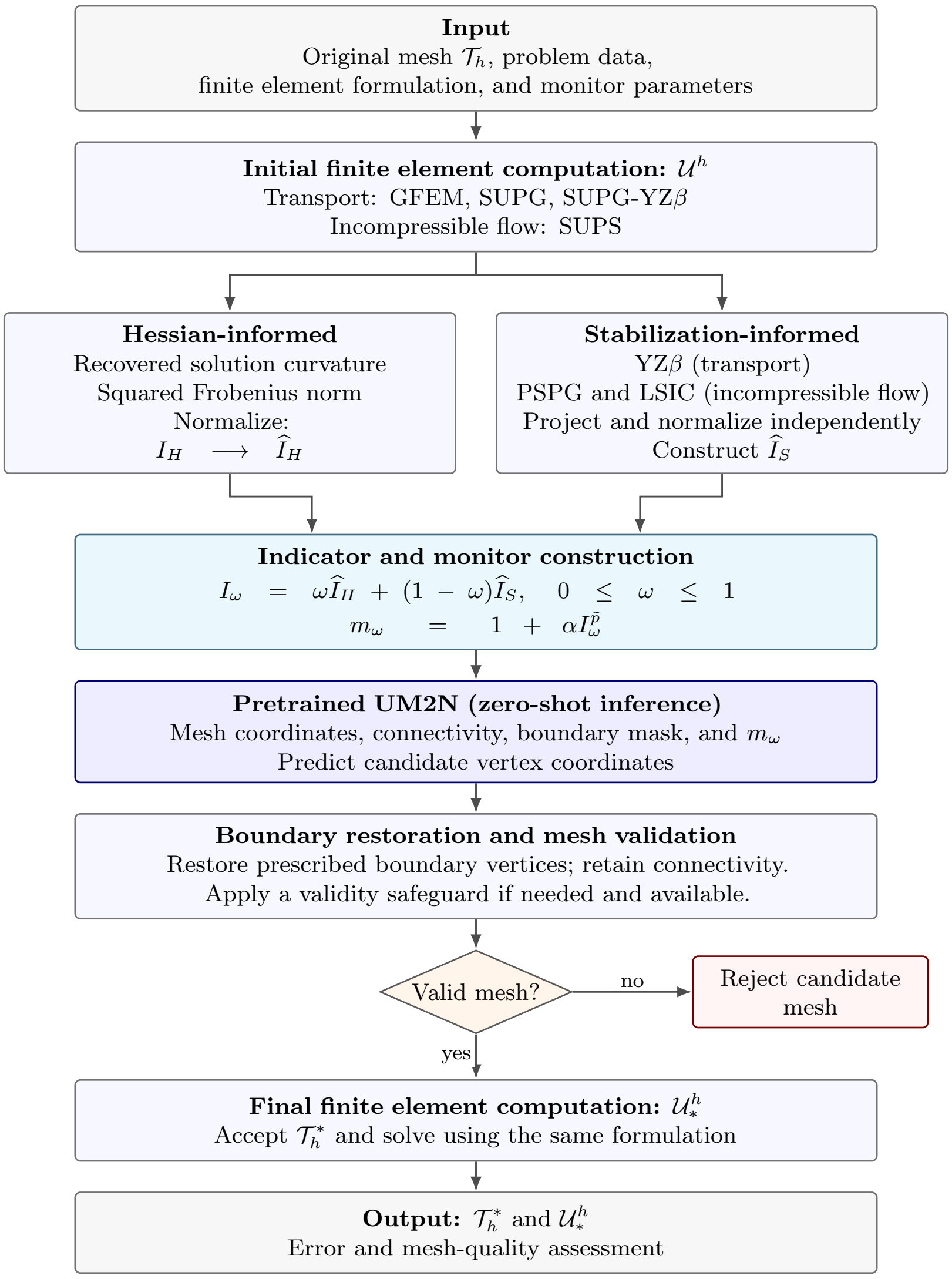

Figure~\ref{fig:workflow_um2n} illustrates the computational
workflow of the single-pass adaptation procedure described
in Algorithm~\ref{alg:zero_shot_adaptation}.
The selected finite element formulation is retained
throughout the procedure, while the pretrained UM2N model
is used exclusively to redistribute the existing mesh
vertices. The solutions obtained on the original and
adapted meshes are then compared using the error and
mesh-quality measures introduced in
Sections~\ref{sec:error_measures}
and~\ref{sec:mesh_quality}, respectively.

		\section{Numerical simulations}
		\label{sec:numerical}
		
This section assesses the proposed curvature- and
stabilization-informed neural mesh-adaptation framework
through four two-dimensional benchmark problems involving
stationary and transient convection-dominated transport
and incompressible flow. 
		
		\subsection{Test 1: Two-dimensional stationary convection-diffusion problem}
		\label{sec:test_2d_cd}
		The first test problem considers the stationary convection-diffusion
		equation~\cite{Hughes1986, john2006, Cengizci2023_rcd} with a given convection vector in order to create a numerically challenging problem, as follows:
		\begin{equation}
			-\varepsilon \Delta u
			+ \mathbf{b}\cdot\nabla u = 0
			\qquad \text{in} \quad \Omega=(0,1)\times(0,1),
			\label{eq:2d_cd}
		\end{equation}
		where
		\begin{equation}
			\mathbf{b}
			=
			\begin{bmatrix}
				\cos(-\pi/3)\\
				\sin(-\pi/3)
			\end{bmatrix}
			=
			\begin{bmatrix}
				1/2\\
				-\sqrt{3}/2
			\end{bmatrix},
			\qquad
			\varepsilon=10^{-4}.
			\label{eq:2d_cd_parameters}
		\end{equation}
		The Dirichlet boundary condition is prescribed as
		\begin{equation}
			u=g_D
			\qquad \text{on} \quad \partial\Omega,
		\end{equation}
		with
		\begin{equation}
			g_D(x_1,x_2)
			=
			\begin{cases}
				0, & x_1=1 \ \text{or}\ x_2\leq 0.7,\\
				1, & \text{otherwise}.
			\end{cases}
			\label{eq:2d_cd_bc}
		\end{equation}
		The discontinuity in the boundary data generates a
characteristic interior layer originating from $(0,0.7)$
and propagating along the convection direction. Additional
exponential boundary layers occur along the outflow
boundaries. Obviously, numerically challenging is the choice of a small diffusivity, $\varepsilon=10^{-4}$, with respect to convection vector norm, $\|\mathbf{b}\|=1$.

The problem is discretized using the GFEM, SUPG, and
SUPG-YZ$\beta$ formulations described in
Section~\ref{sec:supg_yzb}.
The original computational mesh is a structured crossed
triangular mesh with $N=128$ subdivisions in each
coordinate direction, resulting in $33025$ vertices
and $65536$ triangular elements.
Continuous piecewise-linear finite elements are employed,
yielding $33025$ degrees of freedom before the imposition
of the Dirichlet boundary conditions.
The numerical reference solution is computed using
the SUPG-YZ$\beta$ formulation on a finer crossed
triangular mesh with $N_{\mathrm{ref}}=500$.
The reference scale entering the YZ$\beta$
shock-capturing parameter is set to $\text{Y}=0.5$.
For the main hybrid-indicator computations, the common monitor
parameters $\omega=0.25$, $\alpha=2$, and $\tilde{p}=0.30$
are used for all three formulations.

\begin{figure}[!htbp]
			\centering
			\begin{subfigure}[t]{0.245\textwidth}
				\centering
				\includegraphics[width=\linewidth]
				{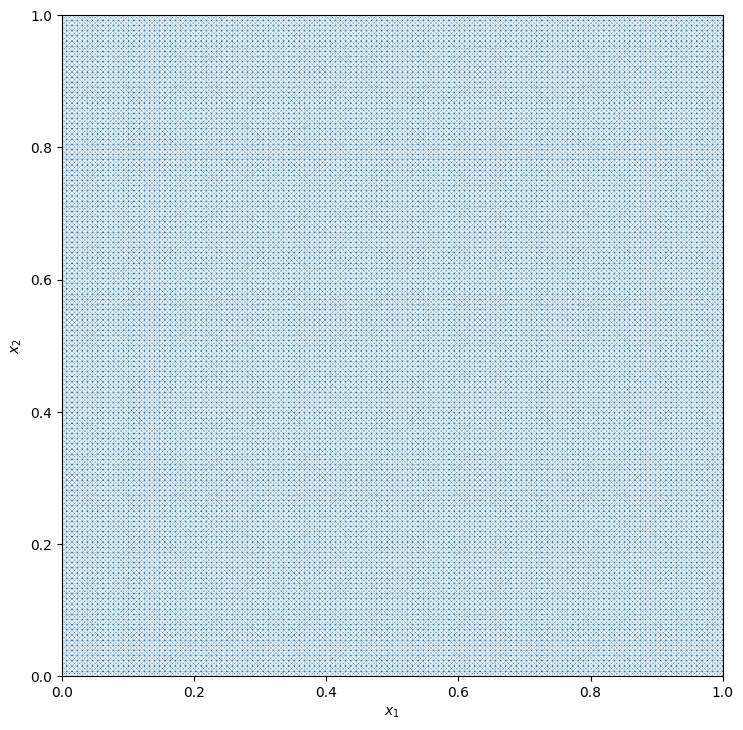}
				\caption{Original}
				\label{fig:fig_zero_a}
			\end{subfigure}
			\begin{subfigure}[t]{0.245\textwidth}
				\centering
				\includegraphics[width=\linewidth]
				{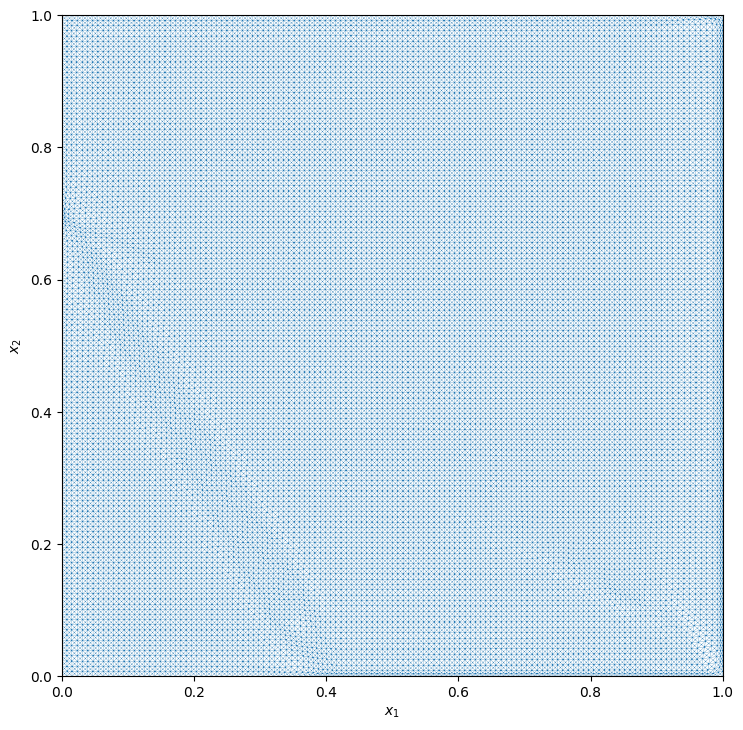}
				\caption{UM2N/GFEM}
				\label{fig:fig_zero_b}
			\end{subfigure}
            \begin{subfigure}[t]{0.245\textwidth}
				\centering
				\includegraphics[width=\linewidth]
				{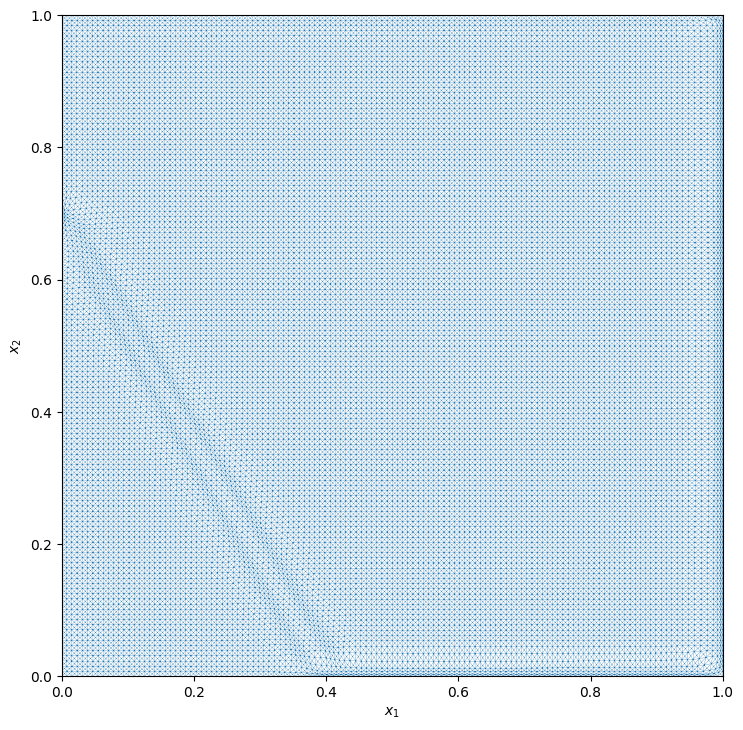}
				\caption{UM2N/SUPG}
				\label{fig:fig_zero_c}
			\end{subfigure}
            \begin{subfigure}[t]{0.245\textwidth}
				\centering
				\includegraphics[width=\linewidth]
				{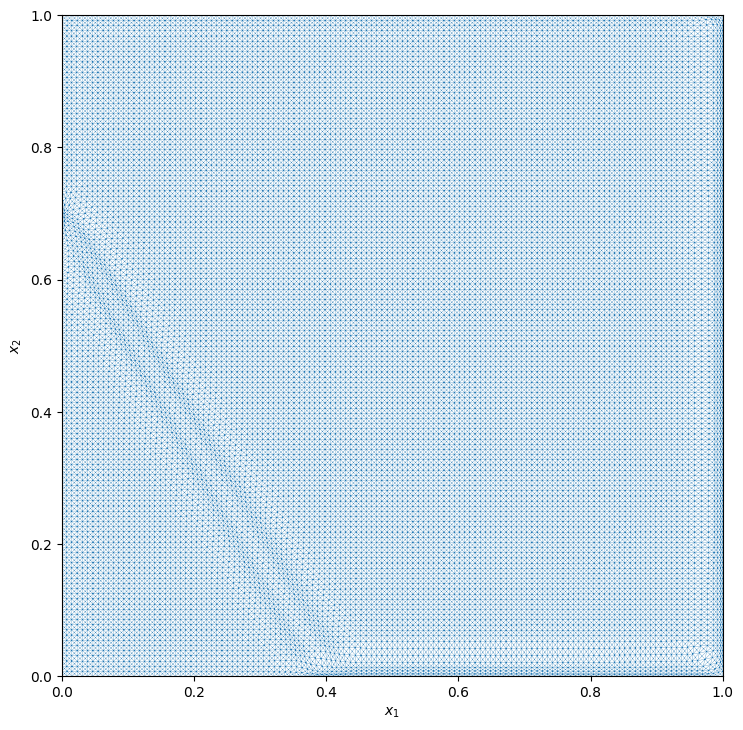}
				\caption{UM2N/SUPG-YZ$\beta$}
				\label{fig:fig_zero_d}
			\end{subfigure}
			\caption{
    Comparison of the original and formulation-specific
    UM2N-moved meshes in~\textit{Test 1}. All meshes
    contain $33025$ vertices and $65536$ triangular
    elements.
}
\label{fig:fig_zero}
		\end{figure}

Figure~\ref{fig:fig_zero} compares the original mesh
with the three UM2N-moved meshes obtained from the GFEM,
SUPG, and SUPG-YZ$\beta$ solutions.
For all three formulations, the hybrid indicator is constructed
according to Eq.~\eqref{eq:hybrid_indicator}, with
$\widehat{I}_S=\widehat{I}_{\mathrm{SC}}$ as defined in
Eq.~\eqref{eq:stabilization_indicator_combined}.
For the GFEM and SUPG solutions, the shock-capturing parameter
is evaluated a posteriori only for mesh adaptation.
While the original mesh is uniform over the computational
domain, the adapted meshes exhibit a concentration of vertices
along the characteristic interior layer originating from
$(0,0.7)$ and extending in the convection direction toward
the lower boundary.
The differences in vertex redistribution among the three
adapted meshes reflect the differences between the corresponding
original-mesh solutions, since the same indicator definitions
and monitor parameters are employed for all three formulations.
The minimum element quality decreases from $0.8660$
on the original mesh to $0.3851$, $0.3337$, and $0.3571$
on the GFEM-, SUPG-, and SUPG-YZ$\beta$-specific adapted
meshes (see Table~\ref{tab:test1_errors}), respectively. No inverted elements
are generated. We stress that stretched elements have a low quality, $q$, value; however they increase the accuracy if they are stretched along the convection \cite{dundovic2025anisotropic,jayasinghe2026metric}.

\begin{table}[!htbp]
    \centering
    \caption{
        Error measures and minimum element quality for the
        two-dimensional stationary convection-diffusion
        problem in~\textit{Test 1}.
    }
    \label{tab:test1_errors}
    \setlength{\tabcolsep}{0.8em}
    \renewcommand{\arraystretch}{1.4}
    \begin{tabular}{lrrrrr}
        \hline
        Method
        & DOFs
        & Global RMSE
        & Profile RMSE
        & Layer RMSE
        & $q_{\min}$ \\
        \hline

        GFEM
        & 33025
        & $6.0582\times10^{-2}$
        & $2.0744\times10^{-2}$
        & $4.8581\times10^{-3}$
        & 0.8660 \\

        SUPG
        & 33025
        & $2.7701\times10^{-2}$
        & $2.3271\times10^{-2}$
        & $8.9012\times10^{-3}$
        & 0.8660 \\

        SUPG-YZ$\beta$
        & 33025
        & $4.8709\times10^{-2}$
        & $3.9139\times10^{-2}$
        & $2.3476\times10^{-2}$
        & 0.8660 \\

        \hline

        UM2N/GFEM
        & 33025
        & $2.5612\times10^{-2}$
        & $2.1743\times10^{-2}$
        & $5.3023\times10^{-3}$
        & 0.3851 \\

        UM2N/SUPG
        & 33025
        & $1.0496\times10^{-2}$
        & $5.7641\times10^{-3}$
        & $6.5812\times10^{-3}$
        & 0.3337 \\

        UM2N/SUPG-YZ$\beta$
        & 33025
        & $3.7143\times10^{-2}$
        & $3.0067\times10^{-2}$
        & $1.5492\times10^{-2}$
        & 0.3571 \\

        \hline
    \end{tabular}
\end{table}		

\begin{figure}[!htbp]
			\centering
			\begin{subfigure}[t]{0.48\textwidth}
				\centering
				\includegraphics[width=\linewidth]
				{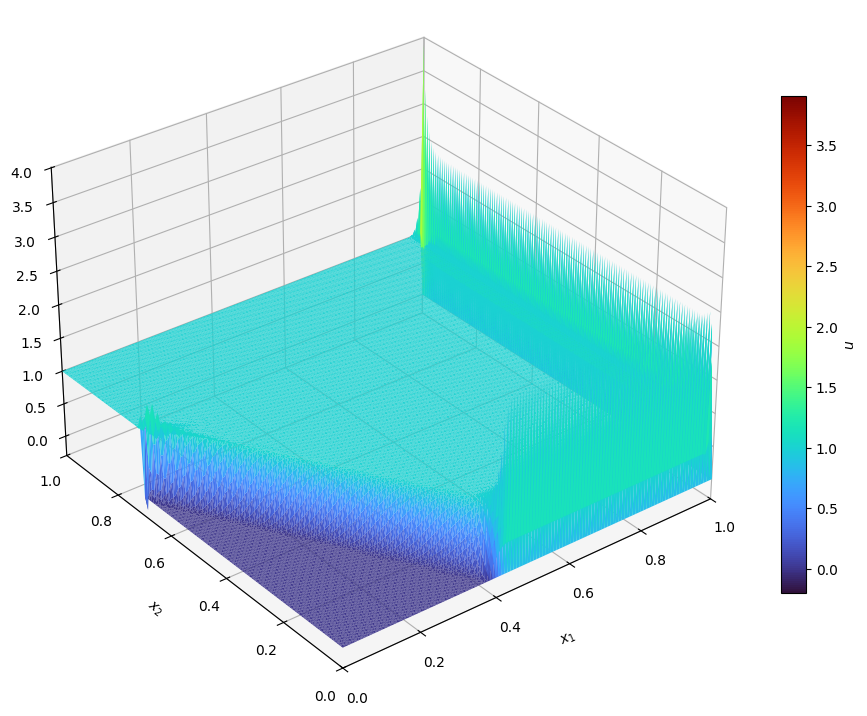}
				\caption{GFEM}
				\label{fig:fig_one_a}
			\end{subfigure}
			\hfill
			\begin{subfigure}[t]{0.48\textwidth}
				\centering
				\includegraphics[width=\linewidth]
				{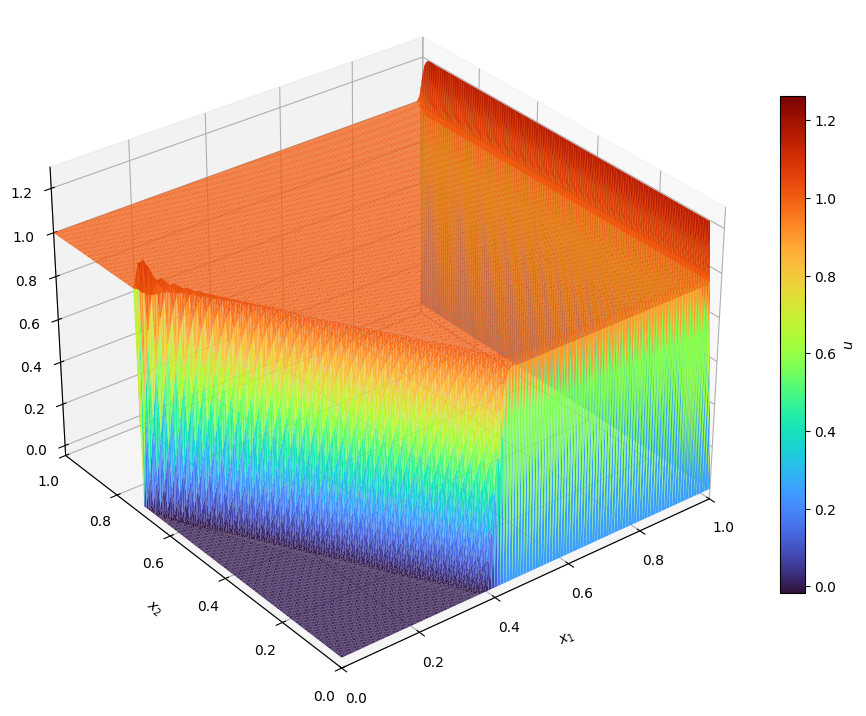}
				\caption{SUPG}
				\label{fig:fig_one_b}
			\end{subfigure}
			\hfill
			\begin{subfigure}[t]{0.48\textwidth}
				\centering
				\includegraphics[width=\linewidth]
				{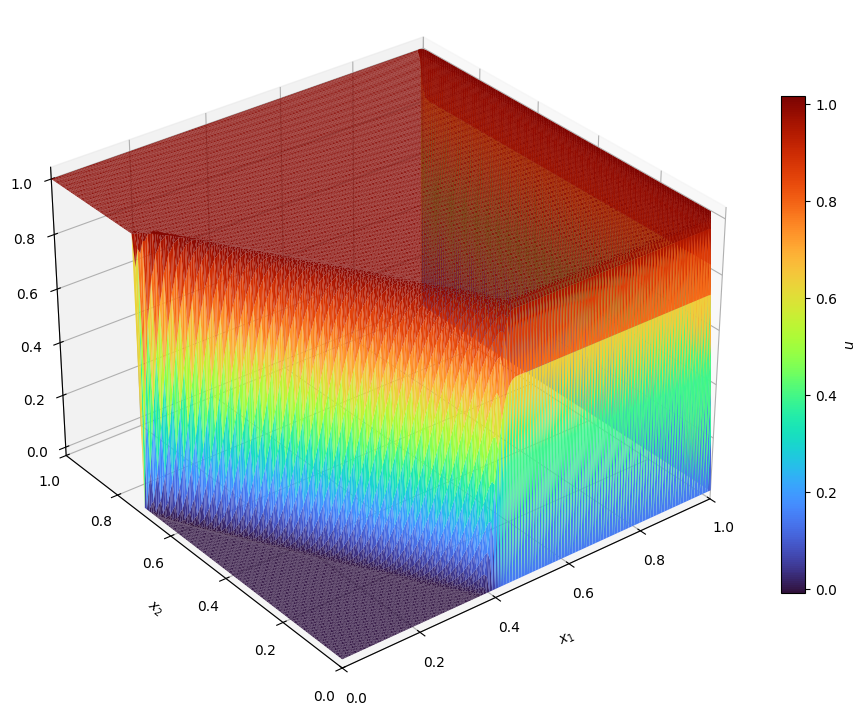}
				\caption{SUPG-YZ$\beta$}
				\label{fig:fig_one_c}
			\end{subfigure}
			\hfill
			\begin{subfigure}[t]{0.48\textwidth}
				\centering
				\includegraphics[width=\linewidth]
				{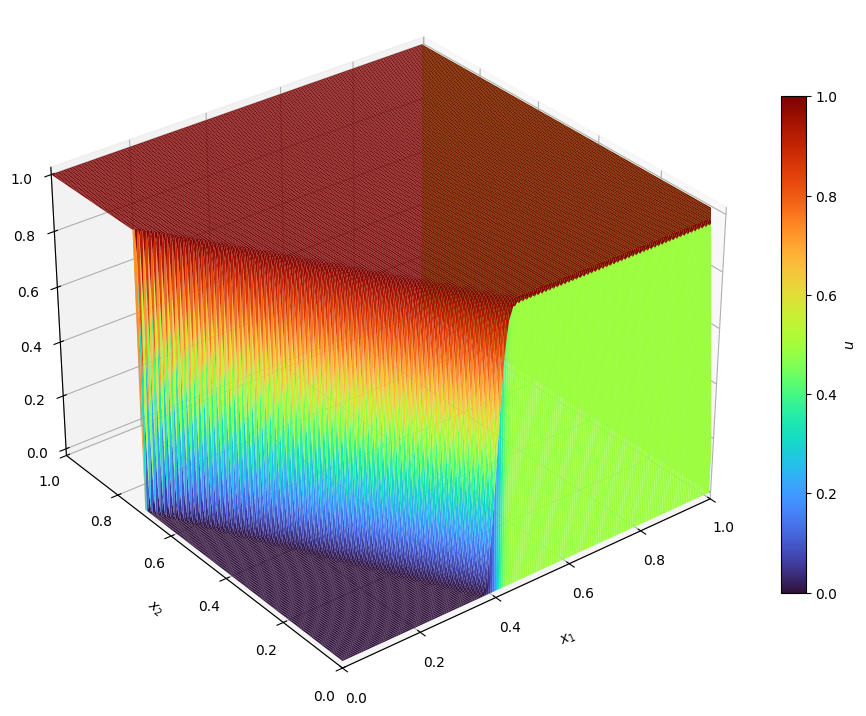}
				\caption{Reference}
				\label{fig:fig_one_d}
			\end{subfigure}
			\caption{Surface plots of the solutions in
\textit{Test~1}: (a) GFEM, (b) SUPG, and
(c) SUPG-YZ$\beta$ solutions computed on the original
mesh, together with (d) the fine-mesh reference
solution.}
\label{fig:fig_one}
		\end{figure}

        Figure~\ref{fig:fig_one} compares the solution fields obtained on the
original uniform mesh. The GFEM solution exhibits pronounced
nonphysical oscillations, particularly in the vicinity of the sharp
transition and the outflow layers. The SUPG formulation substantially
reduces these oscillations, although localized over- and undershoots
remain near the unresolved steep gradients. Adding the YZ$\beta$
shock-capturing mechanism further damps the oscillatory behavior and produces a smoother solution profile. 

\begin{figure}[!htbp]
			\centering
			\begin{subfigure}[t]{0.48\textwidth}
				\centering
				\includegraphics[width=\linewidth]
				{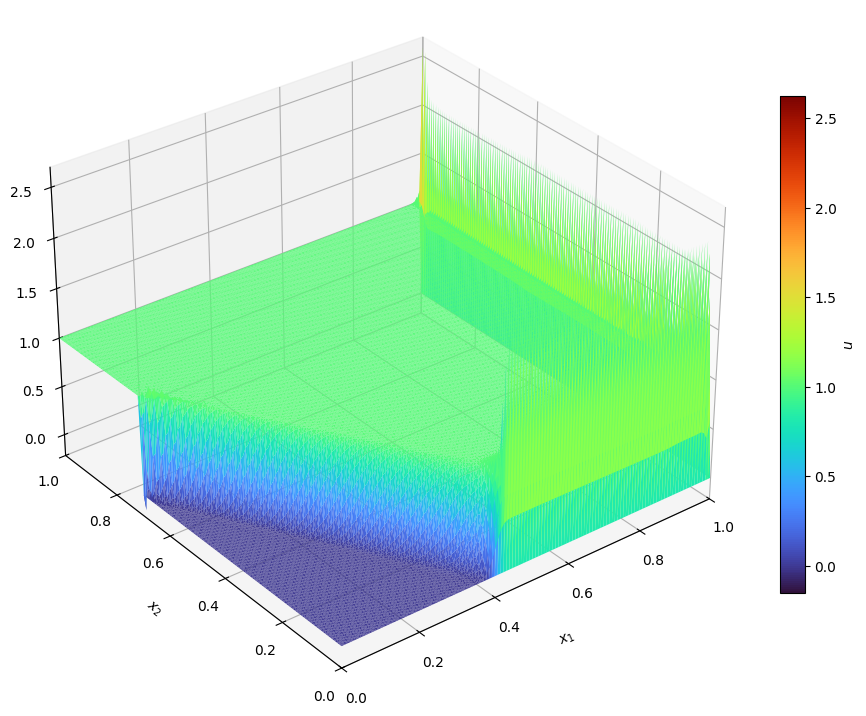}
				\caption{UM2N/GFEM}
				\label{fig:fig_two_a}
			\end{subfigure}
			\hfill
			\begin{subfigure}[t]{0.48\textwidth}
				\centering
				\includegraphics[width=\linewidth]
				{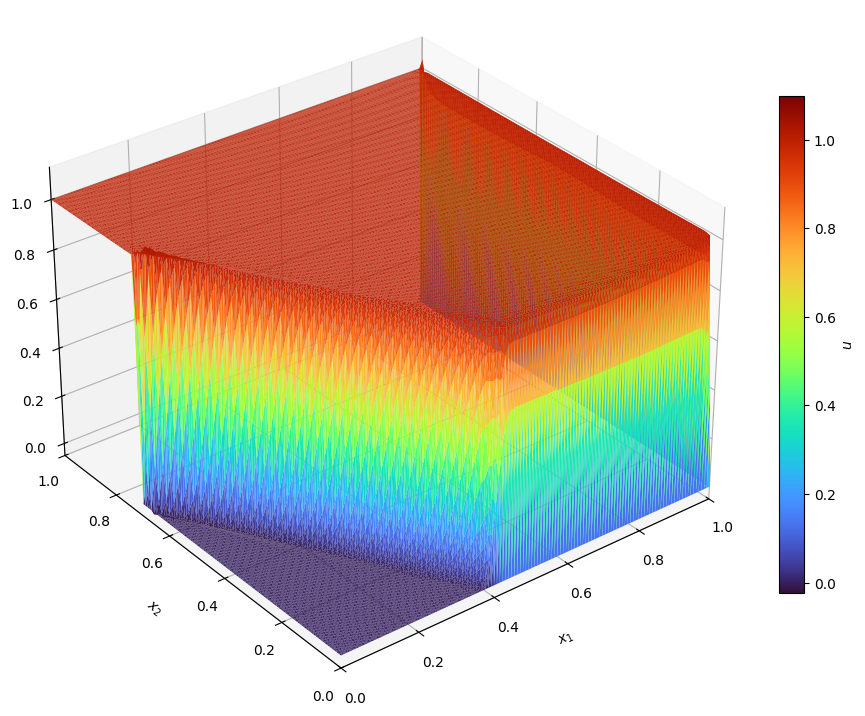}
				\caption{UM2N/SUPG}
				\label{fig:fig_two_b}
			\end{subfigure}
			\hfill
			\begin{subfigure}[t]{0.48\textwidth}
				\centering
				\includegraphics[width=\linewidth]
				{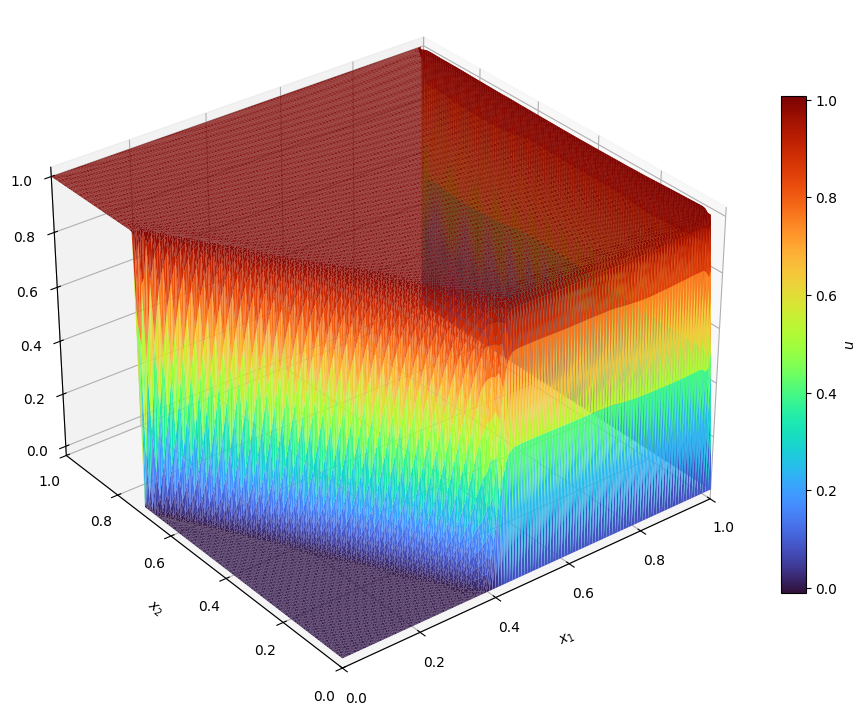}
				\caption{UM2N/SUPG-YZ$\beta$}
				\label{fig:fig_two_c}
			\end{subfigure}
			\caption{Surface plots of the solutions in
\textit{Test~1} recomputed on the formulation-specific
UM2N-moved meshes:
(a) GFEM, (b) SUPG, and (c) SUPG-YZ$\beta$.}
			\label{fig:fig_two}
		\end{figure}

		The solutions recomputed on the formulation-specific UM2N-moved meshes are shown in
Figure~\ref{fig:fig_two}. The effect of the redistributed spatial
resolution is most evident in the stabilized solutions.
In particular, UM2N/SUPG provides a noticeably sharper
representation of the interior transition and reduces the
pronounced overshoots observed for SUPG on the original mesh,
although localized nonphysical oscillations persist.
The UM2N/SUPG-YZ$\beta$ solution likewise exhibits a sharper
transition than its original-mesh counterpart as a result of
the increased mesh concentration in the layer region.
The UM2N/GFEM solution, however, continues to exhibit
pronounced oscillatory behavior despite the redistribution
of spatial resolution, indicating that mesh adaptation alone
does not eliminate the need for stabilization in this
strongly convection-dominated regime.

\begin{figure}[!htbp]
			\centering
			\begin{subfigure}[t]{0.8\textwidth}
				\centering
				\includegraphics[width=\linewidth]
				{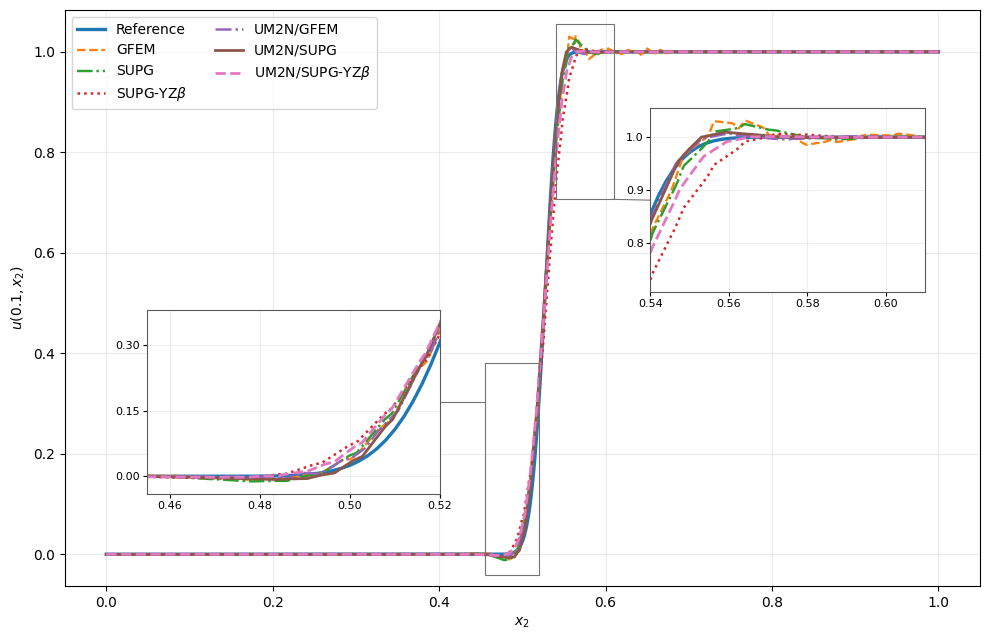}
				\caption{Along $x_1=0.1$}
				\label{fig:fig_three_a}
			\end{subfigure}
			\hfill
			\begin{subfigure}[t]{0.8\textwidth}
				\centering
				\includegraphics[width=\linewidth]
				{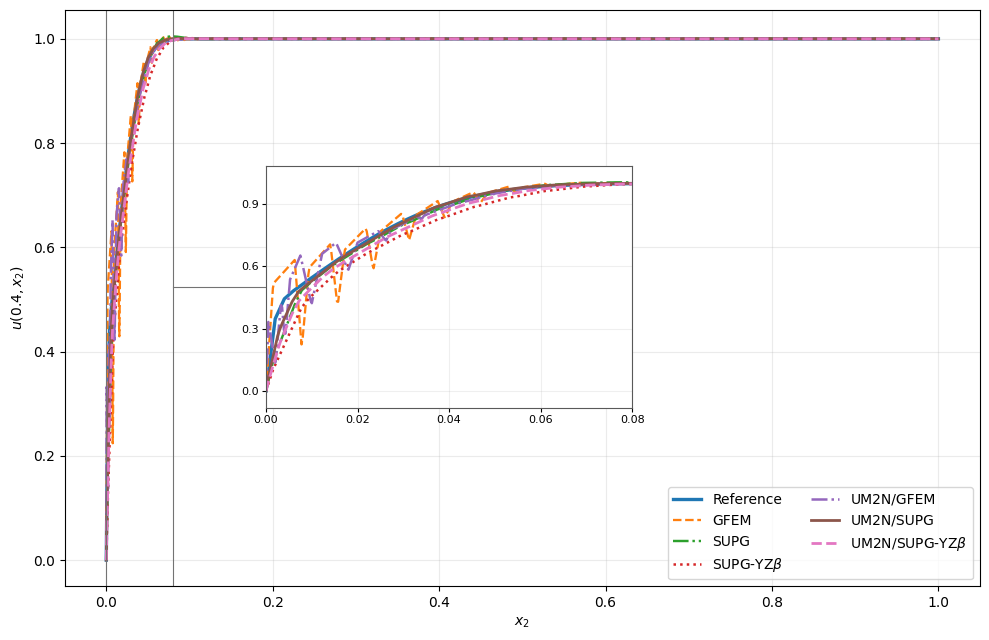}
				\caption{Along $x_1=0.4$}
				\label{fig:fig_three_b}
			\end{subfigure}
			\caption{
				Comparison of the GFEM, SUPG, SUPG-YZ$\beta$,
    UM2N/GFEM, UM2N/SUPG, UM2N/SUPG-YZ$\beta$,
    and reference solutions along selected vertical lines in~\textit{Test 1}.
			}
			\label{fig:fig_three_v}
		\end{figure}

\begin{figure}[!htbp]
			\centering
			\begin{subfigure}[t]{0.8\textwidth}
				\centering
				\includegraphics[width=\linewidth]
				{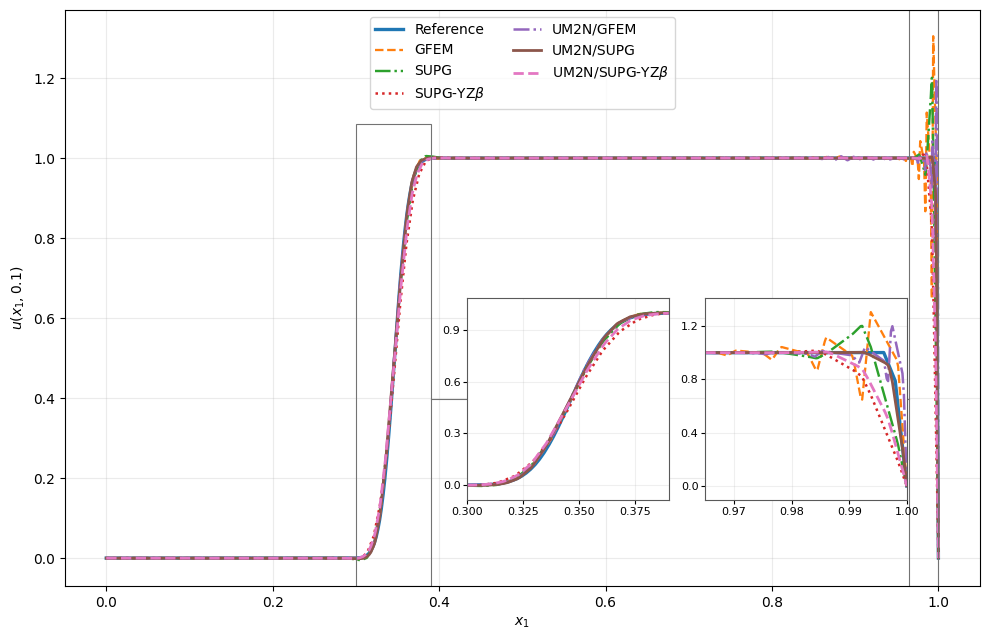}
				\caption{Along $x_2=0.1$}
				\label{fig:fig_three_c}
			\end{subfigure}
			\hfill
			\begin{subfigure}[t]{0.8\textwidth}
				\centering
				\includegraphics[width=\linewidth]
				{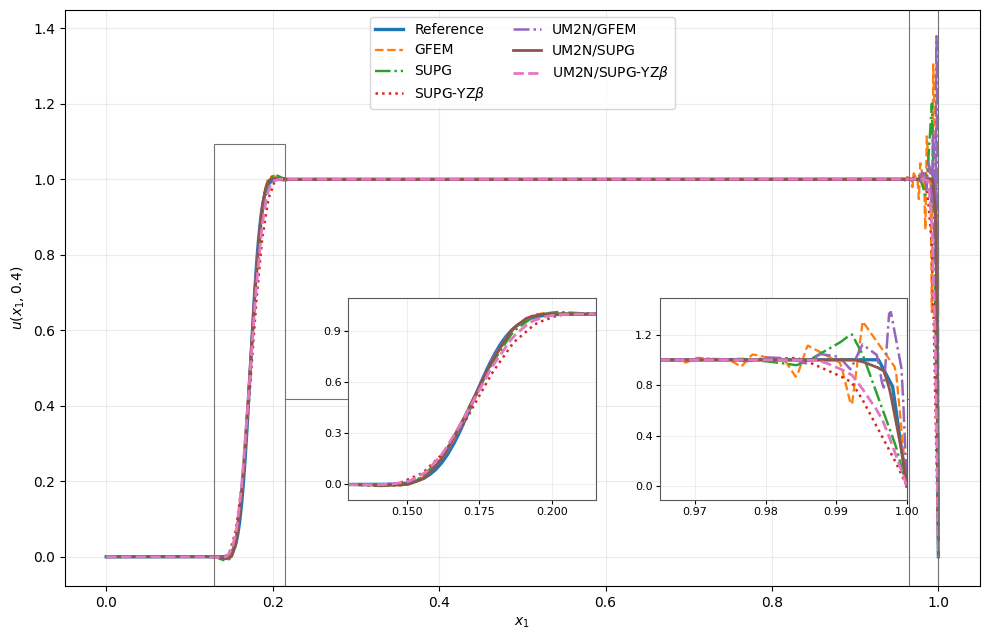}
				\caption{Along $x_2=0.4$}
				\label{fig:fig_three_d}
			\end{subfigure}
			\caption{
				Comparison of the GFEM, SUPG, SUPG-YZ$\beta$,
    UM2N/GFEM, UM2N/SUPG, UM2N/SUPG-YZ$\beta$,
    and reference solutions along selected horizontal lines in~\textit{Test 1}.
			}
			\label{fig:fig_three_h}
		\end{figure}

		Figures~\ref{fig:fig_three_v}, \ref{fig:fig_three_h} present a more detailed comparison through
		one-dimensional solution profiles. Along $x_1=0.1$, where the vertical
		line crosses the characteristic interior layer, the UM2N-based solutions
		reproduce the sharp transition more closely than their original-mesh
		counterparts, with UM2N/SUPG showing particularly close agreement with
		the reference profile. Along $x_1=0.4$, the characteristic layer has
		approached the lower boundary, and the principal differences are therefore
		confined to a relatively narrow region near the boundary. The horizontal profiles at $x_2=0.1$ and $x_2=0.4$
        similarly illustrate the improved resolution of the
        interior transition achieved by the stabilized
        formulations after mesh movement.
		Near the right outflow boundary, the GFEM and SUPG solutions exhibit
		localized oscillatory behavior, whereas the SUPG-YZ$\beta$-stabilized
		solutions remain more strongly damped. The profile comparisons show that the benefits of UM2N
mesh redistribution are concentrated near sharp solution
features rather than distributed uniformly throughout
the domain.

       \begin{figure}[!htbp]
    \centering
    \includegraphics[width=0.95\textwidth]
    {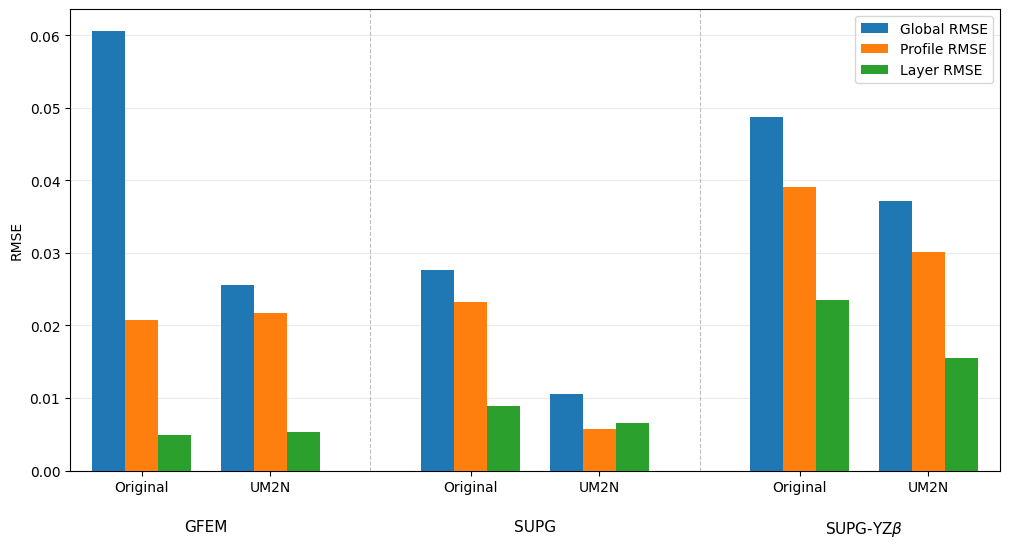}
    \caption{
        Comparison of global, profile, and layer RMSE values in~\textit{Test 1}
        for the GFEM, SUPG, and SUPG-YZ$\beta$ formulations on the
        original mesh and their respective formulation-specific
        UM2N-moved meshes.
    }
    \label{fig:test1_rmse_comparison}
\end{figure}
The global RMSE is evaluated on a common
$301\times301$ uniformly distributed interior sampling grid.
The profile RMSE is evaluated at $4001$ uniformly
distributed points along $x_2=0.1$.
The layer RMSE is evaluated using
the subset of these points satisfying
\[
    |x_1-x_c|\leq0.1,
    \qquad
    x_c=\frac{0.7-0.1}{\sqrt{3}},
\]
where $x_c$ denotes the intersection of the
characteristic interior layer with the selected
horizontal profile.

As shown in Table~\ref{tab:test1_errors} and Figure~\ref{fig:test1_rmse_comparison},
formulation-specific mesh adaptation may improve
solution accuracy without increasing the number of
degrees of freedom. We emphasize that no fine-tuning is used and mesh movement has been conducted by the (same) pre-trained weights in the machine learning model. For GFEM, mesh movement reduces the global RMSE from
$6.0582\times10^{-2}$ to $2.5612\times10^{-2}$,
corresponding to a $57.7\%$ reduction.
However, the profile and layer RMSE values increase by
$4.8\%$ and $9.1\%$, respectively, indicating that an
improvement in global accuracy does not necessarily imply
improved local accuracy. The numerical oscillations are not damped with smaller elements; hence, a local accuracy increase is not possible. 
For SUPG, mesh movement reduces the global RMSE from
$2.7701\times10^{-2}$ to $1.0496\times10^{-2}$,
corresponding to a $62.1\%$ reduction.
The profile RMSE decreases by $75.2\%$, from
$2.3271\times10^{-2}$ to $5.7641\times10^{-3}$,
while the layer RMSE decreases by $26.1\%$.
Consistent improvements are also observed for SUPG-YZ$\beta$,
with reductions of $23.7\%$, $23.2\%$, and $34.0\%$
in the global, profile, and layer RMSE values, respectively.
Among the considered formulations, UM2N/SUPG yields the
lowest global and profile RMSE values. The local accuracy is possible by using smaller elements where needed. We emphasize that the stabilization terms get smaller in the case of elements getting smaller.

The error measures in
Table~\ref{tab:test1_errors} and
Figure~\ref{fig:test1_rmse_comparison}
are evaluated relative to a fine-mesh numerical
reference solution rather than an analytical solution.
They should therefore be interpreted in conjunction
with the solution fields and the profile comparisons
in Figures~\ref{fig:fig_three_v}
and~\ref{fig:fig_three_h}.
For example, the original-mesh GFEM solution yields the lowest
layer RMSE among the six coarse-mesh solutions, but this does not
indicate superior overall accuracy, since it exhibits pronounced
nonphysical oscillations and the largest global RMSE. Although neural mesh adaptation substantially reduces
the global error of GFEM, localized oscillations remain
present in the UM2N/GFEM solution.

The SUPG solutions yield lower global, profile, and
layer RMSE values than the SUPG-YZ$\beta$ solutions,
both before and after mesh adaptation. However, the SUPG formulation does not inherently
guarantee non-negativity or the satisfaction of
a discrete maximum principle.
As illustrated in
Figures~\ref{fig:fig_three_v}, \ref{fig:fig_three_h}, localized undershoots and
overshoots persist even after mesh movement.
In order to further quantify this behavior, the minimum and maximum
nodal solution values are reported in
Table~\ref{tab:test1_solution_bounds}.
For the present problem, the physically admissible solution
is expected to satisfy $0\leq u\leq1$.
Neural mesh adaptation reduces the maximum overshoot for
all three formulations. However, for both SUPG and
SUPG-YZ$\beta$, this improvement is accompanied by a slight
increase in the magnitude of the minimum undershoot.
\begin{table}[!htbp]
    \centering
    \caption{
        Minimum and maximum nodal solution values for the
        original and formulation-specific UM2N-moved meshes
        in~\textit{Test 1}.
    }
    \label{tab:test1_solution_bounds}
    \setlength{\tabcolsep}{0.8em}
    \renewcommand{\arraystretch}{1.4}
    \begin{tabular}{lcc}
        \hline
        Method & $u_{\min}$ & $u_{\max}$ \\
        \hline

        GFEM
        & $-1.9995\times10^{-1}$
        & 3.905699 \\

        SUPG
        & $-1.6504\times10^{-2}$
        & 1.262185 \\

        SUPG-YZ$\beta$
        & $-7.0126\times10^{-3}$
        & 1.016239 \\

        \hline

        UM2N/GFEM
        & $-1.5073\times10^{-1}$
        & 2.624383 \\

        UM2N/SUPG
        & $-2.3366\times10^{-2}$
        & 1.098558 \\

        UM2N/SUPG-YZ$\beta$
        & $-1.0369\times10^{-2}$
        & 1.007471 \\

        \hline

        Reference
        & $-1.0747\times10^{-3}$
        & 1.001451 \\

        \hline
    \end{tabular}
\end{table}
Nevertheless, the YZ$\beta$ shock-capturing mechanism
provides stronger suppression of nonphysical oscillations,
both on the original mesh and on the corresponding
UM2N-moved mesh. In particular, UM2N/SUPG-YZ$\beta$
exhibits the smallest maximum overshoot among the six
coarse-mesh solutions, although its RMSE values remain
higher than those of UM2N/SUPG. Neural mesh adaptation and discontinuity capturing
thus play complementary roles.

\begin{figure}[!htbp]
    \centering
    \begin{subfigure}[t]{0.98\textwidth}
        \centering
        \includegraphics[width=\linewidth]
        {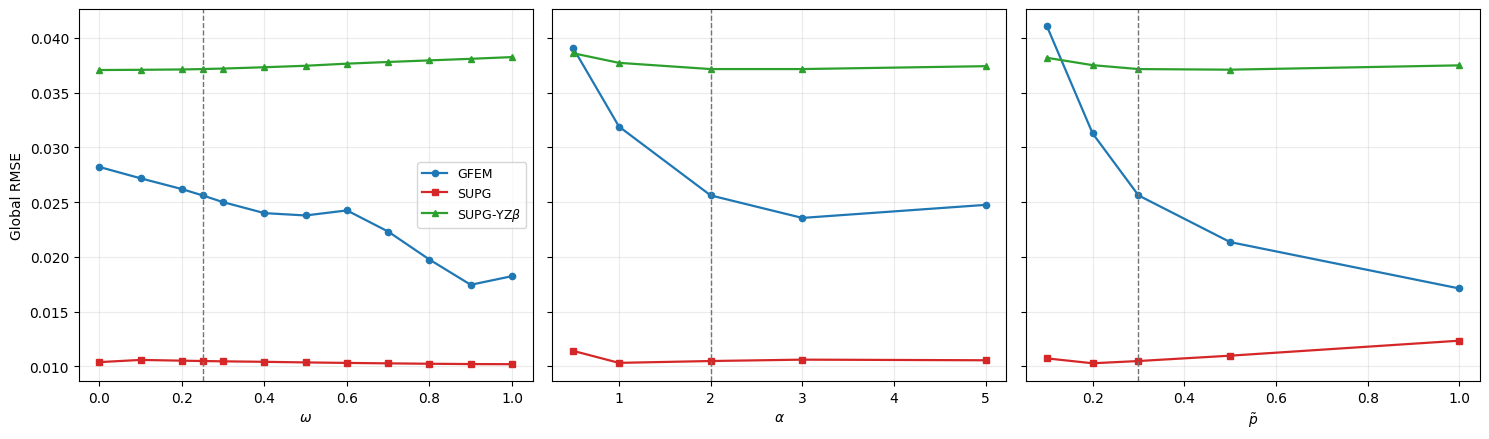}
        \caption{Global RMSE}
        \label{fig:test1_sensitivity_rmse}
    \end{subfigure}

    \medskip

    \begin{subfigure}[t]{0.98\textwidth}
        \centering
        \includegraphics[width=\linewidth]
        {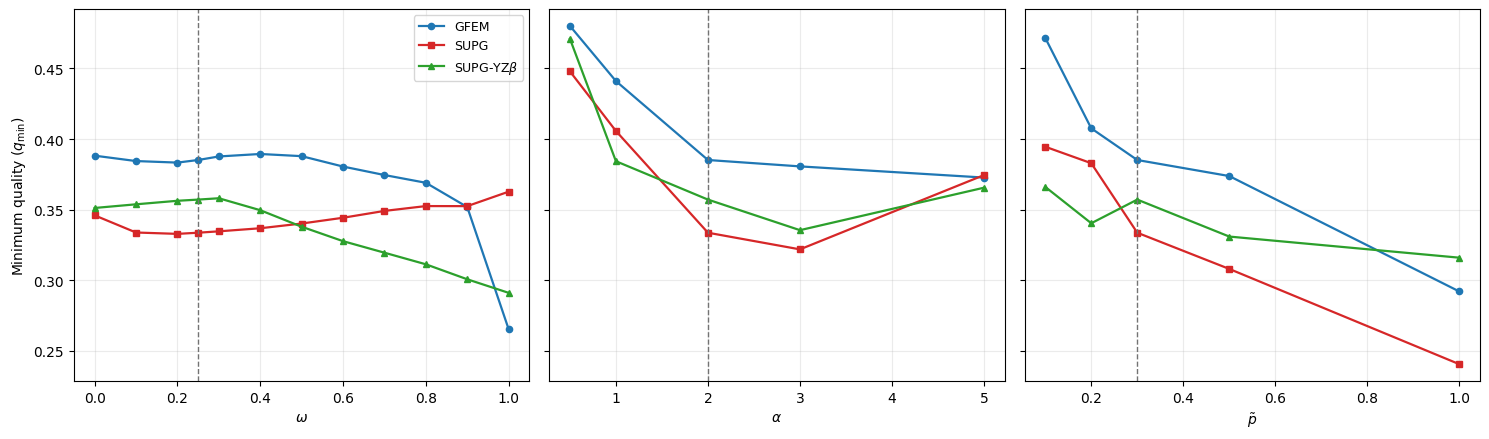}
        \caption{Minimum element quality}
        \label{fig:test1_sensitivity_qmin}
    \end{subfigure}
    \caption{
        Sensitivity of the global RMSE and minimum element quality
        to the monitor parameters $\omega$, $\alpha$, and $\tilde{p}$
        in~\textit{Test 1}. 
    }
    \label{fig:test1_sensitivity}
\end{figure}

The effects of the monitor parameters are investigated through
independent variations of $\omega$, $\alpha$, and $\tilde{p}$,
including the limiting cases $\omega=0$ (stabilization-only)
and $\omega=1$ (Hessian-only). Figure~\ref{fig:test1_sensitivity}
presents the global RMSE and minimum element quality obtained
in sensitivity computations. For GFEM, the lowest global
RMSE in the $\omega$ sweep is obtained at $\omega=0.90$
($1.7453\times10^{-2}$), with $q_{\min}=0.3519$.
The Hessian-only indicator yields a lower global RMSE than the
hybrid indicator, but also a substantially lower minimum element
quality ($0.2654$ versus $0.3852$). For SUPG, the Hessian-only
indicator yields both the lowest global RMSE
($1.0207\times10^{-2}$) and the highest minimum element quality
($0.3627$) in the $\omega$ sweep. For SUPG-YZ$\beta$, the
stabilization-only indicator yields the lowest global RMSE
($3.7054\times10^{-2}$), whereas the hybrid indicator with
$\omega=0.25$ yields a lower layer RMSE and higher minimum
element quality than either limiting case.

The effects of the monitor amplitude and exponent
on accuracy and mesh quality also depend on the
finite element formulation. For example,
increasing $\tilde{p}$ from $0.30$ to $1.0$ reduces the GFEM global
RMSE from $2.5612\times10^{-2}$ to $1.7117\times10^{-2}$, but
reduces $q_{\min}$ from $0.3852$ to $0.2921$. For SUPG,
$\alpha=1$ yields a lower global RMSE and higher minimum element
quality than $\alpha=2$, but a slightly higher profile RMSE.
The common parameter configuration used in the main
computations does not necessarily minimize individual
error measures for each formulation.

		\subsection{Test 2: Two-dimensional transient viscous Burgers problem}
		\label{sec:test_burgers}
		The second test problem considers the two-dimensional coupled viscous Burgers
		equations~\cite{Fletcher1983, Cengizci2023amc} for a velocity field $(u,v)$ with components in $x_1,x_2$, as follows: 
			\begal\label{eq:burgers}
				\frac{\partial u}{\partial t}
				+u\frac{\partial u}{\partial x_1}
				+v\frac{\partial u}{\partial x_2}
				-\frac{1}{\mathrm{Re}}\Delta u &= 0,
				\\
				\frac{\partial v}{\partial t}
				+u\frac{\partial v}{\partial x_1}
				+v\frac{\partial v}{\partial x_2}
				-\frac{1}{\mathrm{Re}}\Delta v &= 0,				
			\alend
		where a computational domain is defined as
$\Omega=(0,1)\times(0,1)$. For the application of the formulation
introduced in Section~\ref{sec:supg_yzb} to this coupled
system, the discrete convective field is taken as
$\mathbf{b}^h=(u^h,v^h)^T$, and the diffusion coefficient
is $\varepsilon=\nu=1/\mathrm{Re}$. The SUPG and residual-based
YZ$\beta$ contributions are evaluated component-wise
for the $u$- and $v$-equations. The component-wise
shock-capturing parameters are combined at the
mesh-adaptation stage according to
Eq.~\eqref{eq:sc_indicator_vector}.
        
        This nonlinear time-dependent problem provides a substantially different test
		from the stationary scalar transport problem since the convection field is
		solution-dependent and the steep solution structure evolves in time. Following Fletcher~\cite{Fletcher1983}, an analytical solution is
		available to construct by prescribing the initial and Dirichlet boundary conditions at $t=0$ by means of this solution:
			\begal\label{eq:burgers_exact}
				u(x_1,x_2,t)
				&=
				\frac{3}{4}
				-
				\frac{1}{
					4\left[
					1+\exp\left(
					\frac{\mathrm{Re}}{32}(4x_2-4x_1-t)
					\right)
					\right]},
				\\
				v(x_1,x_2,t)
				&=
				\frac{3}{4}
				+
				\frac{1}{
					4\left[
					1+\exp\left(
					\frac{\mathrm{Re}}{32}(4x_2-4x_1-t)
					\right)
					\right]}.
			\alend
		We use the latter solution as the reference to obtain numerical error accurately.
		
	The computations are performed on a structured crossed
triangular mesh with $N=64$ subdivisions in each coordinate
direction, resulting in $8321$ vertices and $16384$
triangular elements. Continuous piecewise-linear finite
elements are employed for both solution components,
yielding $16642$ degrees of freedom before the imposition
of the Dirichlet boundary conditions.
The Reynolds number and final time are set to
$\mathrm{Re}=10^4$ and $t_\mathrm{f}=2$, respectively.
The temporal derivative is discretized using BDF1,
as described in Section~\ref{sec:time_discretization},
with $\varDelta t=5\times10^{-3}$, corresponding to
$400$ time steps. The reference values in the YZ$\beta$ mechanism are set as $\text{Y}_u = \text{Y}_v=0.1$.
For the main hybrid-indicator computations, the same monitor parameters as in
Section~\ref{sec:test_2d_cd}, that is, $\omega=0.25$,
$\alpha=2$, and $\tilde{p}=0.30$, are used.

Since the transition layer moves throughout the
computational domain, three mesh-adaptation strategies
are considered: Final-Time (FT), Time-Aggregated (TA), and
periodic online adaptation. For FT adaptation,
the Hessian-informed contribution is evaluated from the
solution at $t=t_\mathrm{f}$, whereas the stabilization-informed
contribution is evaluated using the solutions at
$t=t_\mathrm{f}$ and $t=t_\mathrm{f}-\varDelta t$, thereby retaining the
temporal contribution in the BDF1 residual.
The hybrid indicator and monitor
are denoted by
\begin{equation}
    I_{\omega}^{\mathrm{FT}}(\mathbf{x})
    =
    I_\omega(\mathbf{x},t_\mathrm{f}),
    \qquad
    m_\omega^{\mathrm{FT}}(\mathbf{x})
    =
    1+\alpha
    \left[I_{\omega}^{\mathrm{FT}}(\mathbf{x})\right]^{\tilde{p}}.
    \label{eq:burgers_ft_monitor}
\end{equation}
In order to incorporate information from different stages of the
solution evolution, hybrid indicators are constructed at
a set of selected time instants
$\{t_j\}_{j=1}^{N_a}$.
In this benchmark, $N_a=16$ time levels
are selected uniformly over $(0,t_\mathrm{f}]$ according to
$t_j=j \times t_\mathrm{f}/16$, $j=1,\ldots,16$.
At each selected time level, the curvature- and
stabilization-informed contributions are normalized
independently before constructing the hybrid indicator.
The time-aggregated indicator is obtained by taking
the point-wise maximum of the hybrid indicators at the sampled times:
\begin{equation}
    I_{\omega}^{\mathrm{TA}}(\mathbf{x})
    =
    \max_{1\leq j\leq N_a}
    I_\omega(\mathbf{x},t_j).
    \label{eq:burgers_ta_indicator}
\end{equation}
The monitor is defined as
\begin{equation}
    m_\omega^{\mathrm{TA}}(\mathbf{x})
    =
    1+\alpha
    \left[I_{\omega}^{\mathrm{TA}}(\mathbf{x})\right]^{\tilde{p}}.
    \label{eq:burgers_ta_monitor}
\end{equation}
The TA strategy with these 16 sampling times is denoted by TA16.
For both FT and TA16, the complete transient problem is recomputed
on the resulting fixed adapted mesh. In the online strategy,
mesh adaptation is performed every $25$ time steps, corresponding
to an adaptation interval of $0.125$, following Algorithm~\ref{alg:online_adaptation}.
The final mesh update at $t=t_\mathrm{f}$ is retained for diagnostic
purposes only. The reported final-time solution and its mesh
therefore correspond to the computation before this final update.

\begin{figure}[!htbp]
		\centering
		\begin{subfigure}[t]{0.245\textwidth}
			\centering
			\includegraphics[width=\linewidth]
			{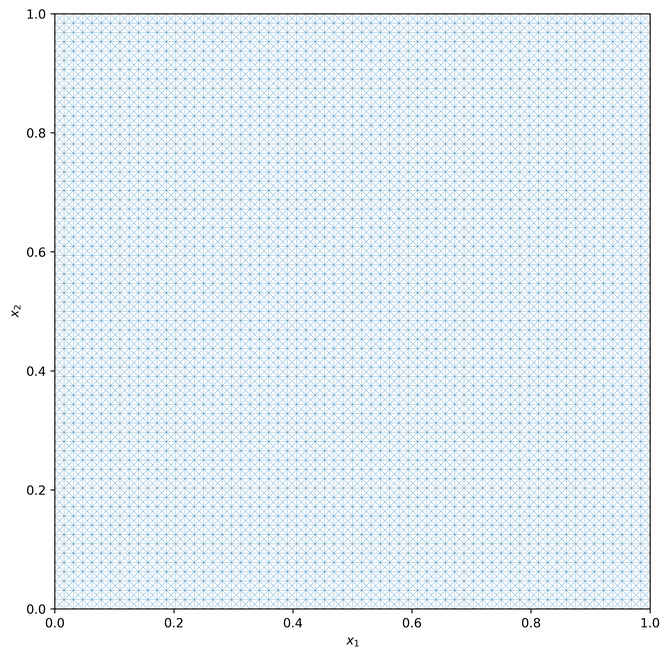}
			\caption{Original}
			\label{fig:fig_four_a}
		\end{subfigure}
		\begin{subfigure}[t]{0.245\textwidth}
			\centering
			\includegraphics[width=\linewidth]
			{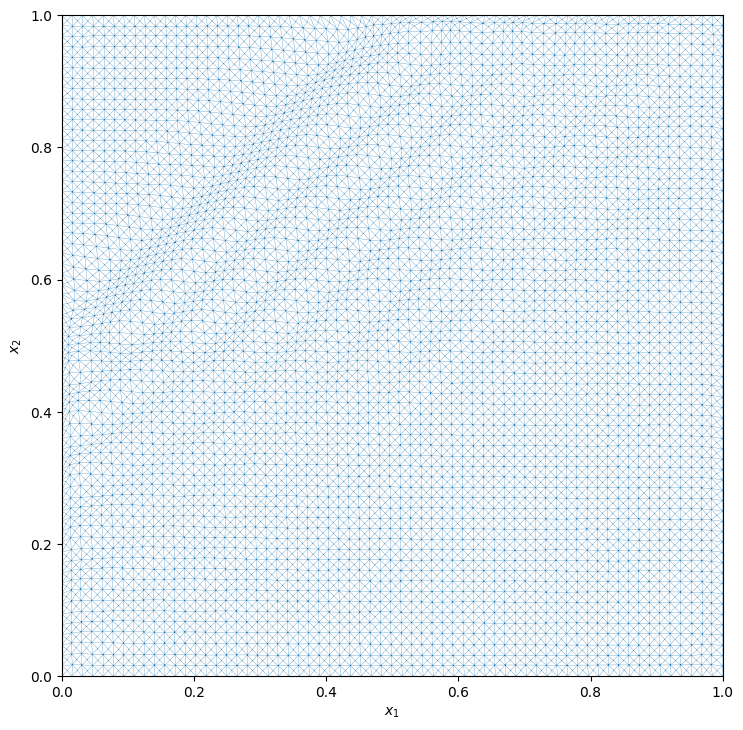}
			\caption{UM2N/GFEM}
			\label{fig:fig_four_b}
		\end{subfigure}
        \begin{subfigure}[t]{0.245\textwidth}
			\centering
			\includegraphics[width=\linewidth]
			{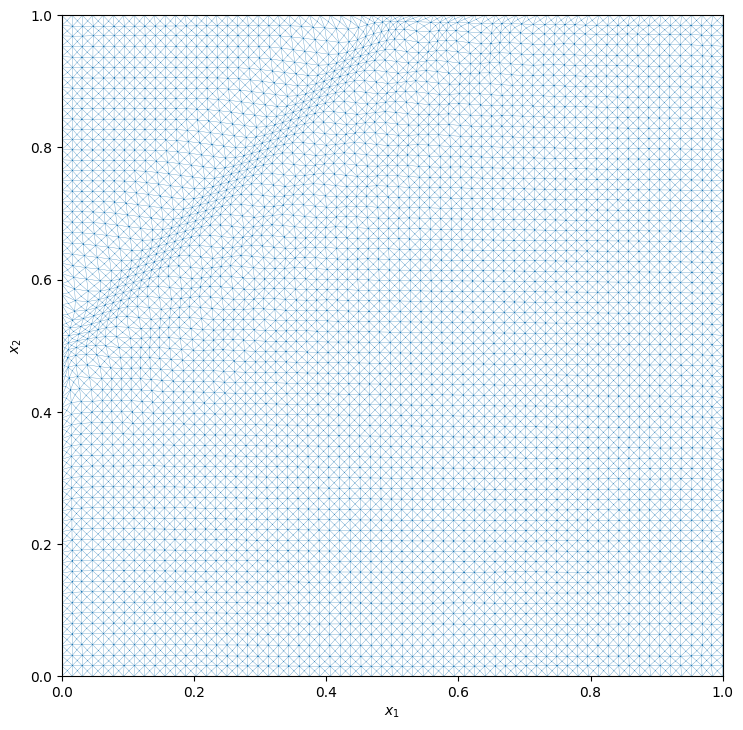}
			\caption{UM2N/SUPG}
			\label{fig:fig_four_c}
		\end{subfigure}
        \begin{subfigure}[t]{0.245\textwidth}
			\centering
			\includegraphics[width=\linewidth]
			{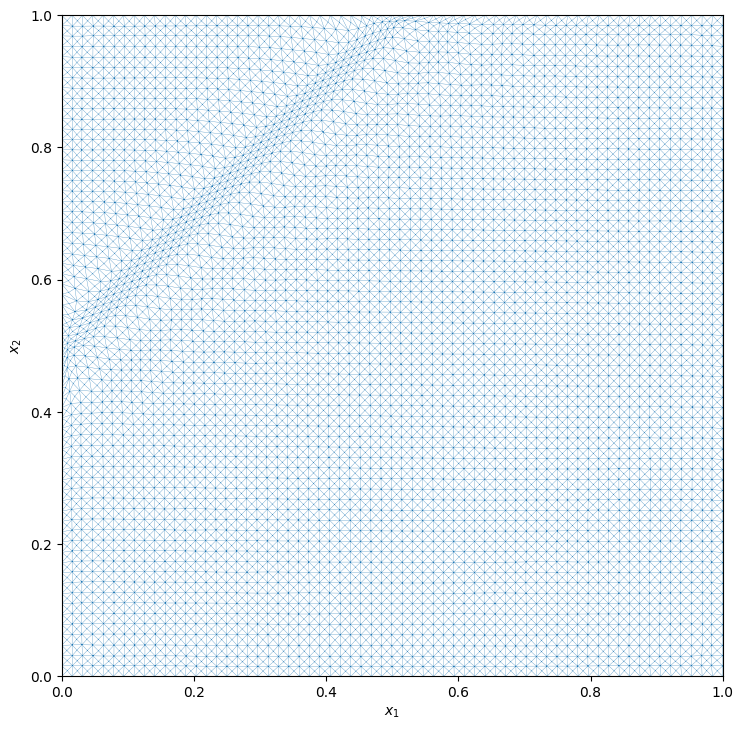}
			\caption{UM2N/SUPG-YZ$\beta$}
			\label{fig:fig_four_d}
		\end{subfigure}
		\caption{
    Comparison of the original mesh and the formulation-specific
    UM2N-moved meshes obtained using final-time adaptation
    in~\textit{Test 2}.
    All meshes contain $8321$ vertices and $16384$ triangular
    elements.
}
		\label{fig:fig_four}
	\end{figure}

Figure~\ref{fig:fig_four} compares the original uniform mesh
with the formulation-specific meshes predicted by the pretrained
UM2N model using the final-time adaptation indicators.
The moved meshes exhibit a clear redistribution of vertices
toward the diagonal region occupied by the steep transition
in the final-time solution. However, the effect of spurious oscillations in the GFEM computations can also be observed in the corresponding moved mesh (see Figure~\ref{fig:fig_four_b}). As reported in Table~\ref{tab:burgers_errors}, the redistribution
of vertices reduces the minimum element quality from $0.8660$
on the original mesh to values ranging from $0.3400$ to $0.4973$
on the final-time-adapted meshes.
Nevertheless, the mean element quality values
remain within the narrow range of $0.8544$--$0.8554$.
	
\begin{figure}[!htbp]
    \centering
    \begin{minipage}{0.45\textwidth}
        \centering
        \includegraphics[width=\linewidth]{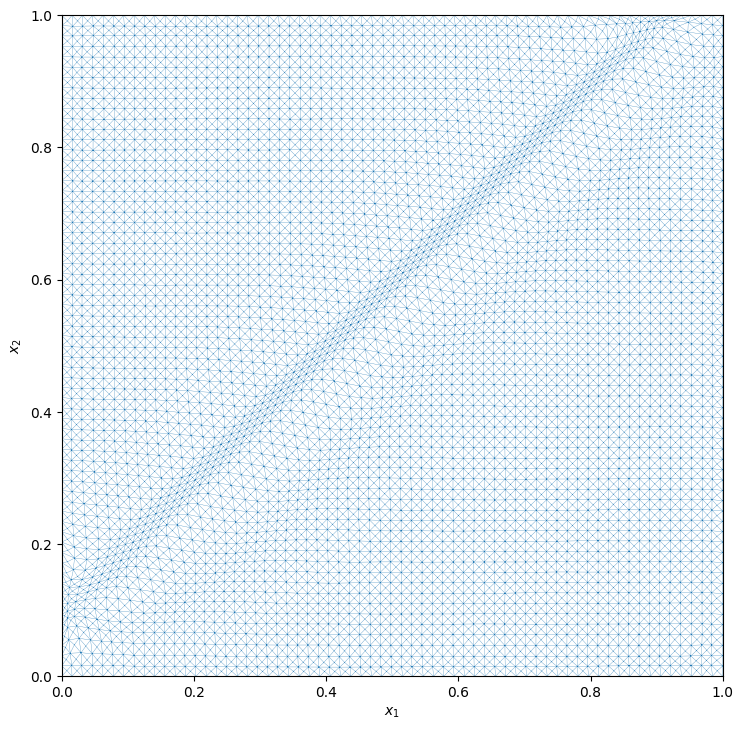}

        (a) $t=0.5$
    \end{minipage}
    \hfill
    \begin{minipage}{0.45\textwidth}
        \centering
        \includegraphics[width=\linewidth]{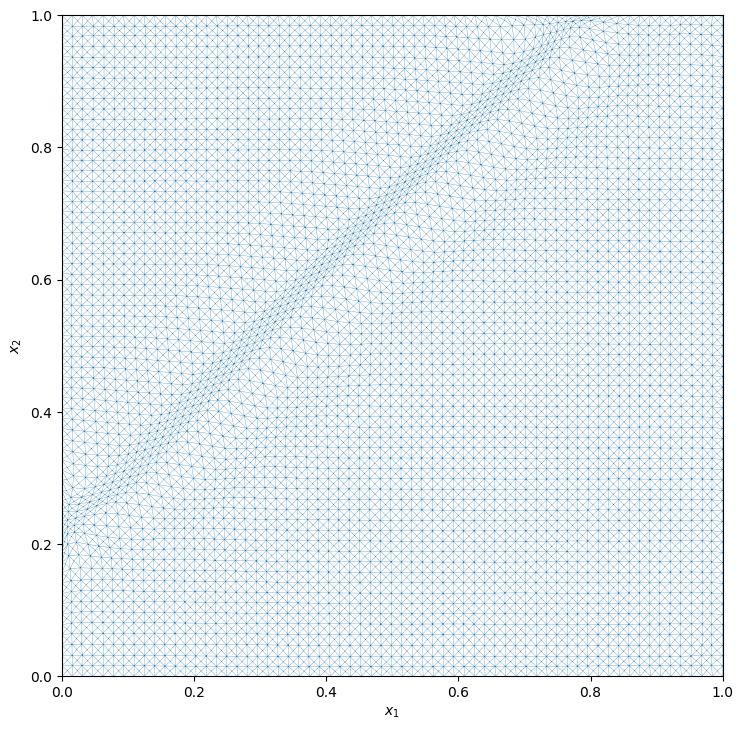}

        (b) $t=1.0$
    \end{minipage}

    \medskip

    \begin{minipage}{0.45\textwidth}
        \centering
        \includegraphics[width=\linewidth]{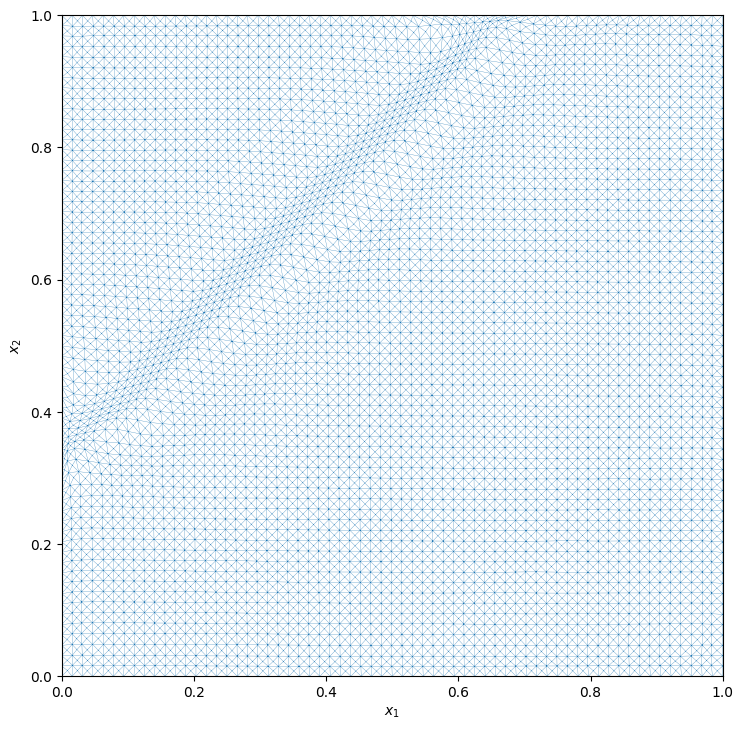}

        (c) $t=1.5$
    \end{minipage}
    \hfill
    \begin{minipage}{0.45\textwidth}
        \centering
        \includegraphics[width=\linewidth]{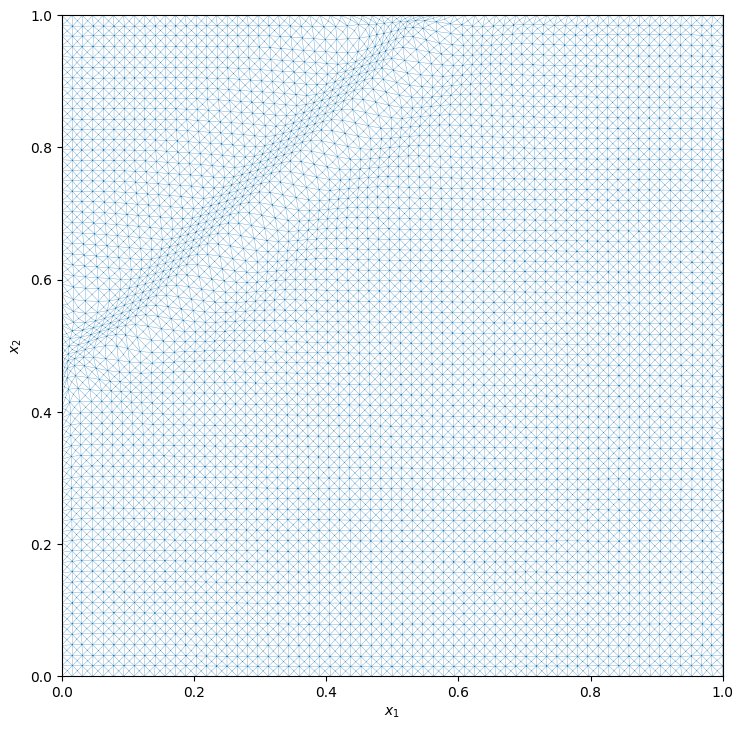}

        (d) $t=2.0$
    \end{minipage}

    \caption{Meshes used in the UM2N-Online/SUPG computations
in \textit{Test~2} at (a) $t=0.5$, (b) $t=1.0$, (c) $t=1.5$,
and (d) $t=2.0$.}
    \label{fig:test2_online_meshes}
\end{figure}

Figure~\ref{fig:test2_online_meshes} shows the meshes used
in the online SUPG computations at four selected time
instants. As the transition layer moves through the domain,
the region of increased mesh density follows its trajectory,
while the mesh connectivity and the number of degrees of
freedom are preserved.

\begin{figure}[!htbp]
		\centering
		\begin{subfigure}[t]{0.48\textwidth}
			\centering
			\includegraphics[width=\linewidth]
			{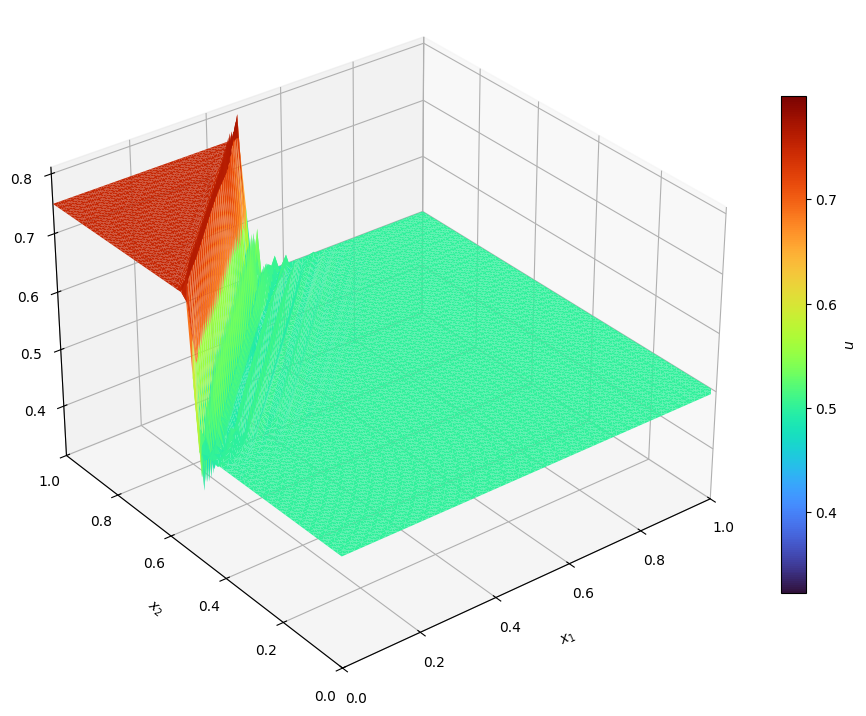}
			\caption{GFEM}
			\label{fig:fig_five_a}
		\end{subfigure}
		\hfill
		\begin{subfigure}[t]{0.48\textwidth}
			\centering
			\includegraphics[width=\linewidth]
			{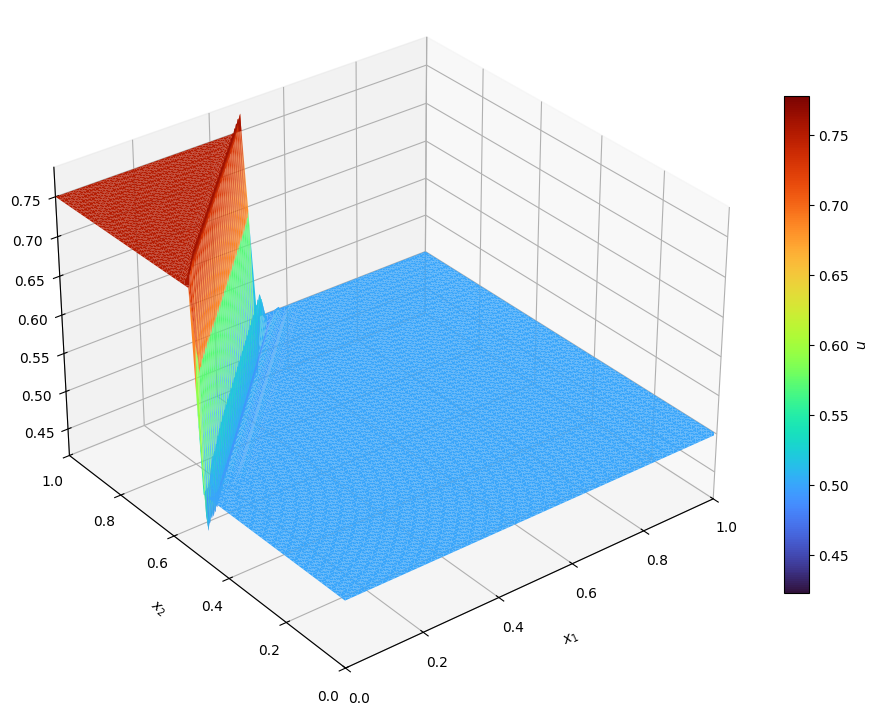}
			\caption{SUPG}
			\label{fig:fig_five_b}
		\end{subfigure}
		\hfill
		\begin{subfigure}[t]{0.48\textwidth}
			\centering
			\includegraphics[width=\linewidth]
			{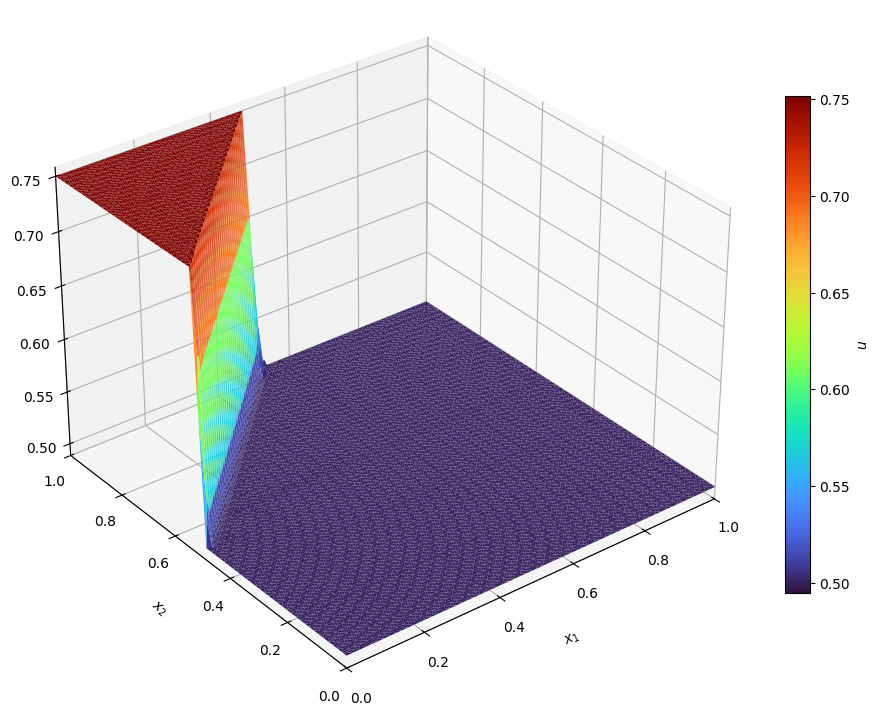}
			\caption{SUPG-YZ$\beta$}
			\label{fig:fig_five_c}
		\end{subfigure}
		\hfill
		\begin{subfigure}[t]{0.48\textwidth}
			\centering
			\includegraphics[width=\linewidth]
			{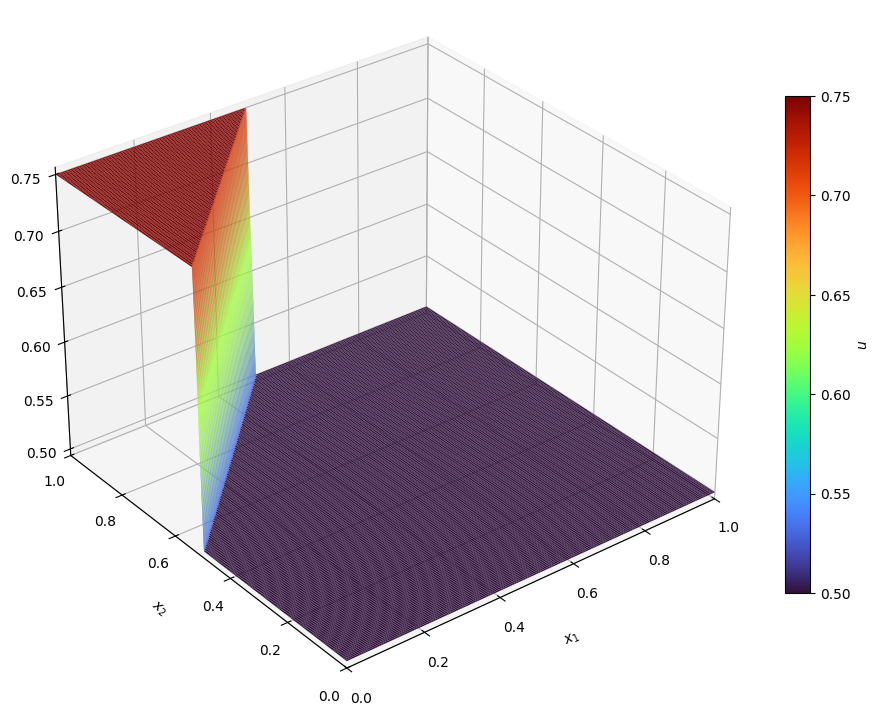}
			\caption{Exact}
			\label{fig:fig_five_d}
		\end{subfigure}
		\caption{
    Final-time ($t=2$) $u$-component in \textit{Test~2}:
(a) GFEM, (b) SUPG, and (c) SUPG-YZ$\beta$ solutions
computed on the original mesh, together with
(d) the analytical solution.
}
		\label{fig:fig_five}
	\end{figure}

Figure~\ref{fig:fig_five} compares the final-time
$u$-components of the solutions computed on the original mesh
with the analytical solution. As in the previous test,
the GFEM solution exhibits pronounced nonphysical oscillations
in the vicinity of the sharp transition layer.
Although the SUPG formulation reduces these oscillations,
localized over- and undershoots remain.
The additional YZ$\beta$ contribution further damps
the oscillations.

\begin{figure}[!htbp]
		\centering
		\begin{subfigure}[t]{0.48\textwidth}
			\centering
			\includegraphics[width=\linewidth]
			{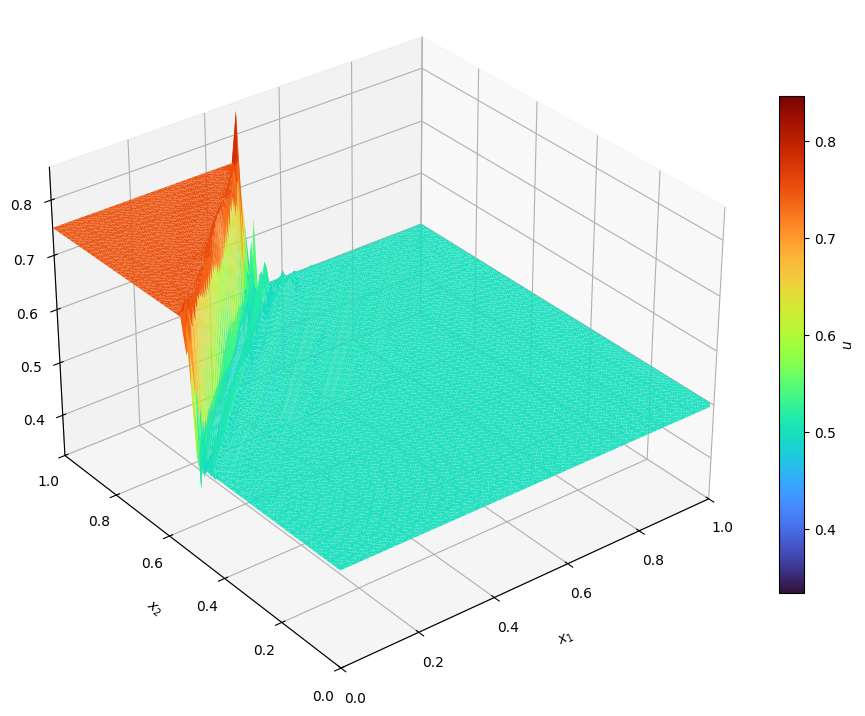}
			\caption{UM2N/GFEM}
			\label{fig:fig_six_a}
		\end{subfigure}
		\hfill
		\begin{subfigure}[t]{0.48\textwidth}
			\centering
			\includegraphics[width=\linewidth]
			{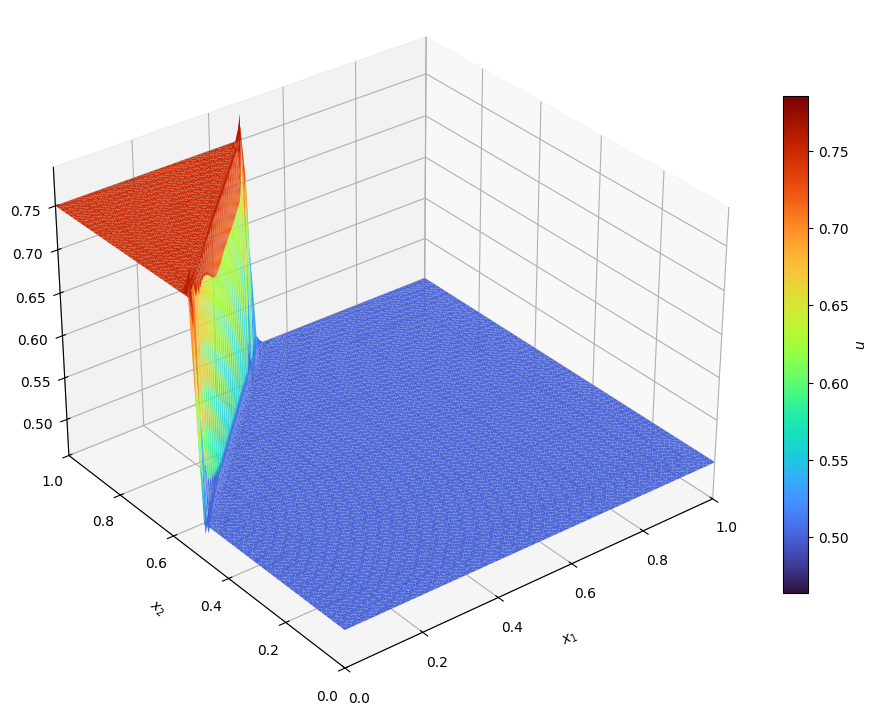}
			\caption{UM2N/SUPG}
			\label{fig:fig_six_b}
		\end{subfigure}
		\hfill
		\begin{subfigure}[t]{0.48\textwidth}
			\centering
			\includegraphics[width=\linewidth]
			{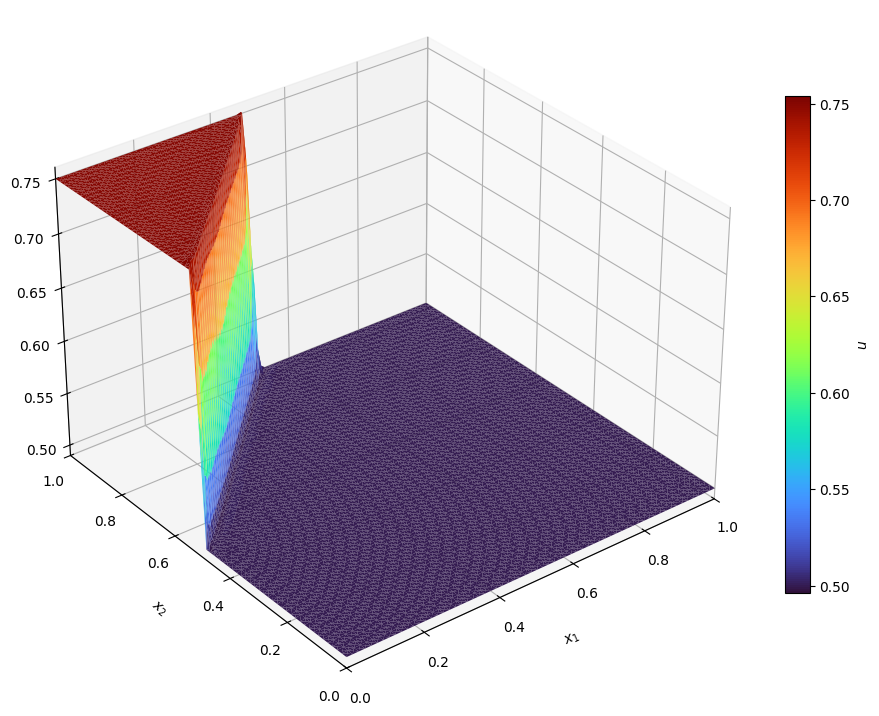}
			\caption{UM2N/SUPG-YZ$\beta$}
			\label{fig:fig_six_c}
		\end{subfigure}
		\caption{Final-time ($t=2$) $u$-component of the
solutions in \textit{Test~2} recomputed on the
formulation-specific UM2N-moved meshes obtained
using final-time adaptation:
(a) GFEM, (b) SUPG, and (c) SUPG-YZ$\beta$.}
		\label{fig:fig_six}
	\end{figure}

	The solutions obtained using final-time
mesh adaptation are shown in Figure~\ref{fig:fig_six}.
The increased mesh concentration in the vicinity of
the transition layer improves its resolution, particularly
for the SUPG formulation.
The UM2N/GFEM solution, however, continues to exhibit
nonphysical oscillations despite the redistribution of
spatial resolution, whereas the UM2N/SUPG-YZ$\beta$
solution exhibits a smoother transition.

\begin{figure}[!htbp]
		\centering
		\begin{subfigure}[t]{0.48\textwidth}
			\centering
			\includegraphics[width=\linewidth]
			{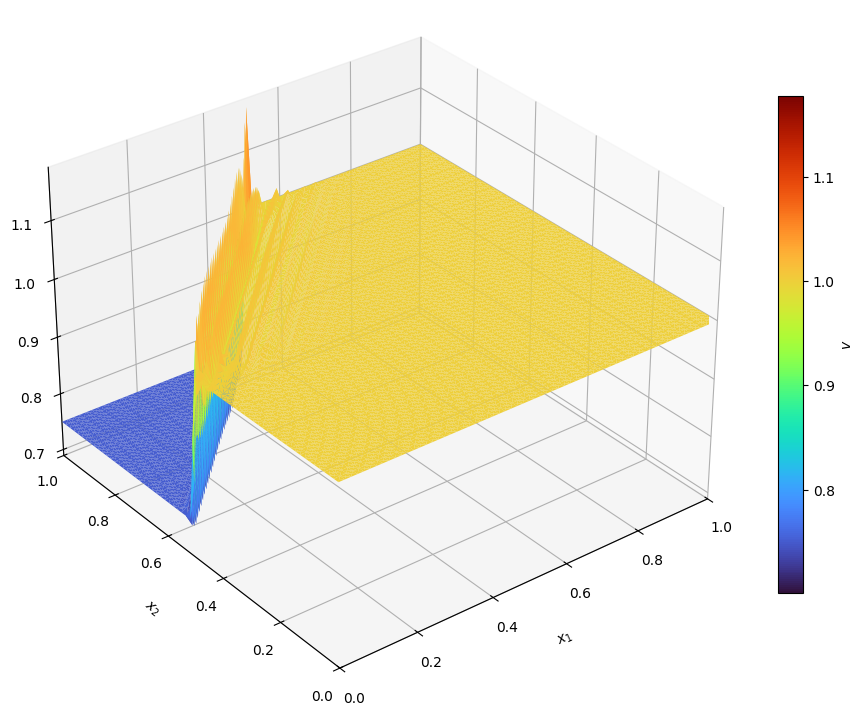}
			\caption{GFEM}
			\label{fig:fig_seven_a}
		\end{subfigure}
		\hfill
		\begin{subfigure}[t]{0.48\textwidth}
			\centering
			\includegraphics[width=\linewidth]
			{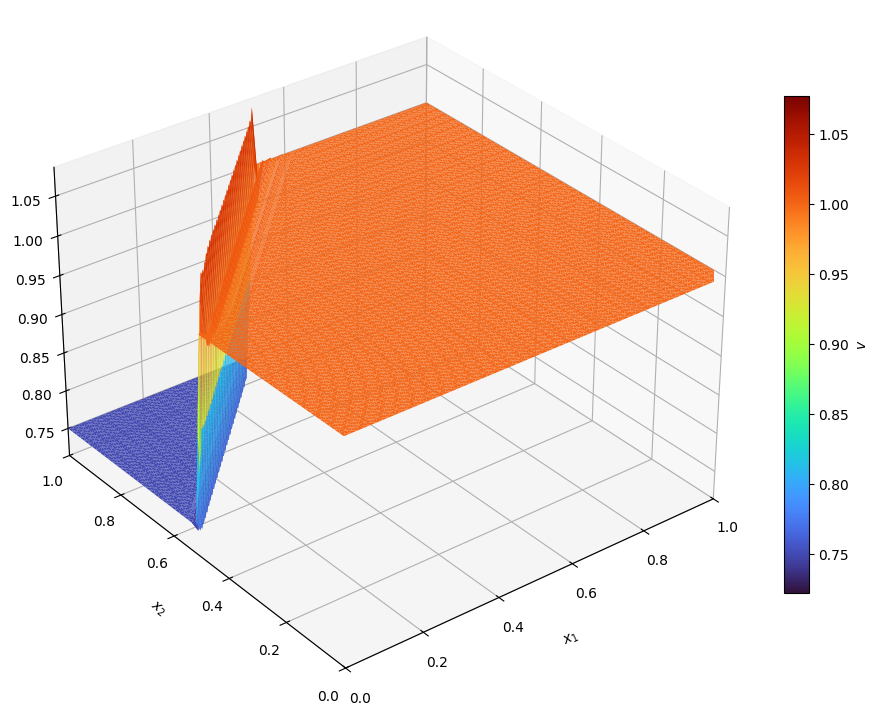}
			\caption{SUPG}
			\label{fig:fig_seven_b}
		\end{subfigure}
		\hfill
		\begin{subfigure}[t]{0.48\textwidth}
			\centering
			\includegraphics[width=\linewidth]
			{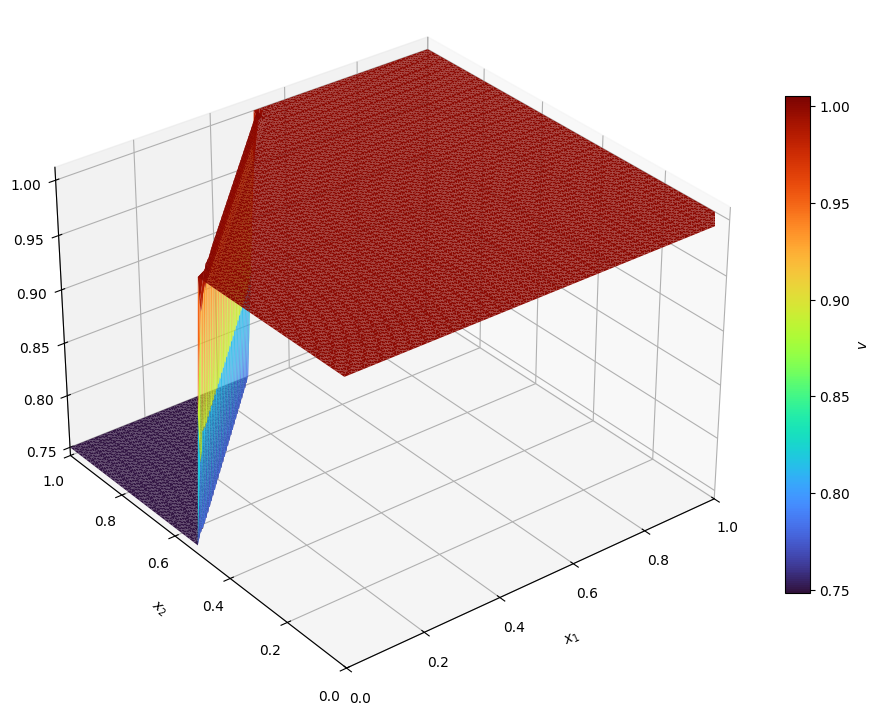}
			\caption{SUPG-YZ$\beta$}
			\label{fig:fig_seven_c}
		\end{subfigure}
		\hfill
		\begin{subfigure}[t]{0.48\textwidth}
			\centering
			\includegraphics[width=\linewidth]
			{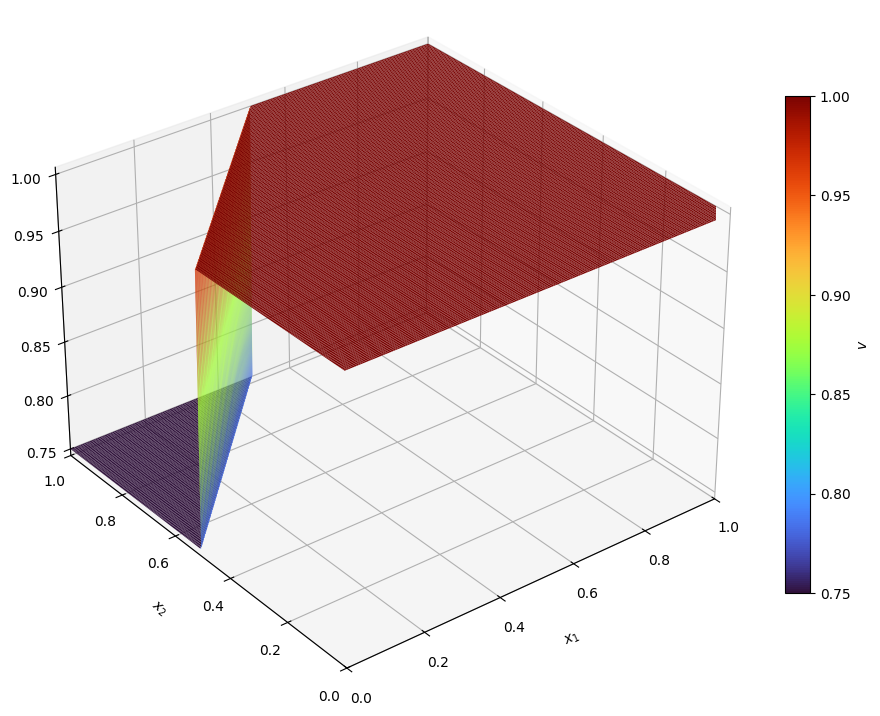}
			\caption{Exact}
			\label{fig:fig_seven_d}
		\end{subfigure}
		\caption{
    Final-time ($t=2$) $v$-component in \textit{Test~2}:
(a) GFEM, (b) SUPG, and (c) SUPG-YZ$\beta$ solutions
computed on the original mesh, together with
(d) the analytical solution.
}
	\label{fig:fig_seven}
	\end{figure}

\begin{figure}[!htbp]
		\centering
		\begin{subfigure}[t]{0.48\textwidth}
			\centering
			\includegraphics[width=\linewidth]
			{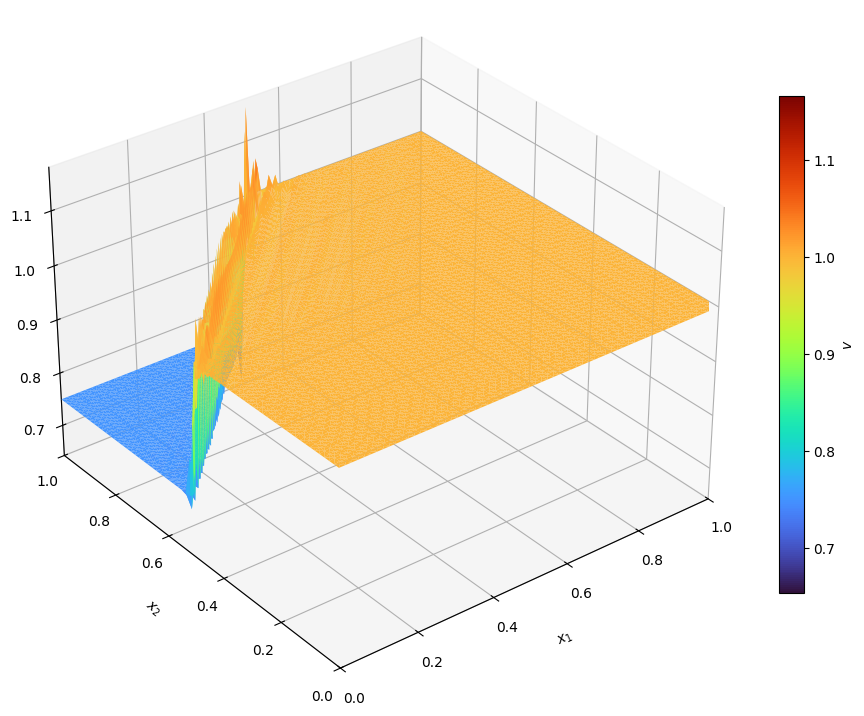}
			\caption{UM2N/GFEM}
			\label{fig:fig_eight_a}
		\end{subfigure}
		\hfill
		\begin{subfigure}[t]{0.48\textwidth}
			\centering
			\includegraphics[width=\linewidth]
			{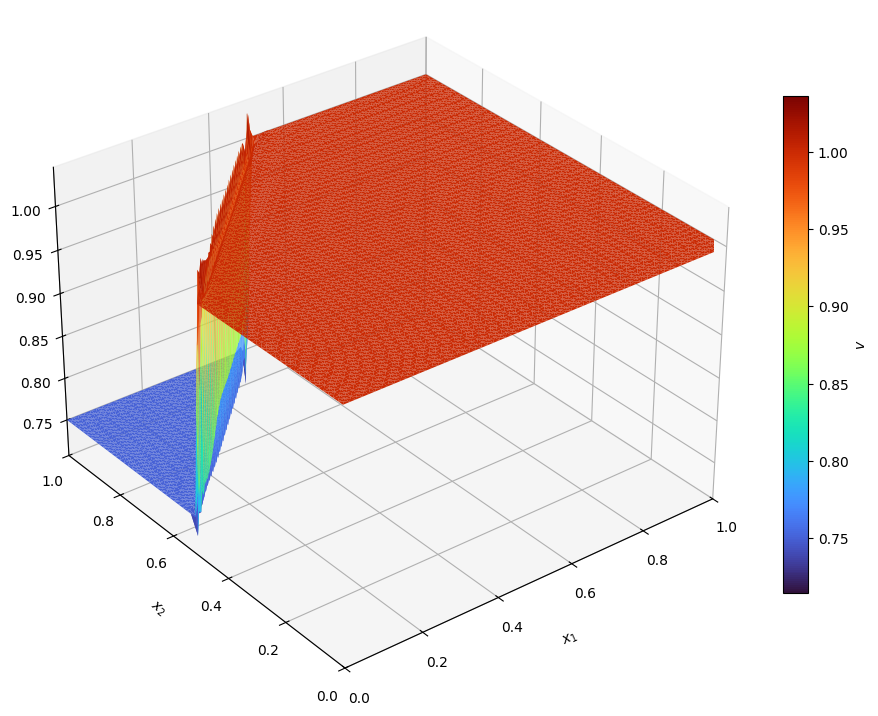}
			\caption{UM2N/SUPG}
			\label{fig:fig_eight_b}
		\end{subfigure}
		\hfill
		\begin{subfigure}[t]{0.48\textwidth}
			\centering
			\includegraphics[width=\linewidth]
			{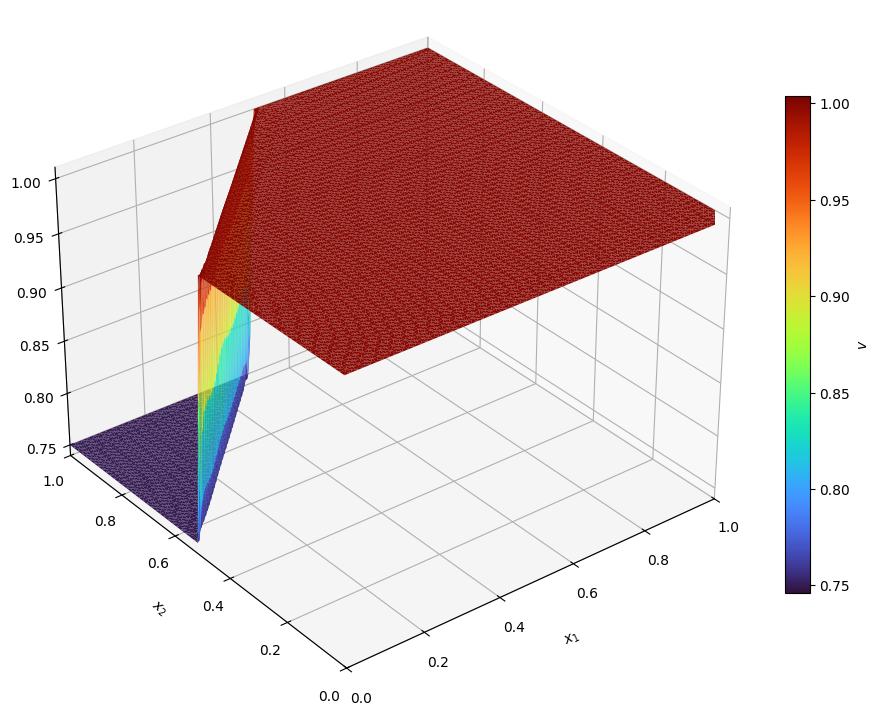}
			\caption{UM2N/SUPG-YZ$\beta$}
			\label{fig:fig_eight_c}
		\end{subfigure}
		\caption{Final-time ($t=2$) $v$-component of the
solutions in \textit{Test~2} recomputed on the
formulation-specific UM2N-moved meshes obtained
using final-time adaptation:
(a) GFEM, (b) SUPG, and (c) SUPG-YZ$\beta$.}
		\label{fig:fig_eight}
	\end{figure}

Figures~\ref{fig:fig_seven} and~\ref{fig:fig_eight}
present the original-mesh and
final-time-adapted solutions for the $v$-component,
respectively. The numerical solutions exhibit behavior similar to
that observed for the $u$-component.
In particular, mesh movement improves the representation
of the sharp transition, while the YZ$\beta$ contribution
provides stronger control of the nonphysical oscillations
on both the original and adapted meshes.

\begin{figure}[!htbp]
    \centering
    \begin{subfigure}[t]{0.8\textwidth}
        \centering
        \includegraphics[width=\linewidth]
        {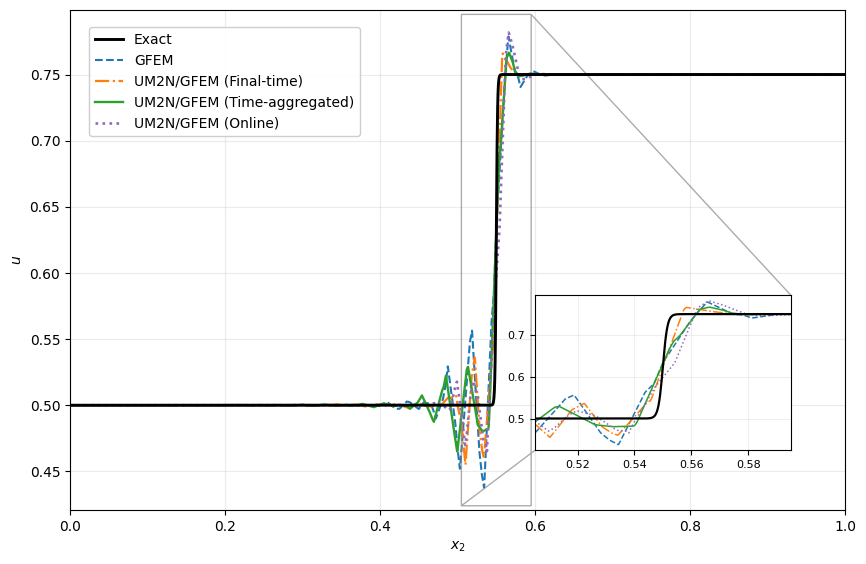}
        \caption{$u$: GFEM}
        \label{fig:fig_nine_a}
    \end{subfigure}
    \hfill
    \begin{subfigure}[t]{0.8\textwidth}
        \centering
        \includegraphics[width=\linewidth]
        {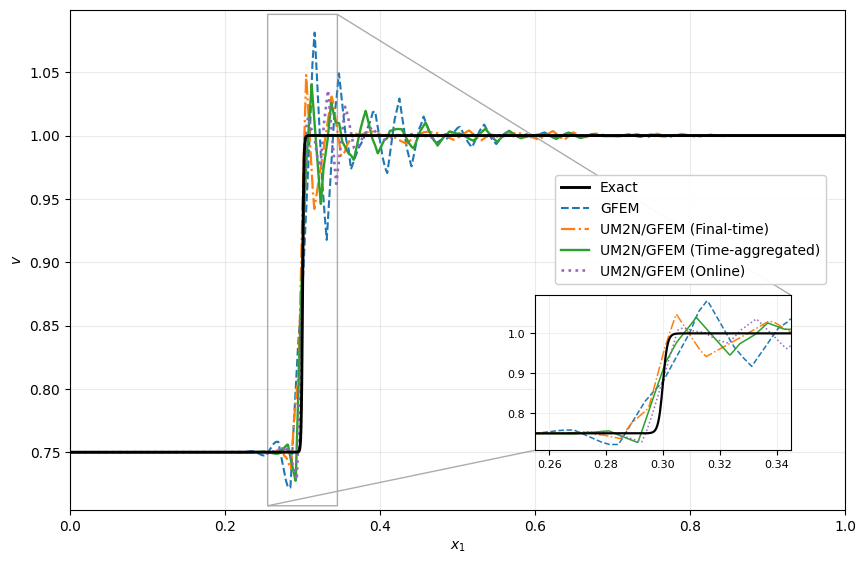}
        \caption{$v$: GFEM}
        \label{fig:fig_nine_d}
    \end{subfigure}
    \caption{
        Final-time ($t=2$) comparison of the original-mesh
        solutions, the solutions obtained using final-time
        and time-aggregated mesh adaptation, the online solutions
        where available, and the analytical solution in~\textit{Test 2}:
        for the $u$-component along $x_1=0.05$, $v$-component along $x_2=0.80$.
    }
    \label{fig:fig_nine_1}
\end{figure}

\begin{figure}[!htbp]
    \centering
    \begin{subfigure}[t]{0.8\textwidth}
        \centering
        \includegraphics[width=\linewidth]
        {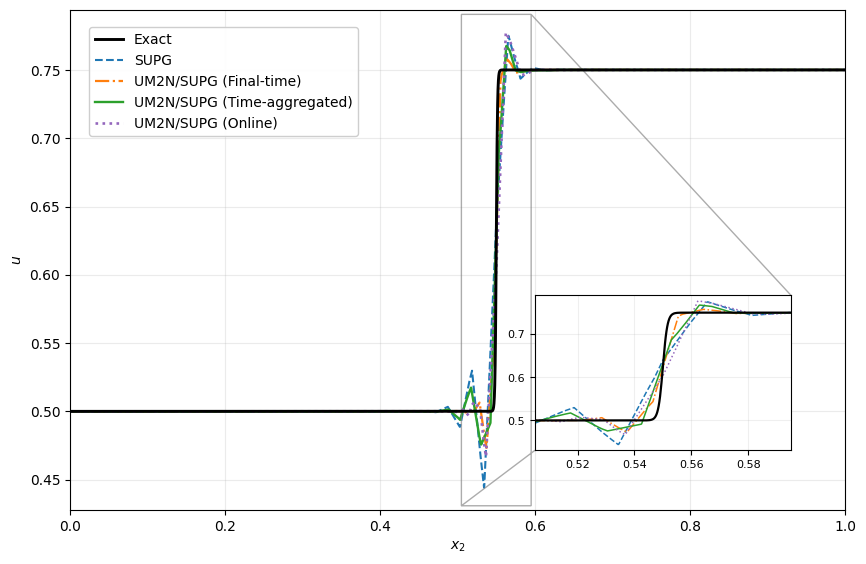}
        \caption{$u$: SUPG}
        \label{fig:fig_nine_b}
    \end{subfigure}
    \hfill
    \begin{subfigure}[t]{0.8\textwidth}
        \centering
        \includegraphics[width=\linewidth]
        {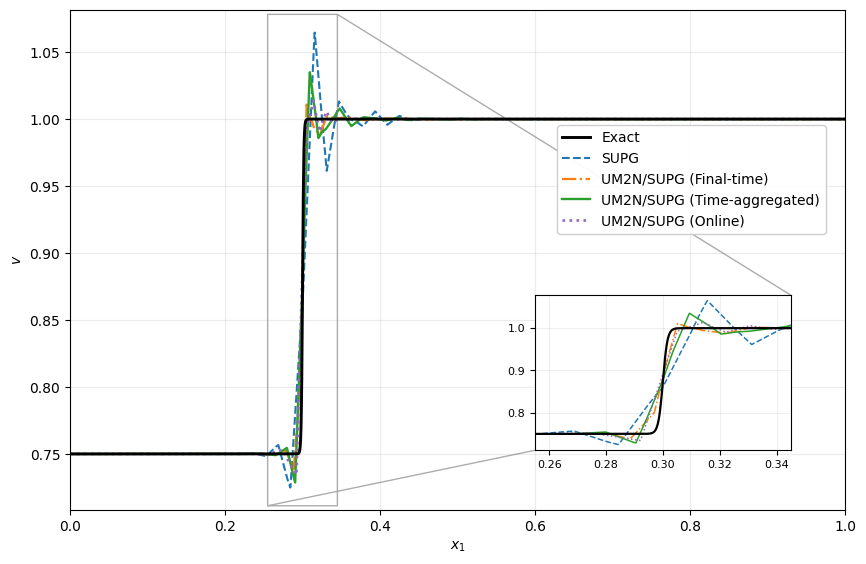}
        \caption{$v$: SUPG}
        \label{fig:fig_nine_e}
    \end{subfigure}
    \caption{
        Final-time ($t=2$) comparison of the original-mesh
        solutions, the solutions obtained using final-time
        and time-aggregated mesh adaptation, the online solutions
        where available, and the analytical solution in~\textit{Test 2}:
        for the $u$-component along $x_1=0.05$, $v$-component along $x_2=0.80$.
    }
    \label{fig:fig_nine_2}
\end{figure}

\begin{figure}[!htbp]
    \centering
    \begin{subfigure}[t]{0.8\textwidth}
        \centering
        \includegraphics[width=\linewidth]
        {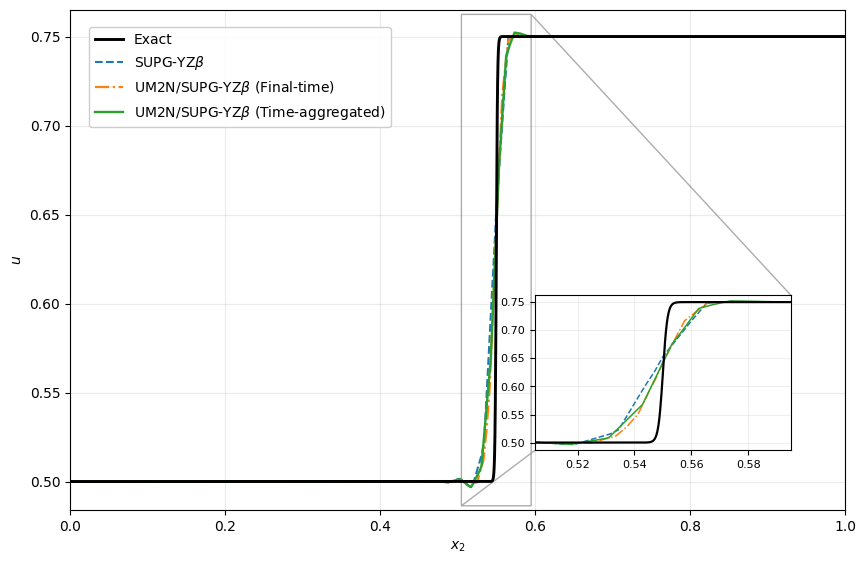}
        \caption{$u$: SUPG-YZ$\beta$}
        \label{fig:fig_nine_c}
    \end{subfigure}
    \hfill
    \begin{subfigure}[t]{0.8\textwidth}
        \centering
        \includegraphics[width=\linewidth]
        {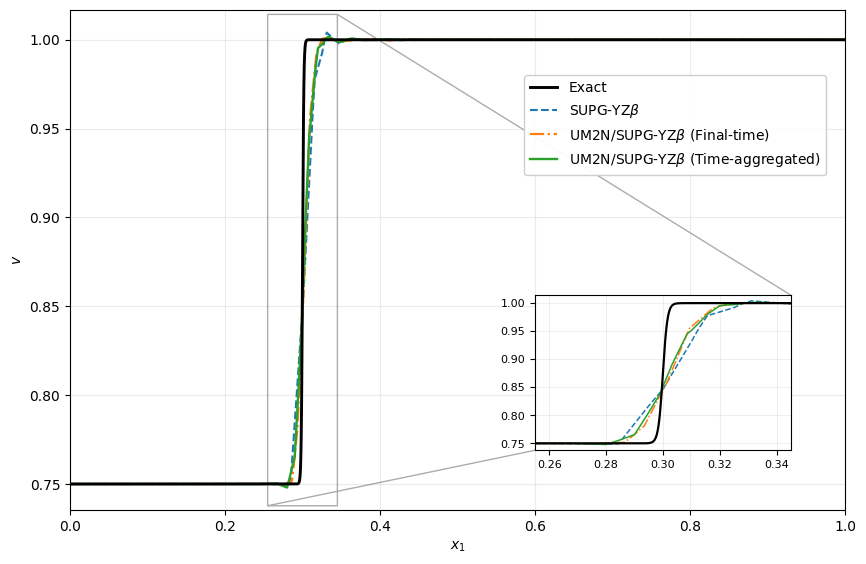}
        \caption{$v$: SUPG-YZ$\beta$}
        \label{fig:fig_nine_f}
    \end{subfigure}
    \caption{
        Final-time ($t=2$) comparison of the original-mesh
        solutions, the solutions obtained using final-time
        and time-aggregated mesh adaptation, the online solutions
        where available, and the analytical solution in~\textit{Test 2}:
        for the $u$-component along $x_1=0.05$ and the
$v$-component along $x_2=0.80$.
    }
    \label{fig:fig_nine_3}
\end{figure}
A more detailed assessment of the layer resolution is provided
in Figures~\ref{fig:fig_nine_1}, \ref{fig:fig_nine_2}, \ref{fig:fig_nine_3}. At the final time $t=2$, the
transition is centered along $x_2=x_1+0.5$. The selected
vertical line $x_1=0.05$ intersects the layer
near $x_2=0.55$, whereas the horizontal line $x_2=0.80$
intersects it near $x_1=0.30$.
For both solution components, the principal differences
between the numerical and analytical profiles are concentrated
in the vicinity of the transition layer.
The GFEM profiles remain oscillatory after mesh adaptation,
whereas the SUPG profiles exhibit improved
agreement with the analytical solution after mesh movement,
particularly with final-time adaptation.

\begin{figure}[!htbp]
    \centering
    \includegraphics[width=0.95\textwidth]
    {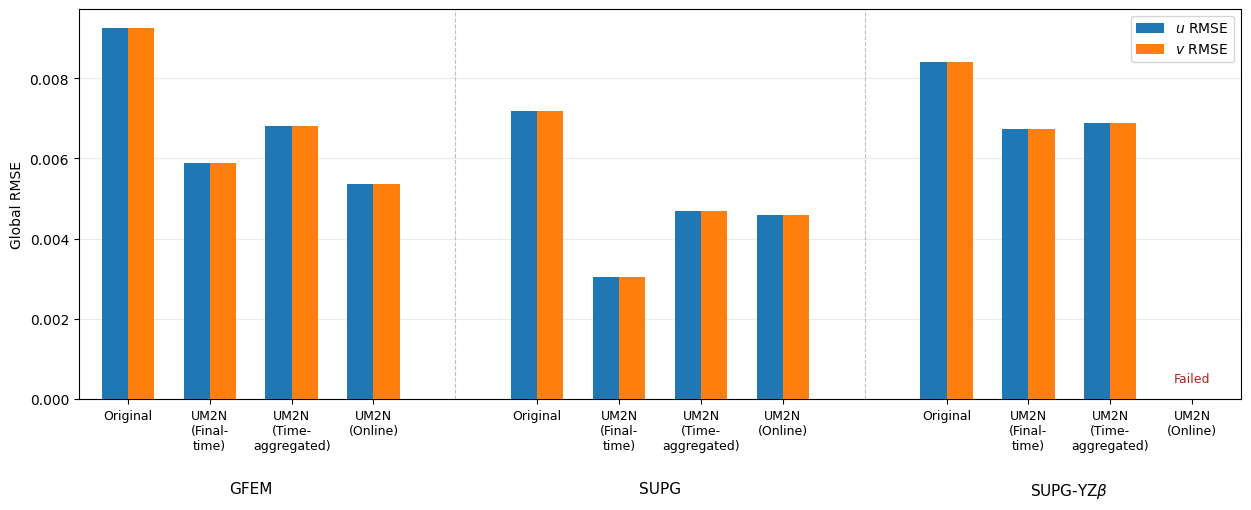}
    \caption{
        Comparison of the component-wise global RMSE values
        at $t=2$ in~\textit{Test 2} for the GFEM, SUPG,
        and SUPG-YZ$\beta$ formulations on the original mesh
        and their respective formulation-specific UM2N-moved
        meshes obtained using final-time (FT), time-aggregated (TA16), and online adaptation.
    }
    \label{fig:test2_component_rmse_comparison}
\end{figure}
Figure~\ref{fig:test2_component_rmse_comparison}
compares the component-wise global RMSE values at $t=2$.
Both single-pass strategies reduce the errors in both components
for all three formulations. FT adaptation consistently yields
smaller final-time global RMSE values than TA16, with the most
pronounced difference observed for SUPG. This is consistent with
the construction of the two monitors: FT concentrates resolution
near the final position of the transition layer, whereas TA16
distributes resolution over a larger region associated with its evolution. The online SUPG-YZ$\beta$ computation did not reach the final time.

The global error is evaluated on a common $301\times301$ uniformly
distributed interior sampling grid. The profile RMSE is evaluated
at $4001$ uniformly distributed interior sampling points along
$x_1=0.10$, and the layer RMSE is evaluated over the subset of
these points within $x_2\in[0.50,0.70]$.
\begin{table}[!htbp]
    \centering
    \caption{Final-time ($t=2$) vector RMSE values and minimum
    element quality in~\textit{Test 2}. All computations use $16642$
    degrees of freedom. For online adaptation, $q_{\min}$ refers to
    the mesh on which the final-time solution is computed.}
    \label{tab:burgers_errors}
        \setlength{\tabcolsep}{0.8em}
    \renewcommand{\arraystretch}{1.2}
    \begin{tabular}{lccccc}
        \hline
        Formulation & Strategy & Global RMSE & Profile RMSE
        & Layer RMSE & $q_{\min}$ \\
        \hline
        GFEM & Original & $1.3092\times10^{-2}$ & $1.4977\times10^{-2}$ & $3.3427\times10^{-2}$ & 0.8660 \\
         & FT & $8.3211\times10^{-3}$ & $7.0741\times10^{-3}$ & $1.5763\times10^{-2}$ & 0.4973 \\
         & TA16 & $9.6087\times10^{-3}$ & $1.2359\times10^{-2}$ & $2.7573\times10^{-2}$ & 0.3829 \\
         & Online & $7.5683\times10^{-3}$ & $1.1671\times10^{-2}$ & $2.6095\times10^{-2}$ & 0.3907 \\
        \hline
        SUPG & Original & $1.0156\times10^{-2}$ & $1.4404\times10^{-2}$ & $3.2212\times10^{-2}$ & 0.8660 \\
         & FT & $4.2879\times10^{-3}$ & $5.1789\times10^{-3}$ & $1.1582\times10^{-2}$ & 0.3682 \\
         & TA16 & $6.6269\times10^{-3}$ & $9.2522\times10^{-3}$ & $2.0691\times10^{-2}$ & 0.4337 \\
         & Online & $6.4847\times10^{-3}$ & $1.1240\times10^{-2}$ & $2.5136\times10^{-2}$ & 0.3456 \\
        \hline
        SUPG-YZ$\beta$ & Original & $1.1870\times10^{-2}$ & $1.7131\times10^{-2}$ & $3.8312\times10^{-2}$ & 0.8660 \\
         & FT & $9.5264\times10^{-3}$ & $1.3781\times10^{-2}$ & $3.0820\times10^{-2}$ & 0.3400 \\
         & TA16 & $9.7283\times10^{-3}$ & $1.3696\times10^{-2}$ & $3.0628\times10^{-2}$ & 0.3848 \\
         & Online & -- & -- & -- & -- \\
        \hline
    \end{tabular}
\end{table}
The results in Table~\ref{tab:burgers_errors} demonstrate that
FT adaptation reduces the global, profile, and layer RMSE values
for all three formulations. For GFEM, the respective reductions
are $36.4\%$, $52.8\%$, and $52.8\%$. The largest final-time global
accuracy gain is obtained with UM2N-FT/SUPG, for which the global
RMSE decreases from $1.0156\times10^{-2}$ to $4.2879\times10^{-3}$
($57.8\%$), while the profile and layer RMSE values both decrease
by approximately $64.0\%$. For SUPG-YZ$\beta$, FT adaptation
reduces the global RMSE by $19.7\%$ and the profile and layer
RMSE values by approximately $19.6\%$.
Online adaptation yields the lowest final-time global RMSE for
GFEM, whereas FT adaptation remains the most accurate strategy
for SUPG at the final time according to all three RMSE measures.

As in the stationary convection-diffusion test, the RMSE values
should be interpreted together with the solution profiles and the
analytical solution bounds, $0.50\leq u\leq0.75$ and
$0.75\leq v\leq1.00$. For example, FT adaptation reduces the
undershoot of the SUPG $u$-component from approximately $0.0769$
to $0.0360$. The UM2N-FT/SUPG-YZ$\beta$ solution remains within
approximately $0.0040$ of the analytical component-wise bounds.
SUPG stabilization, shock-capturing, and mesh
redistribution therefore play complementary roles.

The GFEM and SUPG online computations successfully complete all
$400$ time steps. The first $15$ adapted meshes in each computation
are used for subsequent time integration. The minimum element quality
among these meshes is $0.3239$ for GFEM and $0.3456$ for SUPG.
All candidate meshes generated in the three online computations,
including the final diagnostic meshes of the two completed cases,
are geometrically valid, with no inverted elements and no displacement
of boundary vertices. For SUPG-YZ$\beta$, the first adaptation at
$t=0.125$ produces a valid mesh with $q_{\min}=0.4903$.
However, the nonlinear finite element solver fails to converge
within the prescribed limit of $50$ iterations at time step $45$
($t=0.225$). 

To assess accuracy over the entire time interval,
we also consider the space-time vector RMSE, defined as
\begin{equation}
    E_{\mathrm{ST}}
    =
    \left[
        \frac{1}{t_\mathrm{f}}
        \int_0^{t_\mathrm{f}}
        \mathrm{RMSE}_{\mathbf{u}}^2(t)
        \,\mathrm{d}t
    \right]^{1/2},
    \label{eq:burgers_space_time_rmse}
\end{equation}
where $\mathrm{RMSE}_{\mathbf{u}}(t)$ denotes the global vector
RMSE evaluated on the common spatial sampling grid at time $t$.
To assess accuracy near the evolving transition layer, we also
compute the space-time moving-band RMSE,
\begin{equation}
    E_{\mathrm{ST,band}}
    =\left[
        \frac{1}{t_\mathrm{f}}
        \int_0^{t_\mathrm{f}}
        \mathrm{RMSE}_{\mathbf{u},\mathrm{band}}^2(t)
        \,\mathrm{d}t
    \right]^{1/2},
    \label{eq:burgers_space_time_band_rmse}
\end{equation}
where the spatial RMSE at time $t$ is restricted to the sampling
points satisfying $|x_2-x_1-t/4|\leq0.1$.
The temporal integrals are approximated using the composite
trapezoidal rule over $41$ uniformly distributed time levels,
including the initial and final times, with a sampling interval of
$\varDelta t_{\mathrm{eval}}=0.05$. We additionally report the
maximum sampled global vector RMSE,
$E_{\mathrm{max}}=\max_{0\leq j\leq40}\mathrm{RMSE}_{\mathbf{u}}(t_j^{\mathrm{eval}})$,
where $t_j^{\mathrm{eval}}=j\varDelta t_{\mathrm{eval}}$.
The same spatial and temporal sampling points are used for all
completed finite element computations.

\begin{table}[!htbp]
    \centering
    \caption{Comparison of final-time and full-interval vector
    error measures for the original-mesh, FT, TA16, and online
    computations in~\textit{Test 2}.}
    \label{tab:burgers_space_time_errors}
    \setlength{\tabcolsep}{0.8em}
    \renewcommand{\arraystretch}{1.2}
    \begin{tabular}{lccccc}
        \hline
        Formulation & Strategy & Final-time RMSE
        & $E_{\mathrm{ST}}$ & $E_{\mathrm{ST,band}}$ & $E_{\mathrm{max}}$ \\
        \hline
        GFEM & Original & $1.3092\times10^{-2}$ & $1.4157\times10^{-2}$ & $3.5347\times10^{-2}$ & $1.8116\times10^{-2}$ \\
         & FT & $8.3211\times10^{-3}$ & $1.5288\times10^{-2}$ & $3.8027\times10^{-2}$ & $1.9304\times10^{-2}$ \\
         & TA16 & $9.6087\times10^{-3}$ & $1.3921\times10^{-2}$ & $3.4867\times10^{-2}$ & $1.7440\times10^{-2}$ \\
         & Online & $7.5683\times10^{-3}$ & $9.0923\times10^{-3}$ & $2.3275\times10^{-2}$ & $1.4733\times10^{-2}$ \\
        \hline
        SUPG & Original & $1.0156\times10^{-2}$ & $1.0720\times10^{-2}$ & $2.7754\times10^{-2}$ & $1.4733\times10^{-2}$ \\
         & FT & $4.2879\times10^{-3}$ & $1.1490\times10^{-2}$ & $2.9252\times10^{-2}$ & $1.6009\times10^{-2}$ \\
         & TA16 & $6.6269\times10^{-3}$ & $1.0342\times10^{-2}$ & $2.6752\times10^{-2}$ & $1.3743\times10^{-2}$ \\
         & Online & $6.4847\times10^{-3}$ & $7.4760\times10^{-3}$ & $1.9234\times10^{-2}$ & $1.4733\times10^{-2}$ \\
        \hline
        SUPG-YZ$\beta$ & Original & $1.1870\times10^{-2}$ & $1.3570\times10^{-2}$ & $3.5284\times10^{-2}$ & $1.5801\times10^{-2}$ \\
         & FT & $9.5264\times10^{-3}$ & $1.4005\times10^{-2}$ & $3.6311\times10^{-2}$ & $1.6471\times10^{-2}$ \\
         & TA16 & $9.7283\times10^{-3}$ & $1.3238\times10^{-2}$ & $3.4292\times10^{-2}$ & $1.5471\times10^{-2}$ \\
         & Online & -- & -- & -- & -- \\
        \hline
    \end{tabular}
\end{table}

\begin{figure}[!htbp]
    \centering
    \begin{subfigure}[t]{0.48\textwidth}
        \centering
        \includegraphics[width=\linewidth]{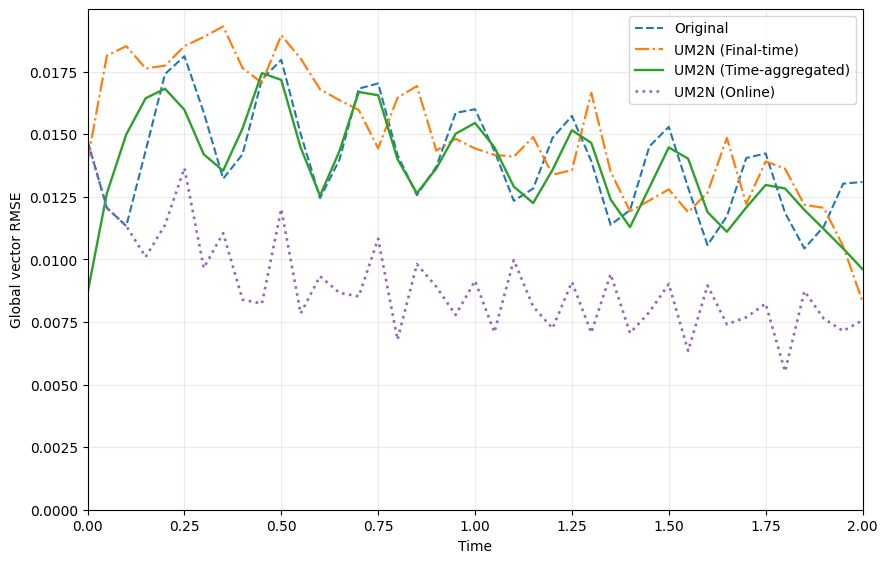}
        \caption{GFEM}
        \label{fig:burgers_rmse_evolution_1}
    \end{subfigure}
    \hfill
    \begin{subfigure}[t]{0.48\textwidth}
        \centering
        \includegraphics[width=\linewidth]{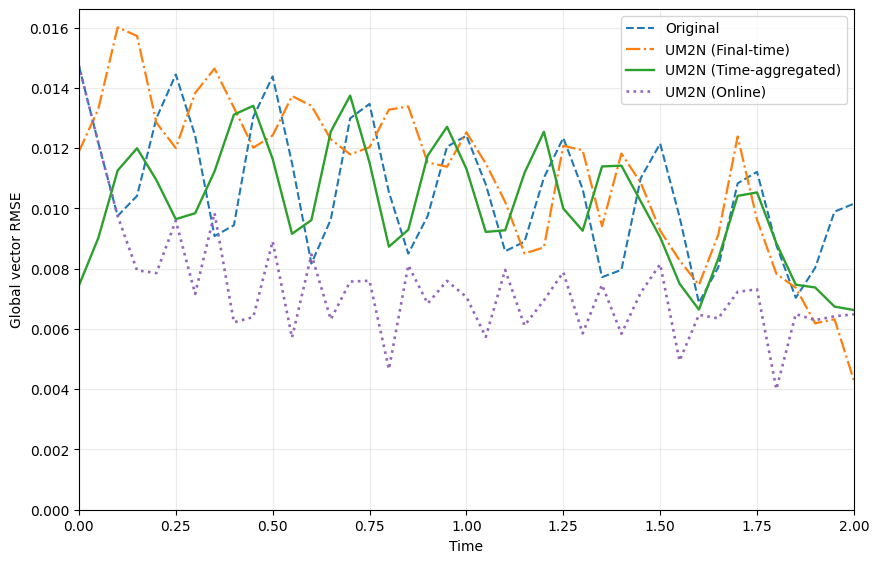}
        \caption{SUPG}
        \label{fig:burgers_rmse_evolution_2}
    \end{subfigure}
    \hfill
    \begin{subfigure}[t]{0.48\textwidth}
        \centering
        \includegraphics[width=\linewidth]{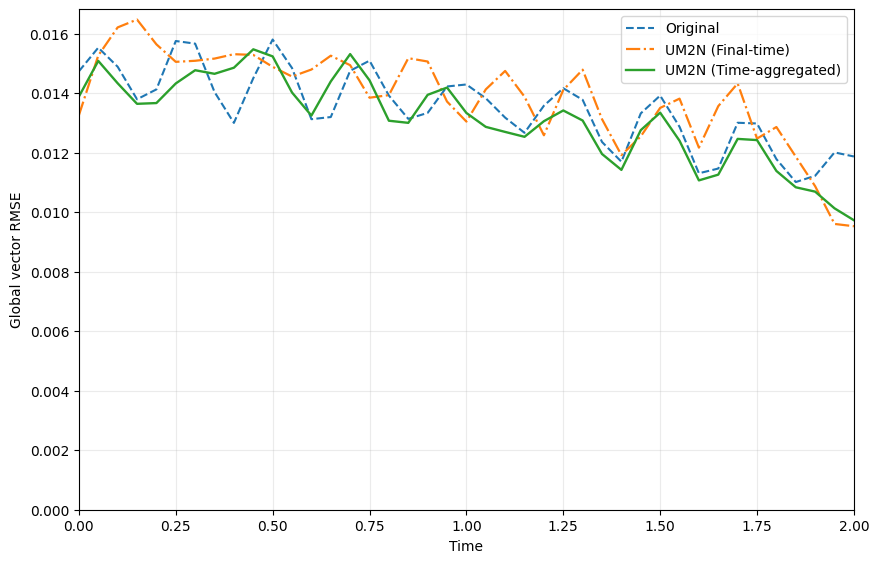}
        \caption{SUPG-YZ$\beta$}
        \label{fig:burgers_rmse_evolution_3}
    \end{subfigure}
    \caption{Temporal evolution of the global vector RMSE in
    \textit{Test 2} for the original-mesh and UM2N-adapted
    computations.}
    \label{fig:burgers_rmse_evolution}
\end{figure}

The results in Table~\ref{tab:burgers_space_time_errors} and
Figure~\ref{fig:burgers_rmse_evolution} compare the
final-time and full-interval errors obtained with
the different adaptation strategies. Although FT adaptation reduces
the global RMSE at $t=2$ for all three formulations, the
 space-time RMSE values increase by $8.0\%$, $7.2\%$,
and $3.2\%$ for GFEM, SUPG, and SUPG-YZ$\beta$, respectively.
In contrast, TA16 reduces both the final-time and space-time RMSE
values for all three formulations, with reductions of $1.7\%$,
$3.5\%$, and $2.4\%$ in the space-time RMSE, respectively.
Online adaptation reduces the space-time RMSE by
35.8\% for GFEM and 30.3\% for SUPG, relative to their
original-mesh computations. The reductions in the
space-time moving-band RMSE are 34.2\% for GFEM and
30.7\% for SUPG.
Among the completed computations, UM2N-Online/SUPG yields the
lowest space-time and moving-band RMSE values, whereas
UM2N-FT/SUPG yields the lowest final-time global RMSE.
Periodic mesh redistribution can therefore improve
accuracy along the evolving layer trajectory, although
nonlinear convergence is not guaranteed for every
formulation.

\begin{figure}[!htbp]
    \centering
    \begin{subfigure}[t]{0.95\textwidth}
        \centering
        \includegraphics[width=\linewidth]{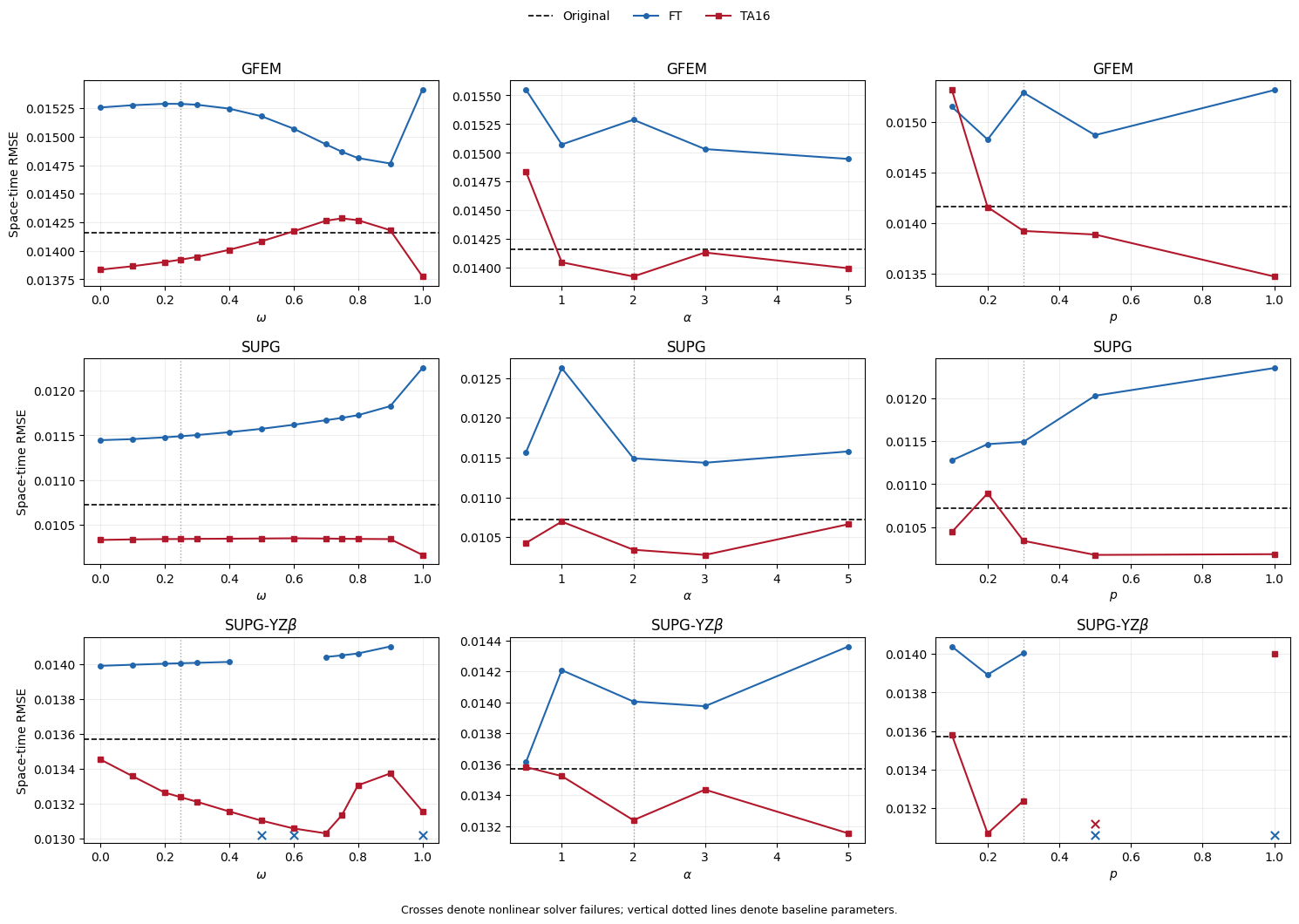}
        \caption{Space-time vector RMSE}
        \label{fig:burgers_sensitivity_st}
    \end{subfigure}
    \smallskip
    \begin{subfigure}[t]{0.95\textwidth}
        \centering
        \includegraphics[width=\linewidth]{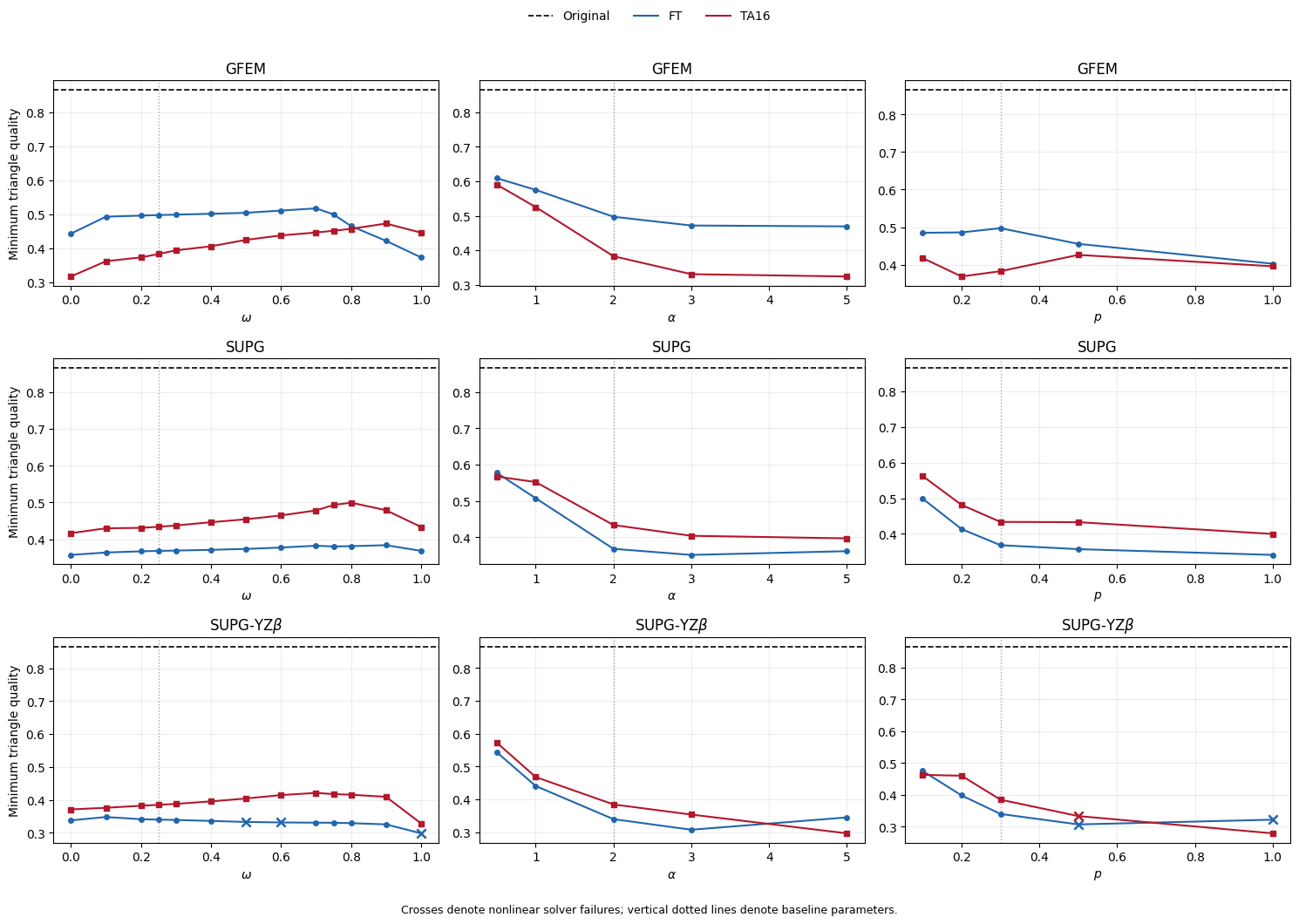}
        \caption{Minimum element quality}
        \label{fig:burgers_sensitivity_qmin}
    \end{subfigure}
    \caption{Sensitivity of the FT and TA16 computations in
    \textit{Test 2} to the monitor parameters $\omega$, $\alpha$,
    and $\tilde{p}$. 
    Crosses denote nonlinear solver failures, and vertical dotted
    lines indicate the common parameter values.}
    \label{fig:burgers_sensitivity}
\end{figure}

The effects of the limiting indicators ($\omega=0$ and $\omega=1$)
and independent variations of $\omega$, $\alpha$, and $\tilde{p}$
are investigated for FT and TA16. For example, FT/SUPG with the hybrid indicator
reduces the final-time global RMSE to $4.2879\times10^{-3}$,
compared with $5.5185\times10^{-3}$ and $6.0469\times10^{-3}$
for the stabilization-only and Hessian-only indicators, respectively.
For TA16/SUPG, however, the Hessian-only indicator yields a
smaller space-time RMSE ($1.0164\times10^{-2}$) than the hybrid
indicator ($1.0342\times10^{-2}$). The effects of the monitor
parameters therefore depend on the adaptation strategy and error
measure. For instance, reducing $\alpha$ from $2$ to $0.5$ for
FT/SUPG increases $q_{\min}$ from $0.3682$ to $0.5775$, but also
increases the final-time global RMSE from $4.2879\times10^{-3}$
to $5.3588\times10^{-3}$.
Of the $129$ distinct cases, including the three original-mesh
baselines, $123$ are completed successfully and six SUPG-YZ$\beta$
computations fail to converge; none is rejected due to mesh
invalidity. As illustrated in Figure~\ref{fig:burgers_sensitivity},
the common parameter setting $(0.25,2,0.30)$ provides valid,
successful FT and TA16 computations for all three formulations,
but is not optimal for every accuracy or mesh-quality measure.

	\subsection{Test 3: Two-dimensional stationary incompressible
flow with boundary layers}
\label{sec:test_NS_stationary}
The third benchmark considers a steady incompressible flow with two
exponential boundary layers, based on the analytical solution introduced
by Araya et al.~\cite{Araya2014}. The governing equations are
    \begal\label{eq:steady_ns}
    -\nu\Delta\mathbf{u}
    +(\mathbf{u}\cdot\nabla)\mathbf{u}
    +\nabla p &= \mathbf{f},\\
    \nabla\cdot\mathbf{u} &= 0.
    \alend
where $\mathbf{u}=(u,v)^T$ denotes the velocity field
and $p$ denotes the pressure. This system corresponds
to the stationary case of the incompressible
Navier--Stokes equations introduced in
Section~\ref{sec:ns}, with $\rho=1$.
The Laplacian form of the viscous term follows from
the incompressibility constraint, while the finite
element computations retain the symmetric-stress
formulation described in Section~\ref{sec:supg_pspg_lsic}.
The computational domain is $\Omega=(0,1)\times(0,1)$,
and the analytical solution is given by
\begin{subequations}
    \label{eq:araya_exact}
    \begin{align}
        u(x_1,x_2) &= x_2-\frac{1-e^{x_2/\nu}}{1-e^{1/\nu}},\\
        v(x_1,x_2) &= x_1-\frac{1-e^{x_1/\nu}}{1-e^{1/\nu}},\\
        p(x_1,x_2) &= x_1-x_2.
    \end{align}
\end{subequations}
Here, the viscosity is set to $\nu=2\times10^{-3}$,
corresponding to a nominal Reynolds number of $\mathrm{Re}=1/\nu=500$.
This extends the analytical test in~\cite{Araya2014} to a lower
viscosity. The velocity components develop thin boundary layers
adjacent to $x_2=1$ and $x_1=1$, respectively, while the analytical
pressure field varies linearly over the domain. 

The analytical velocity values are prescribed on the
entire boundary $\partial\Omega$ as Dirichlet boundary
conditions. For pressure zero Neumann boundary condition is imposed.
The body force is retained in the Galerkin formulation
and, for the stabilized computations, in the momentum
residual entering the SUPG and PSPG contributions.
The computations are performed on a structured crossed
triangular mesh with $N_{x_1}=N_{x_2}=120$ subdivisions.
The resulting mesh contains $29041$ vertices and $57600$
triangular elements, yielding $87123$ physical
degrees of freedom before the imposition of the
boundary conditions and pressure normalization.
In the PSPG parameter, the characteristic velocity is set as $U_{\mathrm{ref}}=1$.
Following Eq.~\eqref{eq:hybrid_indicator_ns},
three adaptation indicators are considered by setting
$\omega=0$, $0.25$, and $1$, corresponding to the
stabilization-only, hybrid, and Hessian-only
configurations, respectively.
For the hybrid configuration, the weights associated
with the Hessian-, PSPG-, and LSIC-informed indicators
are $0.25$, $0.375$, and $0.375$, respectively.
The remaining monitor parameters are set to
$\alpha=2$ and $\tilde{p}=0.30$, as in
\textit{Test~1} and \textit{Test~2}.

\begin{figure}[!htbp]
    \centering
    \begin{subfigure}[t]{0.48\textwidth}
        \centering
        \includegraphics[width=\linewidth]{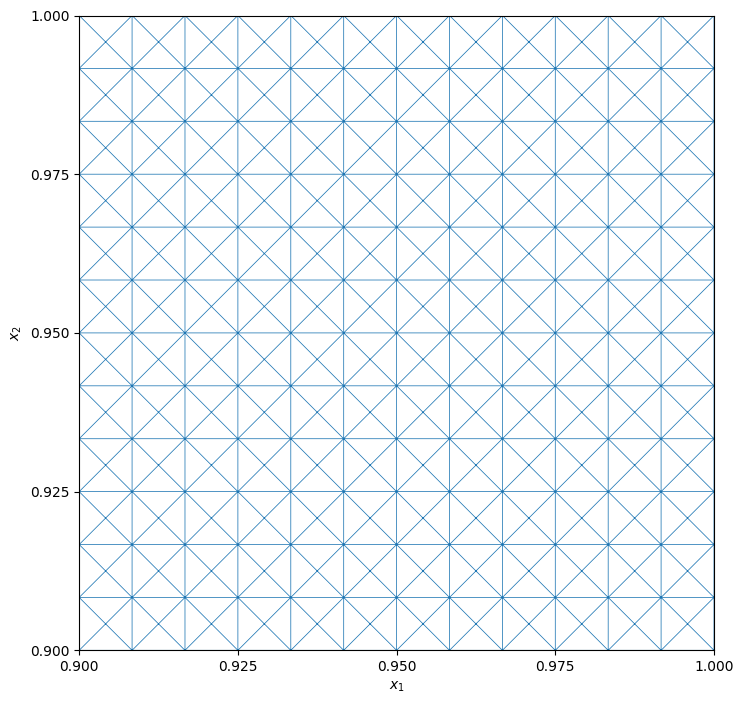}
        \caption{Original}
    \end{subfigure}\hfill
    \begin{subfigure}[t]{0.48\textwidth}
        \centering
        \includegraphics[width=\linewidth]{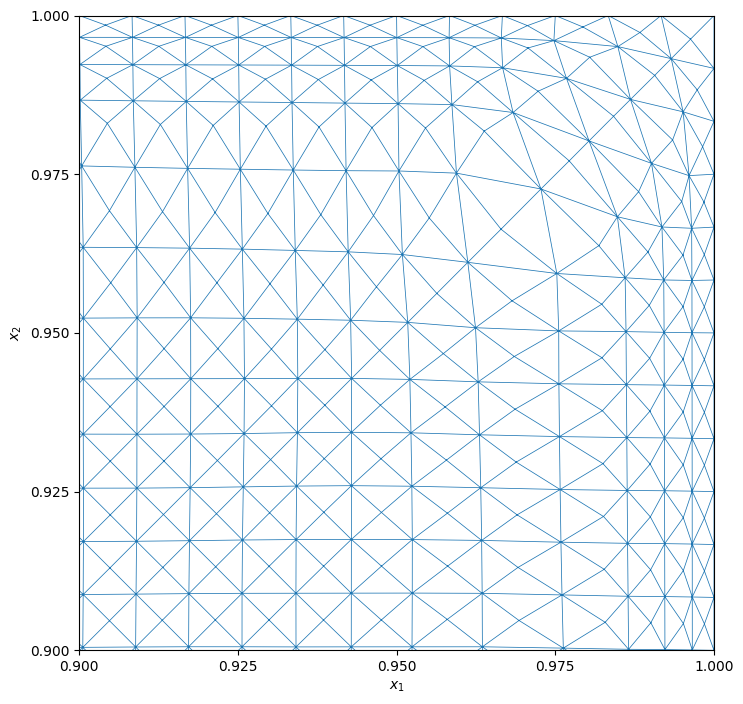}
        \caption{Stabilization-only}
    \end{subfigure}
    \begin{subfigure}[t]{0.48\textwidth}
        \centering
        \includegraphics[width=\linewidth]{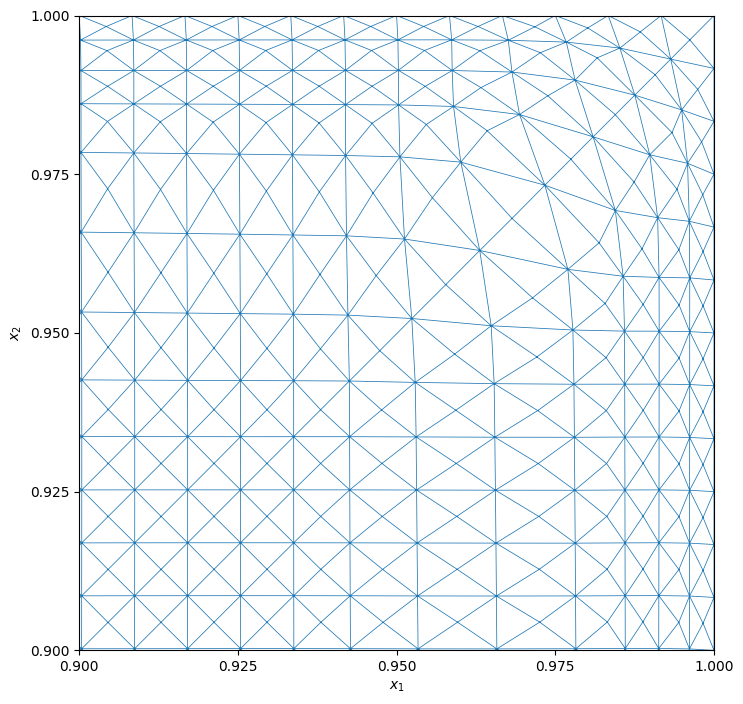}
        \caption{Hessian-only}
    \end{subfigure}\hfill
    \begin{subfigure}[t]{0.48\textwidth}
        \centering
        \includegraphics[width=\linewidth]{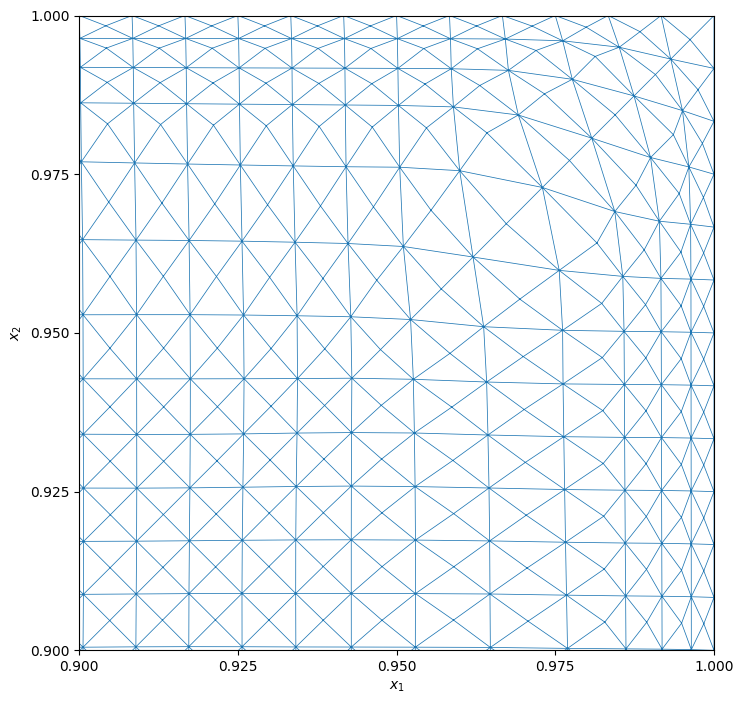}
        \caption{Hybrid (UM2N/SUPS)}
    \end{subfigure}
    \caption{Close-up views of the original mesh and the
    UM2N-moved meshes obtained using different adaptation
    indicators in~\textit{Test~3}, in the region
    $[0.9,1]\times[0.9,1]$.
    Each complete mesh contains $29041$ vertices
    and $57600$ triangular elements.}
    \label{fig:araya_meshes}
\end{figure}

Figure~\ref{fig:araya_meshes} compares the original mesh with the
three UM2N-moved meshes obtained using the stabilization-only,
Hessian-only, and hybrid indicators in~\textit{Test~3}.
Close-up views of the upper-right corner of the computational
domain are presented to better illustrate the local redistribution
of vertices near the upper and right boundaries, where the analytical
velocity components exhibit sharp gradients.
Each adapted mesh is generated independently from the
same original mesh using the corresponding monitor function.
Although all three adaptation indicators lead to similar
patterns of vertex concentration near these boundaries,
local differences in the resulting meshes can be observed.
As presented in Table~\ref{tab:araya_errors}, the minimum element quality
decreases from $0.8660$ on the original mesh to
$0.3644$, $0.3771$, and $0.3403$ on the meshes
obtained using the stabilization-only, hybrid,
and Hessian-only indicators, respectively.
The corresponding mean element quality values are
$0.8599$, $0.8603$, and $0.8604$, which remain close
to the original-mesh value of $0.8660$.
No inverted elements are detected in any of the
three adapted meshes.

\begin{figure}[!htbp]
    \centering
    \begin{subfigure}[t]{0.245\textwidth}
        \centering
        \includegraphics[width=\linewidth]
        {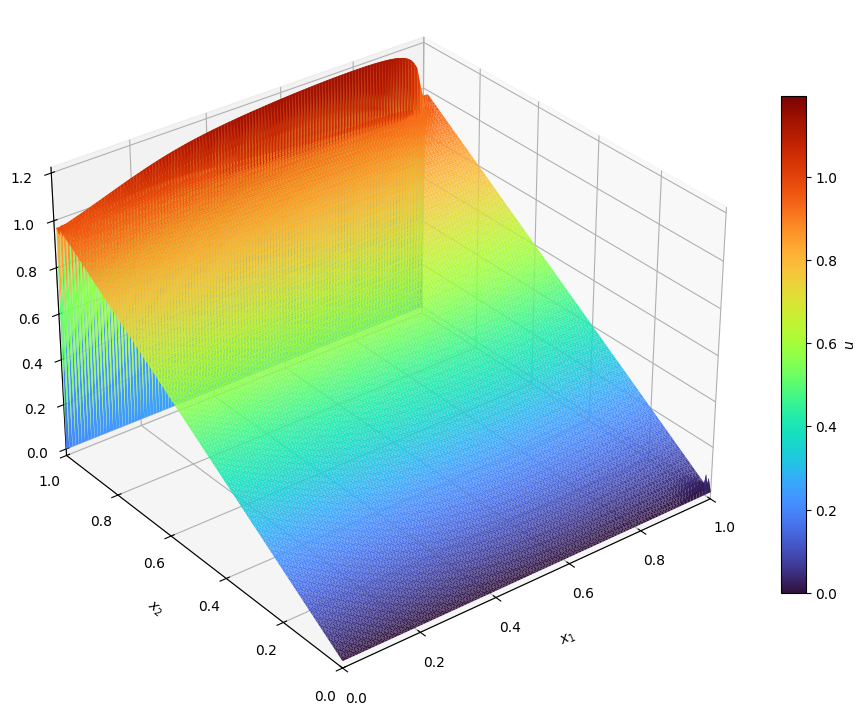}
        \caption{GFEM}
        \label{fig:araya_u_a}
    \end{subfigure}
    \hfill
    \begin{subfigure}[t]{0.245\textwidth}
        \centering
        \includegraphics[width=\linewidth]
        {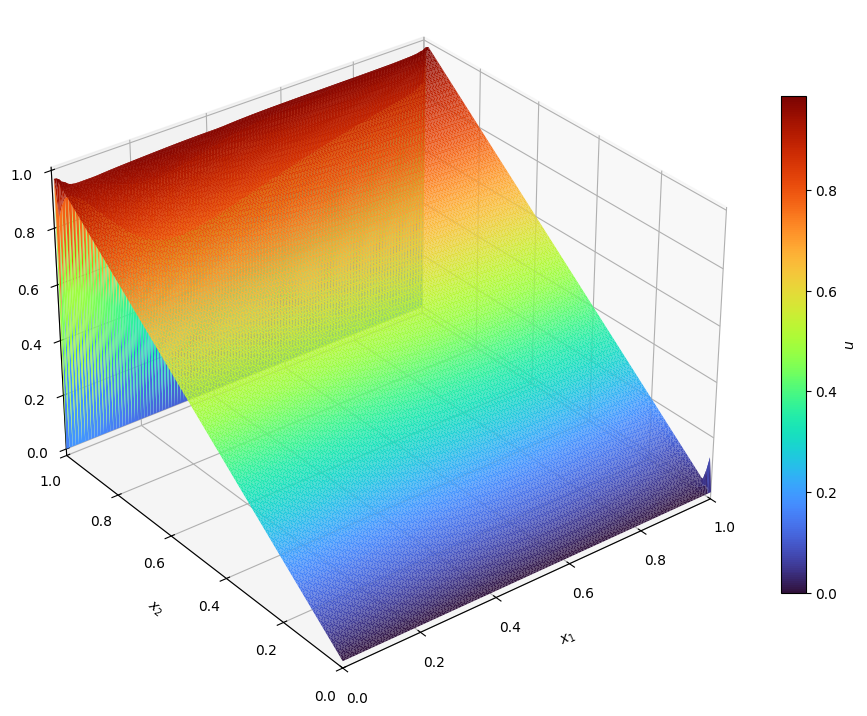}
        \caption{SUPS}
        \label{fig:araya_u_b}
    \end{subfigure}
    \hfill
    \begin{subfigure}[t]{0.245\textwidth}
        \centering
        \includegraphics[width=\linewidth]
        {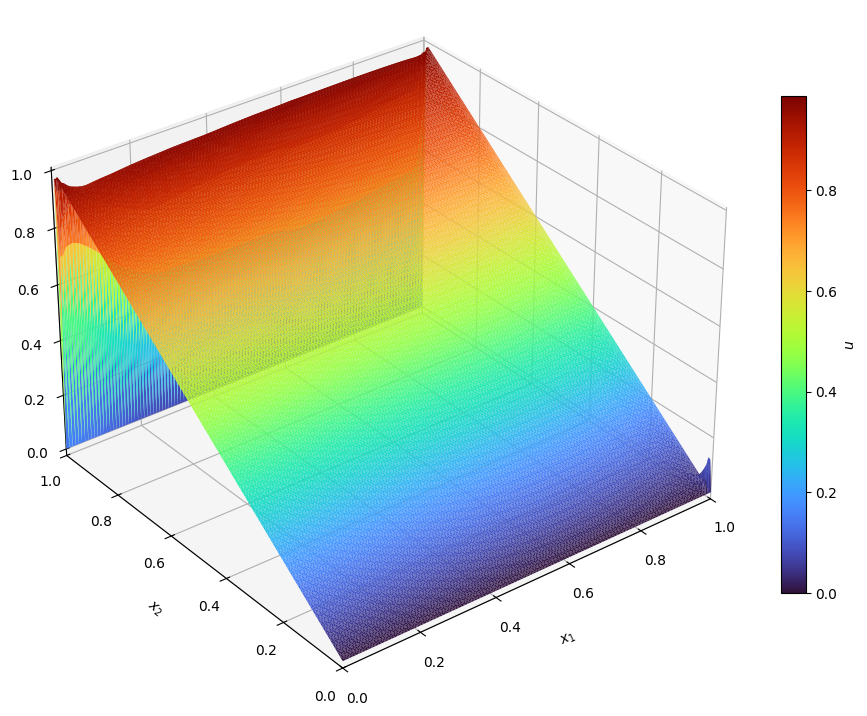}
        \caption{UM2N/SUPS}
        \label{fig:araya_u_c}
    \end{subfigure}
    \hfill
    \begin{subfigure}[t]{0.245\textwidth}
        \centering
        \includegraphics[width=\linewidth]
        {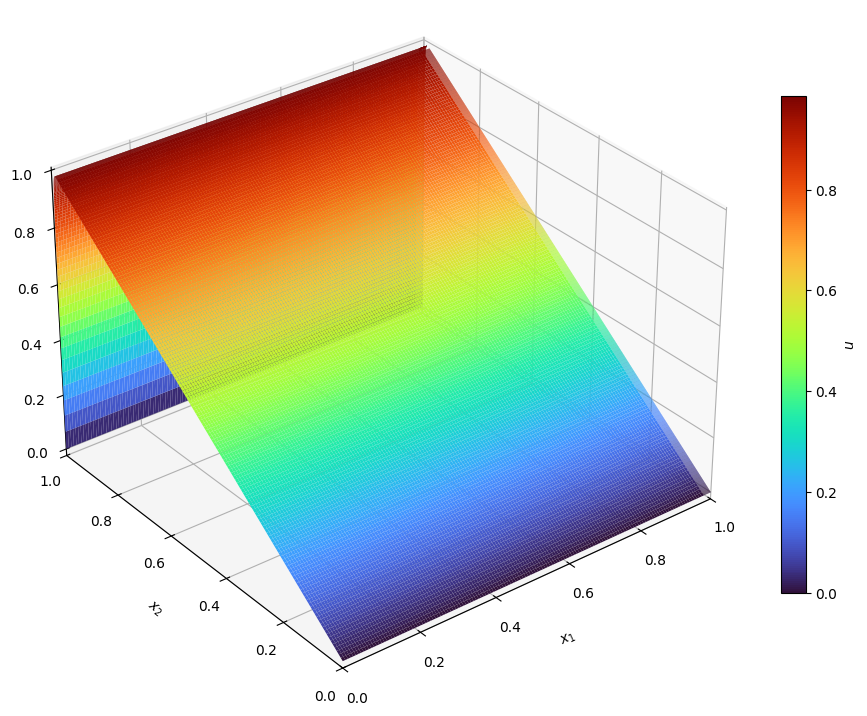}
        \caption{Exact}
        \label{fig:araya_u_d}
    \end{subfigure}
    \caption{Comparison of the $u$-component of the velocity
    in~\textit{Test~3}:
    (a) GFEM on the original mesh,
    (b) SUPS on the original mesh,
    (c) UM2N/SUPS on the hybrid-indicator-based adapted mesh,
    and (d) the analytical solution.}
    \label{fig:araya_u}
\end{figure}

\begin{figure}[!htbp]
    \centering
    \begin{subfigure}[t]{0.245\textwidth}
        \centering
        \includegraphics[width=\linewidth]
        {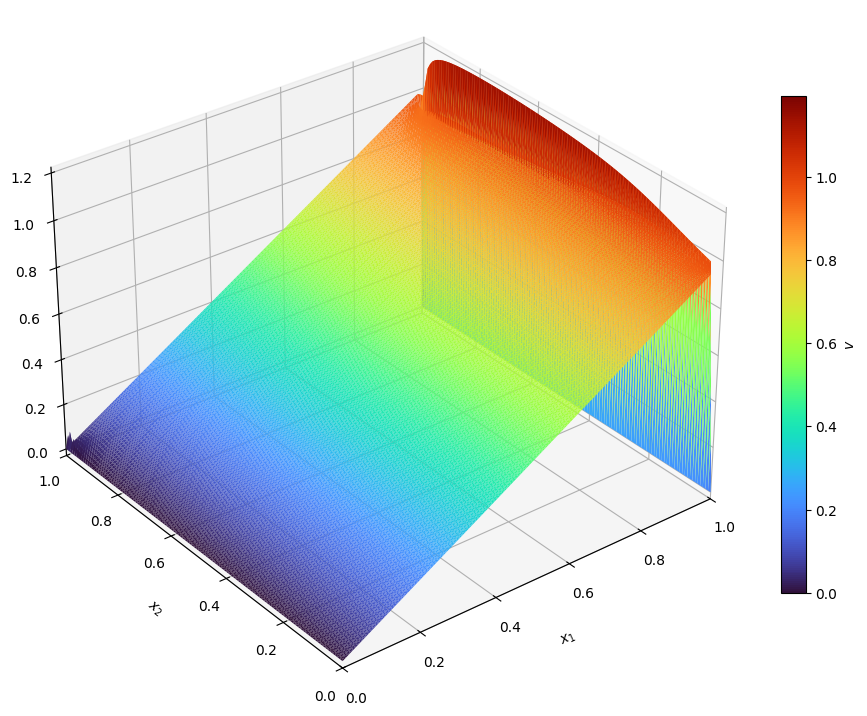}
        \caption{GFEM}
        \label{fig:araya_v_a}
    \end{subfigure}
    \hfill
    \begin{subfigure}[t]{0.245\textwidth}
        \centering
        \includegraphics[width=\linewidth]
        {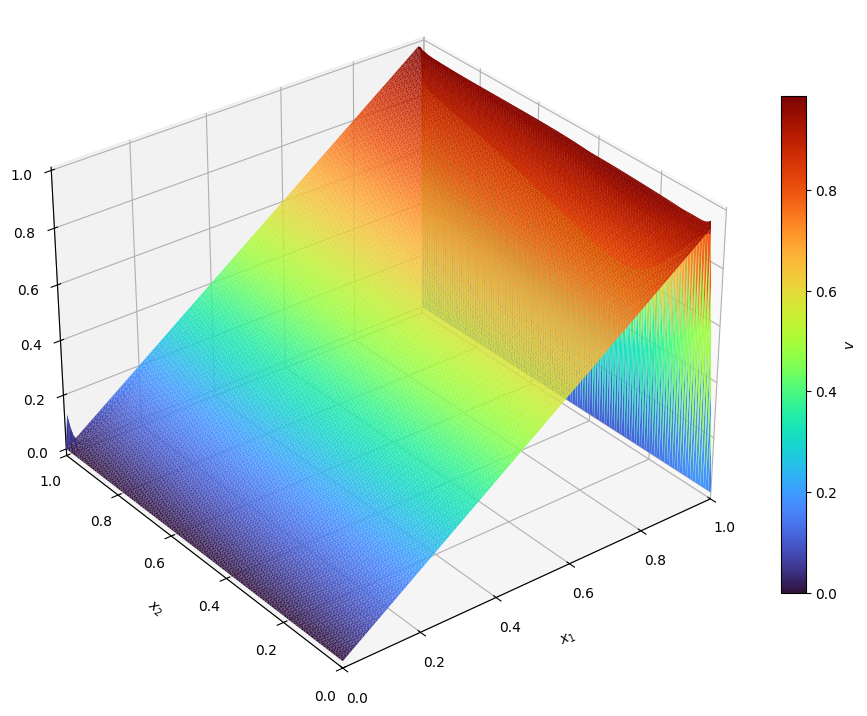}
        \caption{SUPS}
        \label{fig:araya_v_b}
    \end{subfigure}
    \hfill
    \begin{subfigure}[t]{0.245\textwidth}
        \centering
        \includegraphics[width=\linewidth]
        {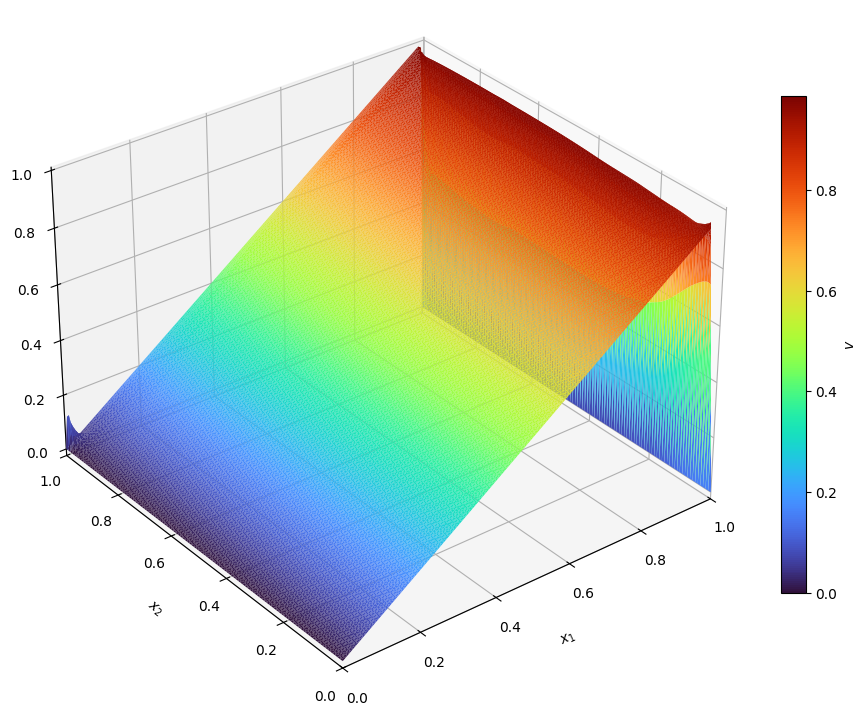}
        \caption{UM2N/SUPS}
        \label{fig:araya_v_c}
    \end{subfigure}
    \hfill
    \begin{subfigure}[t]{0.245\textwidth}
        \centering
        \includegraphics[width=\linewidth]
        {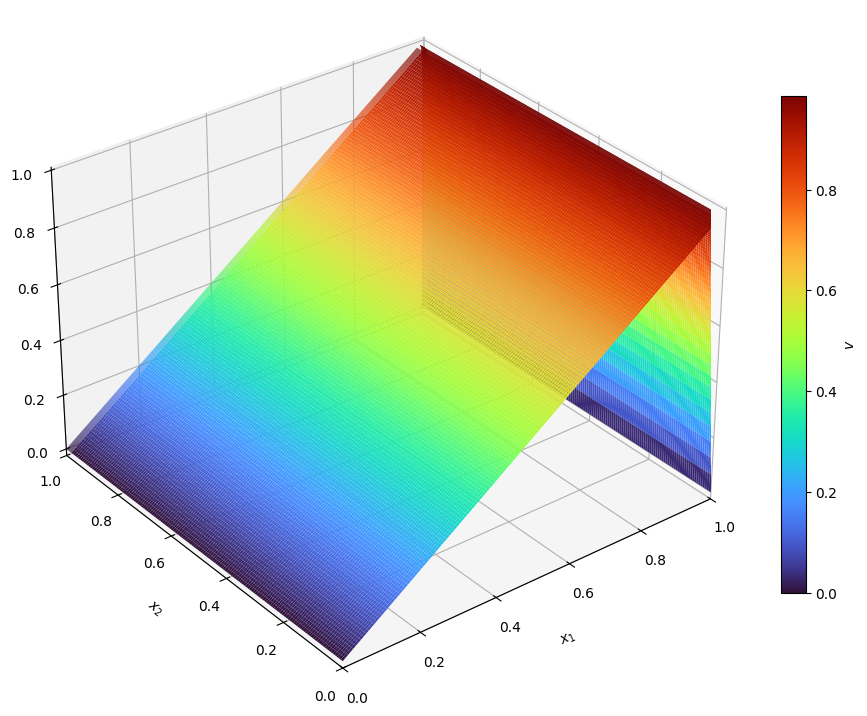}
        \caption{Exact}
        \label{fig:araya_v_d}
    \end{subfigure}
    \caption{Comparison of the $v$-component of the velocity
    in~\textit{Test~3}:
    (a) GFEM on the original mesh,
    (b) SUPS on the original mesh,
    (c) UM2N/SUPS on the hybrid-indicator-based adapted mesh,
    and (d) the analytical solution.}
    \label{fig:araya_v}
\end{figure}

Figures~\ref{fig:araya_u} and~\ref{fig:araya_v} compare
the GFEM, SUPS, and UM2N/SUPS solutions with the
analytical velocity components.
The present benchmark exhibits rapid solution variations
near the upper and right boundaries, where the $u$-
and $v$-components develop exponential boundary layers,
respectively.
The characteristic length scale of these layers is
$\nu=0.002$, which is smaller than the nominal
original-mesh spacing of $1/120\approx0.00833$.
Both figures show that GFEM exhibits overshoots near
the boundary layers, whereas SUPS suppresses these
overshoots but yields slightly  more diffusive velocity profiles.

\begin{figure}[!htbp]
    \centering
    \begin{subfigure}[t]{0.245\textwidth}
        \centering
        \includegraphics[width=\linewidth]
        {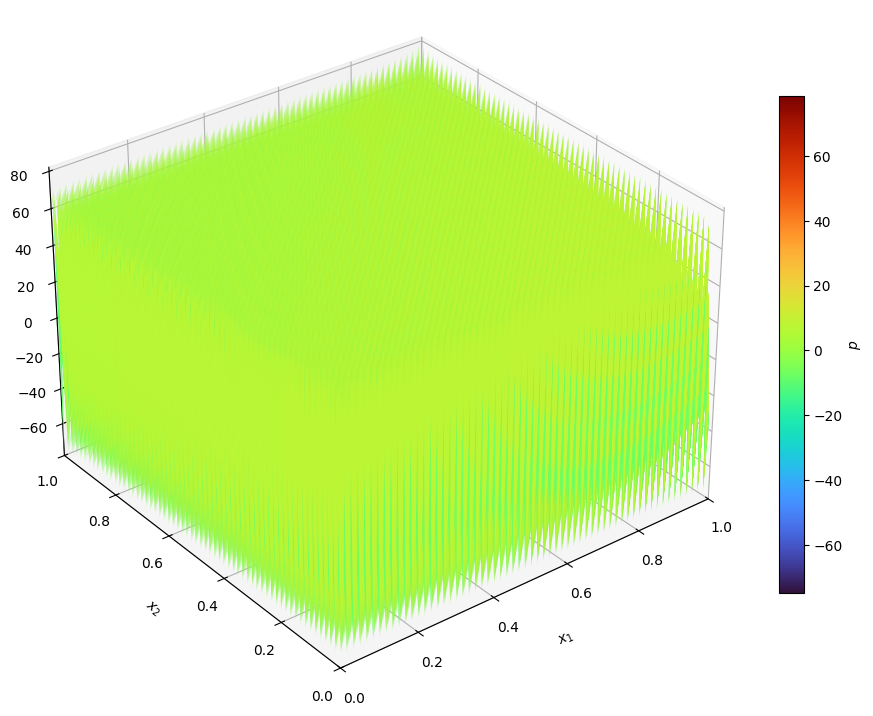}
        \caption{GFEM}
        \label{fig:araya_p_a}
    \end{subfigure}
    \hfill
    \begin{subfigure}[t]{0.245\textwidth}
        \centering
        \includegraphics[width=\linewidth]
        {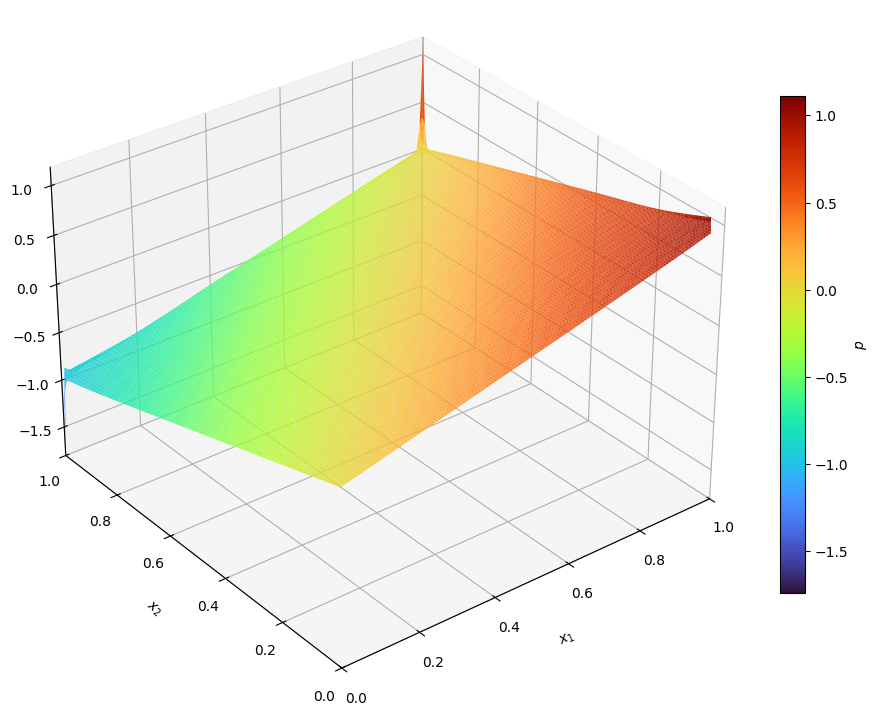}
        \caption{SUPS}
        \label{fig:araya_p_b}
    \end{subfigure}
    \hfill
    \begin{subfigure}[t]{0.245\textwidth}
        \centering
        \includegraphics[width=\linewidth]
        {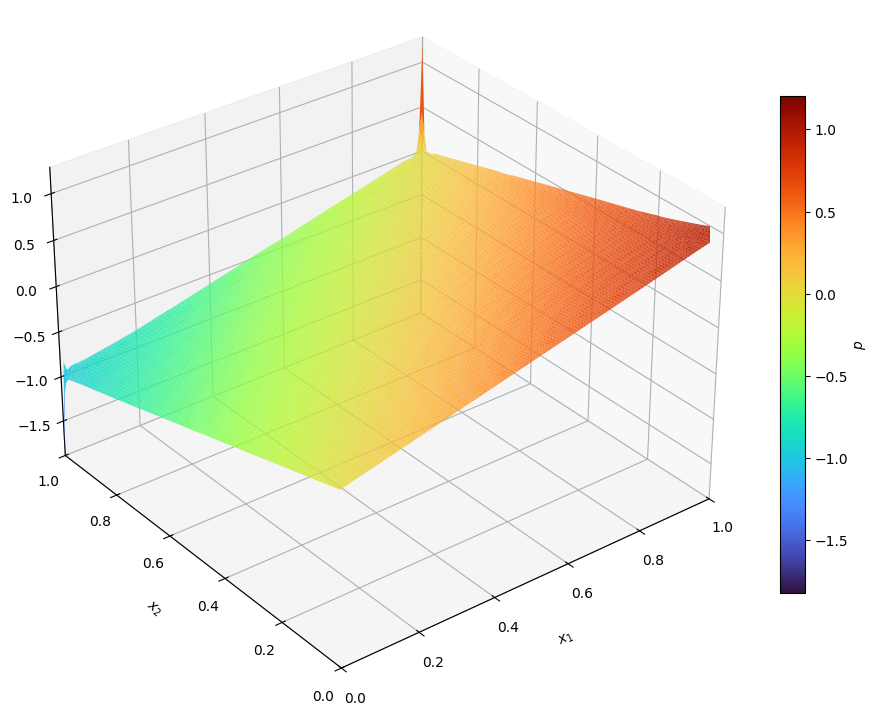}
        \caption{UM2N/SUPS}
        \label{fig:araya_p_c}
    \end{subfigure}
    \hfill
    \begin{subfigure}[t]{0.245\textwidth}
        \centering
        \includegraphics[width=\linewidth]
        {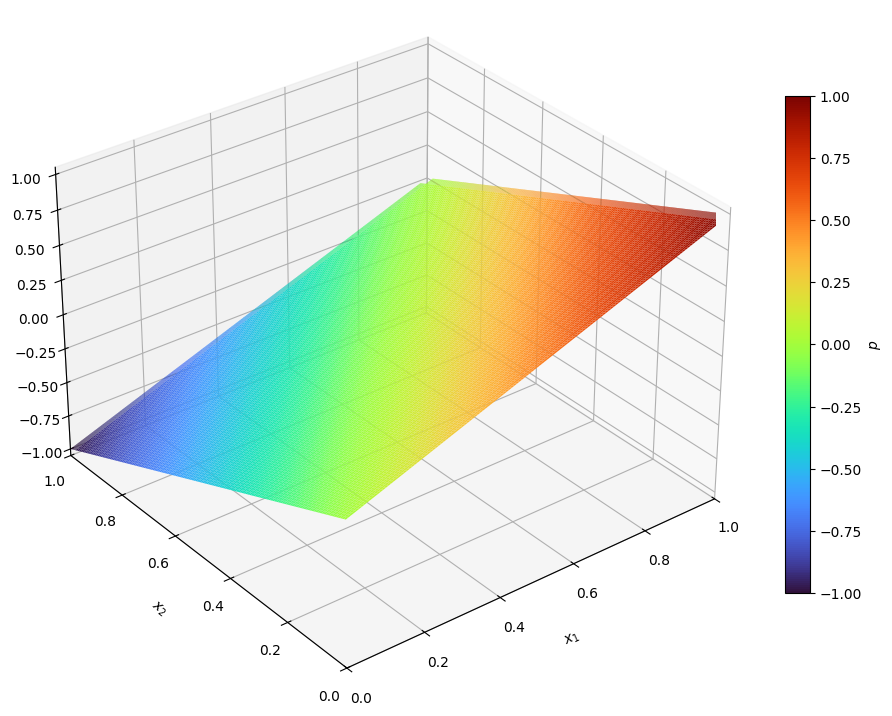}
        \caption{Exact}
        \label{fig:araya_p_d}
    \end{subfigure}
    \caption{Comparison of the pressure fields
    in~\textit{Test~3}:
    (a) GFEM on the original mesh,
    (b) SUPS on the original mesh,
    (c) UM2N/SUPS on the hybrid-indicator-based adapted mesh,
    and (d) the analytical solution.}
    \label{fig:araya_p}
\end{figure}

Figure~\ref{fig:araya_p} compares the pressure fields
obtained with GFEM, SUPS, and UM2N/SUPS with the
analytical pressure field, which varies linearly over
the computational domain.
The discrete pressure fields are aligned with the
analytical pressure by removing the arbitrary additive
pressure constant.
Despite the convergence of the nonlinear solver,
the equal-order GFEM computation yields a highly
inaccurate pressure approximation.
This behavior is expected for the chosen
$\mathbb{P}_1/\mathbb{P}_1$ element pair lacking the
inf--sup stability.
In contrast, both SUPS and UM2N/SUPS yield pressure
fields that are close to the analytical
solution.

\begin{figure}[!htbp]
    \centering
    \begin{subfigure}[t]{0.8\textwidth}
        \centering
        \includegraphics[width=\linewidth]
        {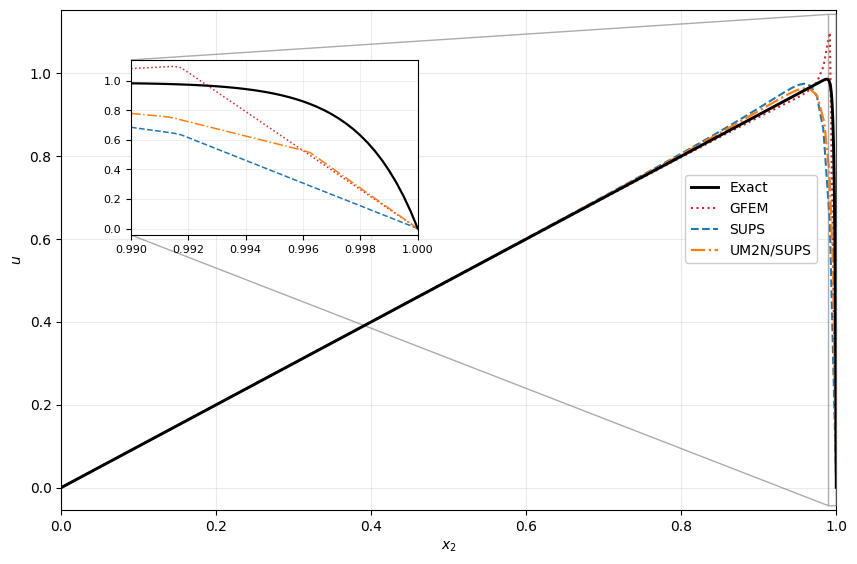}
        \caption{$u$ at $x_1=0.25$}
        \label{fig:araya_velocity_profiles_a}
    \end{subfigure}
    \hfill
    \begin{subfigure}[t]{0.8\textwidth}
        \centering
        \includegraphics[width=\linewidth]
        {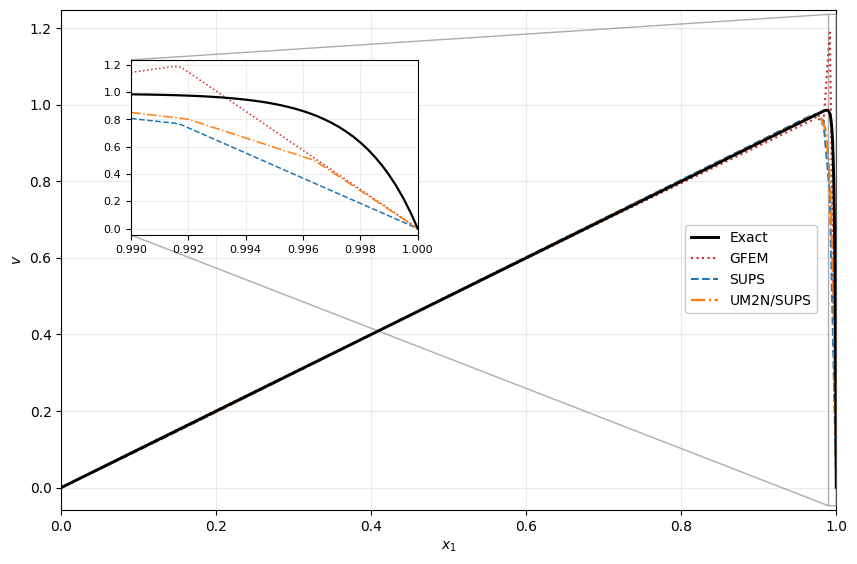}
        \caption{$v$ at $x_2=0.75$}
        \label{fig:araya_velocity_profiles_b}
    \end{subfigure}
    \caption{Comparison of the GFEM, SUPS, UM2N/SUPS,
    and analytical velocity profiles in~\textit{Test~3}:
    (a) $u$ at $x_1=0.25$ and
    (b) $v$ at $x_2=0.75$. We stress that the zoom-in has a different vertical axis than the original plot.}
    \label{fig:araya_velocity_profiles}
\end{figure}

Figure~\ref{fig:araya_velocity_profiles} presents a more
localized comparison of the GFEM, SUPS, UM2N/SUPS,
and analytical velocity components along
$x_1=0.25$ for $u$ and $x_2=0.75$ for $v$.
While GFEM exhibits overshoots near the
boundary layers, the original-mesh SUPS solution
underestimates the velocity within these layers.
UM2N/SUPS avoids the pronounced overshoots of GFEM
and provides a closer approximation to the analytical
solution within the layers than the original-mesh SUPS.
For a separate quantitative assessment,
profile RMSE values are evaluated along the centerline $x_1=0.5$
for $u$ and $x_2=0.5$ for $v$. Compared with the original-mesh SUPS
computation, hybrid mesh movement reduces the profile
RMSE values by approximately $25.81\%$ and $26.03\%$, respectively.
The reductions within the boundary-layer intervals along these centerlines
are $24.55\%$ and $24.82\%$.
Although the steep variations are not fully resolved,
mesh movement guided by the hybrid indicator improves
the local velocity approximation without increasing
the number of degrees of freedom.

\begin{figure}[!htbp]
    \centering
    \begin{subfigure}[t]{0.48\textwidth}
        \centering
        \includegraphics[width=\linewidth]
        {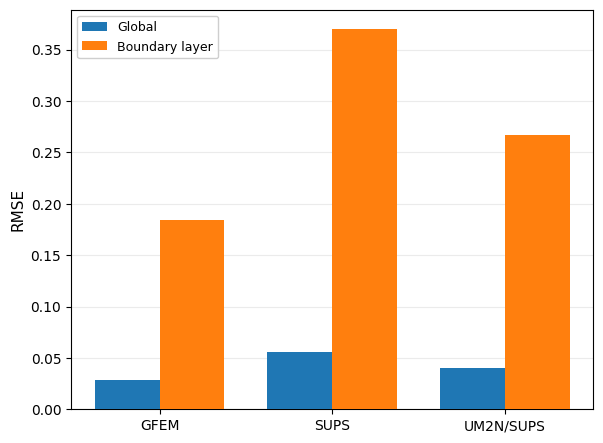}
        \caption{Velocity RMSE}
        \label{fig:araya_rmse_a}
    \end{subfigure}
    \hfill
    \begin{subfigure}[t]{0.48\textwidth}
        \centering
        \includegraphics[width=\linewidth]
        {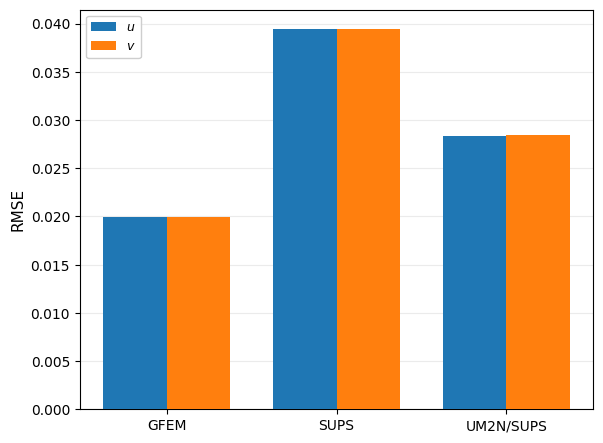}
        \caption{Component-wise RMSE}
        \label{fig:araya_rmse_b}
    \end{subfigure}
    \hfill
    \begin{subfigure}[t]{0.48\textwidth}
        \centering
        \includegraphics[width=\linewidth]
        {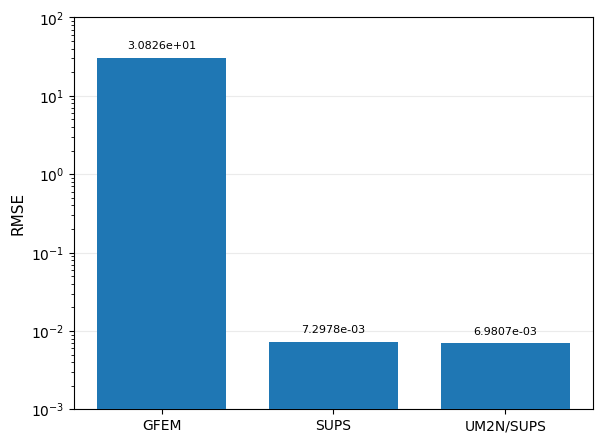}
        \caption{Pressure RMSE}
        \label{fig:araya_rmse_c}
    \end{subfigure}
    \caption{Comparison of the RMSE values obtained with
GFEM, SUPS, and UM2N/SUPS in~\textit{Test~3}:
(a) global and boundary-layer velocity vector RMSE,
(b) component-wise global velocity RMSE,
and (c) global pressure RMSE.}
\label{fig:araya_rmse}
\end{figure}

Figure~\ref{fig:araya_rmse} summarizes the velocity
and pressure RMSE values obtained with GFEM, SUPS,
and UM2N/SUPS.
As shown in Figures~\ref{fig:araya_rmse_a}
and~\ref{fig:araya_rmse_b}, the GFEM
computation yields lower velocity RMSE values than
the two stabilized computations.
However, this behavior does not extend to the
pressure approximation. As shown in Figure~\ref{fig:araya_rmse_c}, the pressure
RMSE obtained with GFEM is more than three orders
of magnitude larger than those obtained with SUPS
and UM2N/SUPS.
Compared with the original-mesh SUPS computation,
neural mesh movement reduces the global and
boundary-layer velocity RMSE values by approximately
$28.06\%$ and $27.96\%$, respectively.
Both velocity components benefit from the
mesh-adaptation procedure, while the global
pressure RMSE decreases by $4.35\%$.

In order to investigate the relative contributions of the
curvature- and stabilization-informed indicators,
an ablation study is performed by considering
$\omega=0$, $0.25$, and $1$.
The adapted-mesh computations are
compared in terms of the velocity $L^2$ error,
pressure $L^2$ error, and discrete continuity residual norm,
each normalized by its counterpart obtained from
the original-mesh SUPS computation. We introduce the following
dimensionless composite objective:
\begin{equation}
    J =
    \frac{1}{3}
    \left[
    \frac{E_{\mathbf{u}}}{E_{\mathbf{u},0}}
    +
    \frac{E_p}{E_{p,0}}
    +
    \frac{D}{D_0}
    \right],
    \label{eq:araya_composite_objective}
\end{equation}
where $E_{\mathbf{u}}$ and $E_p$ denote the velocity
and pressure $L^2$ errors, respectively, and
$D=\|\nabla\cdot\mathbf{u}^h\|_{L^2}$ denotes the
discrete continuity residual norm.
The subscript $0$ refers to the original-mesh SUPS
computation.
Consequently, $J=1$ for the original-mesh computation,
while lower values indicate a reduction in the
average normalized error measures.
This equally weighted objective is used solely as
a descriptive measure for comparing the considered
adaptation configurations and is not minimized
during the mesh-movement procedure.
\begin{figure}[!htbp]
    \centering
    \begin{subfigure}[t]{0.49\textwidth}
        \centering
        \includegraphics[width=\linewidth]
        {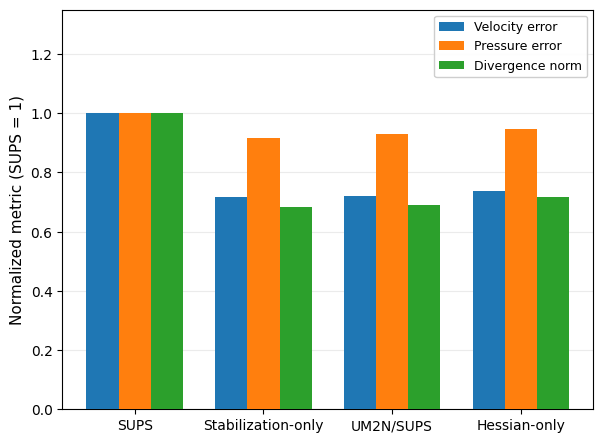}
        \caption{Normalized error measures}
        \label{fig:araya_ablation_a}
    \end{subfigure}
    \hfill
    \begin{subfigure}[t]{0.49\textwidth}
        \centering
        \includegraphics[width=\linewidth]
        {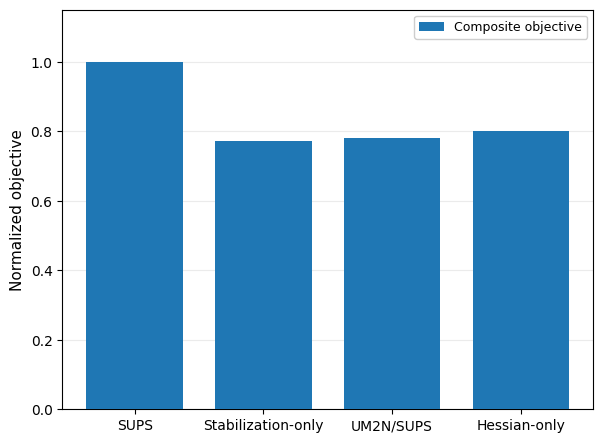}
        \caption{Composite objective}
        \label{fig:araya_ablation_b}
    \end{subfigure}
    \caption{Comparison of the stabilization-only, Hessian-only,
    and hybrid adaptation indicators in~\textit{Test~3}:
    (a) normalized velocity and pressure $L^2$ errors and
    discrete continuity residual norm, and (b) the corresponding
    composite objective.}
    \label{fig:araya_ablation}
\end{figure}
Figure~\ref{fig:araya_ablation_a} compares the three
normalized measures, while
Figure~\ref{fig:araya_ablation_b} presents the
 composite objective values.
All three adaptation configurations reduce the
velocity and pressure $L^2$ errors and the discrete
continuity residual norm relative to the original-mesh SUPS
computation.
The composite objective decreases from $1$ to
$0.7714$, $0.7799$, and $0.8008$ for the
stabilization-only, hybrid, and Hessian-only configurations,
respectively. These values correspond to reductions of approximately
$22.86\%$, $22.01\%$, and $19.92\%$.
Among these three configurations, the stabilization-only indicator
produces the lowest composite objective, whereas the hybrid indicator
yields the highest minimum element quality. Relative to the
stabilization-only configuration, the hybrid configuration increases
$J$ by approximately $1.11\%$ while increasing $q_{\min}$ by
$3.49\%$. Thus, the hybrid configuration improves upon the Hessian-only
configuration in both measures, but does not minimize the objective.

Table~\ref{tab:araya_errors} presents the global
velocity and pressure RMSE values, the velocity
RMSE in the boundary-layer regions, the discrete
continuity residual norm, and the minimum element quality
for the considered computations.
The global RMSE values are evaluated on a common
$1001\times1001$ uniformly distributed interior
sampling grid. The velocity RMSE is defined using
the Euclidean norm of the vector error, rather than
the difference between the velocity magnitudes.
The boundary-layer velocity RMSE is evaluated using
the subset of the same sampling points lying within
the region
\[
    \Omega_{\mathrm{BL}}
    =
    \left\{
    \mathbf{x}\in\Omega:
    x_1\geq 1-5\nu
    \;\text{or}\;
    x_2\geq 1-5\nu
    \right\},
\]
which comprises the upper and right boundary-layer
strips of width $5\nu=0.01$.

\begin{table}[!htbp]
    \centering
    \caption{Error and mesh-quality measures in~\textit{Test~3}
    at $\mathrm{Re}=500$.}
    \label{tab:araya_errors}
    \begingroup
    \footnotesize
    \setlength{\tabcolsep}{0.8em}
    \renewcommand{\arraystretch}{1.4}
    \begin{adjustbox}{max width=\textwidth}
    \begin{tabular}{lcrrrrrrr}
        \hline
        Method
        & FE spaces
        & DOFs
        & $\omega$
        & Velocity RMSE
        & Pressure RMSE
        & Layer RMSE
        & $\|\nabla\cdot\mathbf{u}^h\|_{L^2}$
        & $q_{\min}$ \\
        \hline
        GFEM
        & $\mathbb{P}_1/\mathbb{P}_1$
        & $87123$
        & --
        & $2.8222\times10^{-2}$
        & $3.0826\times10^{1}$
        & $1.8449\times10^{-1}$
        & $4.8464$
        & $0.8660$ \\
        SUPS
        & $\mathbb{P}_1/\mathbb{P}_1$
        & $87123$
        & --
        & $5.5829\times10^{-2}$
        & $7.2978\times10^{-3}$
        & $3.7040\times10^{-1}$
        & $1.1945$
        & $0.8660$ \\
        \hline
        Stabilization-only
        & $\mathbb{P}_1/\mathbb{P}_1$
        & $87123$
        & $0$
        & $3.9971\times10^{-2}$
        & $6.8851\times10^{-3}$
        & $2.6512\times10^{-1}$
        & $0.8157$
        & $0.3644$ \\
        UM2N/SUPS
        & $\mathbb{P}_1/\mathbb{P}_1$
        & $87123$
        & $0.25$
        & $4.0164\times10^{-2}$
        & $6.9807\times10^{-3}$
        & $2.6685\times10^{-1}$
        & $0.8254$
        & $0.3771$ \\
        Hessian-only
        & $\mathbb{P}_1/\mathbb{P}_1$
        & $87123$
        & $1$
        & $4.1221\times10^{-2}$
        & $7.1029\times10^{-3}$
        & $2.7498\times10^{-1}$
        & $0.8559$
        & $0.3403$ \\
        \hline
        Taylor--Hood
        & $\mathbb{P}_2/\mathbb{P}_1$
        & $260403$
        & --
        & $4.9924\times10^{-3}$
        & $2.0378\times10^{-3}$
        & $3.4747\times10^{-2}$
        & $2.3244$
        & $0.8660$ \\
        \hline
    \end{tabular}
    \end{adjustbox}
    \endgroup
\end{table}

The comparison between GFEM and SUPS on the original
mesh highlights the importance of stabilization for
equal-order velocity--pressure approximations.
Although the GFEM computation yields lower global
and boundary-layer velocity RMSE values, its pressure
RMSE is approximately $4.22\times10^3$ times larger
than that obtained with SUPS.
Furthermore, introducing stabilization reduces the
discrete continuity residual norm by approximately
75.35\%, from 4.8464 to 1.1945.
The pressure $H^1$ seminorm error also decreases
substantially, from $1.8092\times10^4$ for GFEM
to $1.3843$ for SUPS.
As evidenced by the pressure fields in
Figure~\ref{fig:araya_p}, neither convergence of the nonlinear
solver nor a relatively low velocity error alone
guarantees an accurate velocity--pressure approximation.

Considering the original-mesh SUPS computation as the
baseline, all three adaptation configurations reduce the global
velocity and pressure RMSE values and the boundary-layer velocity RMSE.
For the hybrid configuration, the global velocity
RMSE decreases by 28.06\%, from $5.5829\times10^{-2}$
to $4.0164\times10^{-2}$.
The boundary-layer velocity RMSE and the integral-based velocity
$L^2$ error decrease by $27.96\%$ and $28.06\%$, respectively.
The improvements in the pressure approximation depend on the error
measure and the spatial region under consideration. For UM2N/SUPS, mesh movement reduces the global
pressure RMSE by 4.35\%, the pressure $L^2$ error
by 7.07\%, and the pressure MAE by 44.63\%.
Outside the two boundary-layer strips, the pressure RMSE decreases
by $38.33\%$, whereas within their union, it increases by $7.20\%$.
The stabilization-only and Hessian-only configurations exhibit similar
qualitative behavior.

Regarding incompressibility, all three adaptation configurations
reduce the discrete continuity residual. For UM2N/SUPS, the continuity residual norm decreases
by 30.90\%, from 1.1945 to 0.8254. The stabilization-only configuration yields a
reduction of 31.71\%, compared with 28.35\%
for the Hessian-only configuration.
Mesh movement therefore improves discrete incompressibility without
modifying the stabilized formulation.
The velocity $H^1$ seminorm error decreases from $16.4938$ to
$12.9029$ for UM2N/SUPS, corresponding to a reduction of $21.77\%$.
In contrast, the pressure $H^1$ seminorm error increases from
$1.3843$ to $1.4619$, corresponding to an increase of $5.61\%$.
The sampled maximum velocity error decreases by $1.88\%$, whereas
the sampled maximum pressure error increases by $8.25\%$.
Thus, the improvements in global pressure accuracy do not extend to
all local and derivative-based pressure error measures.

Among the computations reported in
Table~\ref{tab:araya_errors}, the 
Taylor--Hood discretization yields the lowest
velocity and pressure RMSE values.
In particular, its substantially lower pressure
error compared with the equal-order GFEM computation
is consistent with the inf--sup stability of the
$\mathbb{P}_2/\mathbb{P}_1$ element pair.
However, this discretization also employs a higher-order
velocity approximation and approximately three times
as many degrees of freedom.
Also, its discrete continuity residual norm
is higher than those of the SUPS computations in this test.
Additional computations isolate the PSPG- and LSIC-informed
indicators while retaining the SUPS finite element formulation.
The PSPG-only and LSIC-only configurations yield composite objectives
of $0.7683$ and $0.7958$, and minimum element qualities of $0.3227$
and $0.3697$, respectively. The PSPG-only indicator improves $J$ by
approximately $0.40\%$ relative to the stabilization-only configuration
in these CPU experiments ($J=0.7714$, $q_{\min}=0.3644$), but produces
more distorted elements according to $q_{\min}$.
The LSIC-only indicator yields a smaller pressure $L^2$ error than
the PSPG-only indicator, but a larger continuity residual norm.

The sensitivity study with $\alpha=2$ and $\tilde{p}=0.30$ shows
that $J$ increases from $0.7714$ at $\omega=0$ to $0.8008$
at $\omega=1$, whereas the largest sampled $q_{\min}$ ($0.3853$)
is obtained at $\omega=0.5$. At the common setting $\omega=0.25$,
the CPU-based results are $J=0.7799$ and $q_{\min}=0.3771$,
consistent with the optimized computations.
The amplitude and exponent sweeps are conducted at the earlier
hybrid weight $\omega=0.75$, varying one parameter at a time.
At this weight, reducing $\alpha$ from $2$ to $0.5$ with
$\tilde{p}=0.30$ increases $q_{\min}$ from $0.3543$ to $0.4798$,
but also increases $J$ from $0.7914$ to $0.8413$. Similarly,
reducing $\tilde{p}$ from $0.30$ to $0.10$ at $\alpha=2$
increases $q_{\min}$ to $0.4796$ and $J$ to $0.8412$.
Improving mesh quality may thus come at the expense
of solution accuracy. The common parameter setting
is not a formulation-specific optimum.

		\subsection{Test 4: Unsteady flow around a circular cylinder}
\label{sec:test_cylinder}
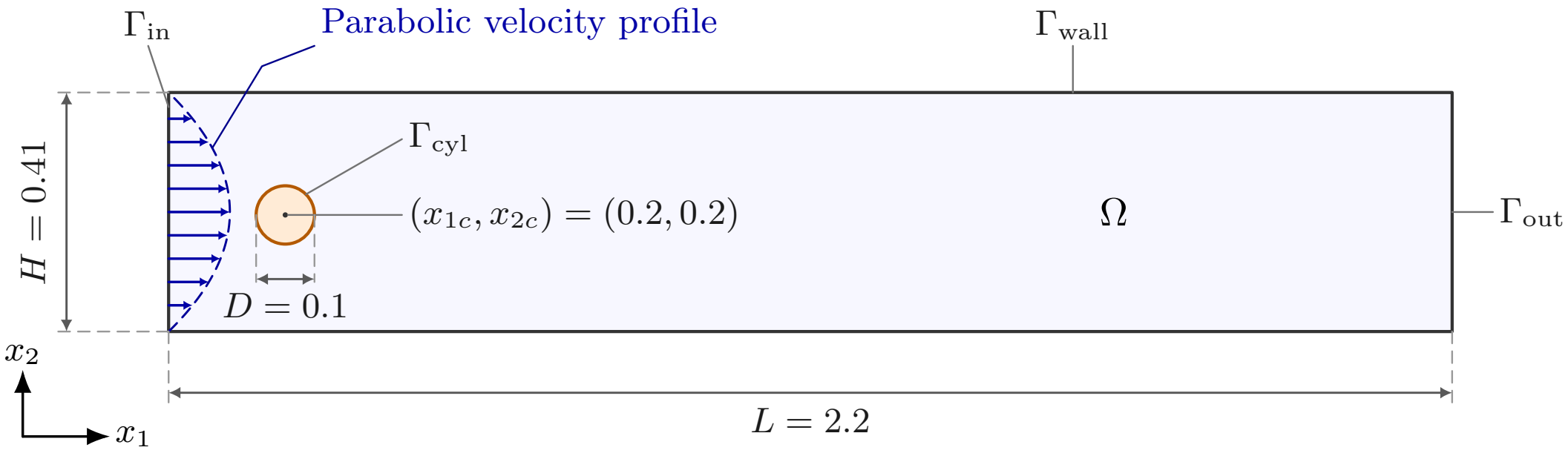
\begin{figure}[!htbp]
	\centering
	\begin{tikzpicture}[
    x=5.2cm, y=5.2cm,
    line cap=round, line join=round,
    >=Latex, font=\small,
    boundary/.style={draw=black!80, line width=0.8pt},
    domainfill/.style={fill=blue!3},
    cylfill/.style={fill=orange!16, draw=orange!70!black, line width=0.8pt},
    flowline/.style={-{Latex[length=2.3pt,width=2.4pt]}, draw=blue!65!black, line width=0.65pt},
    profile/.style={draw=blue!60!black, densely dashed, line width=0.55pt},
    leader/.style={draw=black!55, line width=0.45pt},
    helper/.style={draw=black!40, densely dashed, line width=0.45pt},
    dimline/.style={{Latex[length=3pt,width=3pt]}-{Latex[length=3pt,width=3pt]}, draw=black!65, line width=0.55pt},
    annotation/.style={inner sep=1.5pt, text=black!90}
]
    \def\L{2.2}
    \def\H{0.41}
    \def\xc{0.2}
    \def\yc{0.2}
    \def\R{0.05}
    \def\A{0.105} 

    \fill[domainfill] (0,0) rectangle (\L,\H);
    \draw[boundary] (0,0) rectangle (\L,\H);
    \filldraw[cylfill] (\xc,\yc) circle (\R);
    \fill[black!80] (\xc,\yc) circle[radius=0.0045];

    \foreach \yy in {0.045,0.085,0.125,0.165,0.205,0.245,0.285,0.325,0.365}{
        \pgfmathsetmacro{\vel}{\A*(1-(2*\yy/\H-1)^2)}
        \draw[flowline] (0,\yy) -- (\vel,\yy);
    }
    \draw[profile] plot[smooth,domain=0:\H,samples=81]
        ({\A*(1-(2*\x/\H-1)^2)},{\x});

    \node[annotation, anchor=south] (inletLabel) at (-0.035,0.49)
        {$\Gamma_{\mathrm{in}}$};
    \draw[leader] (inletLabel.south) -- (0,0.385);
    \node[annotation, anchor=south west, text=blue!65!black] (profileLabel)
        at (0.25,0.49) {Parabolic velocity profile};
    \draw[leader, draw=blue!55!black] (profileLabel.south west) -- (0.16,0.455) -- (0.075,0.315);
    \node[annotation, anchor=south] (wallLabel) at (1.55,0.49)
        {$\Gamma_{\mathrm{wall}}$};
    \draw[leader] (wallLabel.south) -- (1.55,\H);
    \node[annotation, anchor=west] (outletLabel) at (\L+0.07,\H/2)
        {$\Gamma_{\mathrm{out}}$};
    \draw[leader] (\L,\H/2) -- (outletLabel.west);

    \node[annotation, anchor=west] (cylLabel) at (0.40,0.33)
        {$\Gamma_{\mathrm{cyl}}$};
    \draw[leader] (\xc+0.035355,\yc+0.035355) -- (cylLabel.west);
    \node[annotation, anchor=west] (centerLabel) at (0.40,0.20)
        {$(x_{1c},x_{2c})=(0.2,0.2)$};
    \draw[leader] (\xc+0.0045,\yc) -- (centerLabel.west);
    \node[font=\normalsize] at (1.62,0.205) {$\Omega$};

    \draw[helper] (\xc-\R,\yc) -- (\xc-\R,0.085);
    \draw[helper] (\xc+\R,\yc) -- (\xc+\R,0.085);
    \draw[dimline] (\xc-\R,0.09) -- (\xc+\R,0.09);
    \node[annotation, anchor=north] at (\xc,0.078) {$D=0.1$};

    \draw[helper] (0,0) -- (-0.20,0);
    \draw[helper] (0,\H) -- (-0.20,\H);
    \draw[dimline] (-0.175,0) -- (-0.175,\H);
    \node[annotation, rotate=90, anchor=south] at (-0.20,\H/2) {$H=0.41$};
    \draw[helper] (0,0) -- (0,-0.13);
    \draw[helper] (\L,0) -- (\L,-0.13);
    \draw[dimline] (0,-0.105) -- (\L,-0.105);
    \node[annotation, anchor=north] at (\L/2,-0.12) {$L=2.2$};

    \draw[->, line width=0.65pt] (-0.25,-0.18) -- (-0.10,-0.18)
        node[right,inner sep=1pt] {$x_1$};
    \draw[->, line width=0.65pt] (-0.25,-0.18) -- (-0.25,-0.065)
        node[above,inner sep=1pt] {$x_2$};
\end{tikzpicture}
	\caption{
		Computational domain and boundary partition for the unsteady flow
		around a circular cylinder in~\textit{Test 4}.}
	\label{fig:cylinder_domain}
\end{figure}

The final benchmark considers the two-dimensional
time-dependent incompressible flow around a circular
cylinder investigated in several studies~\cite{John2004, John2010, Abali2019},
based on the classical Sch\"afer--Turek benchmark
geometry~\cite{Schfer1996}.
The flow is governed by the incompressible
Navier--Stokes equations introduced in
Section~\ref{sec:ns} and is discretized using
the SUPS formulation described in
Section~\ref{sec:supg_pspg_lsic}.
Since velocity Dirichlet conditions are prescribed
over the entire boundary, the pressure is determined
only up to an additive constant and is normalized
by imposing~\cite{John2010}
\begin{equation}
    \int_{\Omega} p\,\mathrm{d}\Omega = 0.
    \label{eq:cylinder_pressure_normalization}
\end{equation}
The computational domain and its boundary partition are illustrated in
Figure~\ref{fig:cylinder_domain}. The two-dimensional channel has a length
$L=2.2$ and height $H=0.41$ and contains a circular cylinder with a diameter
$D=0.1$ centered at
$(x_{1c},x_{2c})=(0.2,0.2)$.
		
Following John~\cite{John2004}, the flow is initially at rest,
\begin{equation}
    \mathbf{u}(\mathbf{x}, 0)=0
    \qquad \text{in } \Omega.
    \label{eq:cylinder_initial}
\end{equation}
A time-dependent parabolic velocity profile is prescribed at both the
inlet and outlet boundaries,
\begin{equation}
    \mathbf{u}(x_1,x_2, t)
    =
    \frac{6\sin(\pi t/8)}{0.41^2}
    \begin{bmatrix}
        x_2(0.41-x_2)\\
        0
    \end{bmatrix},
    \qquad
    \text{on } \quad
    \Gamma_{\mathrm{in}}\cup\Gamma_{\mathrm{out}},
    \quad 0<t\leq8,
    \label{eq:cylinder_inout}
\end{equation}
while no-slip boundary conditions are imposed on the channel walls and
the cylinder surface,
\begin{equation}
    \mathbf{u}=0
    \qquad
    \text{on } \quad
    \Gamma_{\mathrm{wall}}\cup\Gamma_{\mathrm{cyl}}.
    \label{eq:cylinder_noslip}
\end{equation}
The kinematic viscosity, fluid density, and final time are given as $\nu=10^{-3}$, $\rho=1$, $t_\mathrm{f}=8$. The corresponding mean flow velocity is $U(t)=\sin(\pi t/8)$, such that $U_{\max}=1$. Based on the cylinder diameter $D=0.1$, the
time-dependent Reynolds number therefore satisfies
\begin{equation}
    0\leq \mathrm{Re}(t)
    =
    \frac{U(t)D}{\nu}
    \leq100.
    \label{eq:cylinder_reynolds}
\end{equation}
The computational domain is discretized using a
straight-sided triangular Gmsh mesh with an initial
target element size of $h=0.006$.
Temporal integration is performed using the
Crank--Nicolson scheme with
\[
    \varDelta t = 5\times10^{-3},
\]
resulting in $1600$ time steps over the interval
$0\leq t\leq8$.
The same finite element formulation, approximation
spaces, temporal scheme, and time-step size are
retained for the original- and moved-mesh computations.
The characteristic velocity entering the PSPG
stabilization parameter is set to $U_{\mathrm{ref}}=1$.
As in~\textit{Test~3}, mesh movement is guided by a
hybrid indicator combining recovered velocity-curvature
information with the local PSPG- and LSIC-informed
quantities defined in Eqs.~\eqref{eq:pspg_indicator}
and~\eqref{eq:lsic_indicator}, respectively.
The hybrid indicator is constructed according to
Eq.~\eqref{eq:hybrid_indicator_ns}, with
$\omega=0.25$.
The corresponding weights of the Hessian-, PSPG-, and
LSIC-informed indicators are $0.25$, $0.375$, and $0.375$,
respectively. The remaining monitor parameters are set to
$\alpha=2$ and $\tilde{p}=0.30$, consistently with the
common configuration used in the preceding benchmarks.

The benchmark is assessed not only through the
resulting velocity and pressure fields but also through integral and
point-wise quantities of interest that characterize the interaction
between the unsteady flow and the cylinder. In particular, the drag and lift coefficients are defined as
\begin{equation}
    C_D(t)
    =
    \frac{2F_D(t)}
    {\rho U_{\max}^{2}D},
    \qquad
    C_L(t)
    =
    \frac{2F_L(t)}
    {\rho U_{\max}^{2}D},
    \label{eq:drag_lift_coefficients}
\end{equation}
where $F_D(t)$ and $F_L(t)$ denote the drag and lift forces exerted by
the fluid on the cylinder, respectively. Since $\rho=1$ for the present benchmark,
the following volume functionals are expressed
in their unit-density form. In our computations,
the primary drag and lift evaluations are obtained using the
unsteady volume functionals given in~\cite{John2010}. Let $\mathbf{v}_D$ and $\mathbf{v}_L$ denote
harmonic lifting functions that take the values
$(1,0)^T$ and $(0,1)^T$, respectively, on the cylinder
boundary and vanish on the outer boundaries.
The lifting functions are computed in the continuous
piecewise-linear vector finite element space by
solving
\[
    -\Delta\mathbf{v}_i=0
    \quad\text{in }\Omega,
    \qquad i\in\{D,L\},
\]
subject to the corresponding Dirichlet boundary
conditions. The force coefficients are evaluated as~\cite{John2010}
\begin{align}
    C_D^{\mathrm{vol}}(t)
    &=
    -\frac{2}{U_{\max}^{2}D}
    \int_{\Omega}
    \left[
    \frac{\partial\mathbf{u}}{\partial t}\cdot\mathbf{v}_D
    +
    \nu\,
    \nabla\mathbf{u}:\nabla\mathbf{v}_D
    +
    \bigl((\mathbf{u}\cdot\nabla)\mathbf{u}\bigr)
    \cdot\mathbf{v}_D
    -
    p\,\nabla\cdot\mathbf{v}_D
    \right]
    \,\mathrm{d}\Omega,
    \label{eq:cylinder_drag_volume}
    \\
    C_L^{\mathrm{vol}}(t)
    &=
    -\frac{2}{U_{\max}^{2}D}
    \int_{\Omega}
    \left[
    \frac{\partial\mathbf{u}}{\partial t}\cdot\mathbf{v}_L
    +
    \nu\,
    \nabla\mathbf{u}:\nabla\mathbf{v}_L
    +
    \bigl((\mathbf{u}\cdot\nabla)\mathbf{u}\bigr)
    \cdot\mathbf{v}_L
    -
    p\,\nabla\cdot\mathbf{v}_L
    \right]
    \,\mathrm{d}\Omega.
    \label{eq:cylinder_lift_volume}
\end{align}
At the discrete time level $t_n$, the temporal derivative appearing in
these functionals is approximated as
\begin{equation}
	\left.
	\frac{\partial\mathbf{u}}{\partial t}
	\right|_{t=t_n}
	\approx
	\frac{\mathbf{u}^{n}-\mathbf{u}^{n-1}}{\varDelta t}.
	\label{eq:cylinder_qoi_time_derivative}
\end{equation}
As an independent cross-check, the forces are also evaluated directly
from the traction on the cylinder boundary. 
The surface-based drag and lift
coefficients are evaluated as
\begin{align}
    C_D^{\mathrm{surf}}(t)
    &=
    -\frac{2}{\rho U_{\max}^{2}D}
    \int_{\Gamma_{\mathrm{cyl}}}
    (\boldsymbol{\sigma}\mathbf{n})
    \cdot\mathbf{e}_1
    \,\mathrm{d}\Gamma,
    \label{eq:cylinder_drag_surface}
    \\
    C_L^{\mathrm{surf}}(t)
    &=
    -\frac{2}{\rho U_{\max}^{2}D}
    \int_{\Gamma_{\mathrm{cyl}}}
    (\boldsymbol{\sigma}\mathbf{n})
    \cdot\mathbf{e}_2
    \,\mathrm{d}\Gamma,
    \label{eq:cylinder_lift_surface}
\end{align}
where $\mathbf{e}_1=(1,0)^T$ and
$\mathbf{e}_2=(0,1)^T$ denote the unit vectors
in the streamwise and transverse directions,
respectively.

In addition, the pressure difference between the front and rear points
of the cylinder is evaluated as
\begin{equation}
    \Delta p(t)
    =
    p(0.15,0.2,t)
    -
    p(0.25,0.2,t).
    \label{eq:cylinder_pressure_difference}
\end{equation}
		The numerical results are compared with the high-accuracy reference
values reported by John~\cite{John2004}. In particular,
\begin{equation}
    C_{D,\max}^{\mathrm{ref}}
    =
    2.950921575,
    \qquad
    C_{L,\max}^{\mathrm{ref}}
    =
    0.47795,
    \qquad
    \Delta p^{\mathrm{ref}}(t=8)
    =
    -0.1116.
    \label{eq:cylinder_reference_values}
\end{equation}
The reference time instants for the maximum drag and lift
coefficients are
\begin{equation}
    t\!\left(C_{D,\max}^{\mathrm{ref}}\right)
    =
    3.936250,
    \qquad
    t\!\left(C_{L,\max}^{\mathrm{ref}}\right)
    =
    5.693125.
    \label{eq:cylinder_reference_times}
\end{equation}
In addition to the original-mesh SUPS computation,
three mesh-adaptation strategies are investigated:
final-time, time-aggregated, and periodic online
mesh adaptation.
For the final-time and time-aggregated strategies,
the complete transient problem is first solved on
the original mesh.
The Hessian-, PSPG-, and LSIC-informed indicators
are evaluated at the sampled times
$t_k=k$, $k=1,\ldots,8$, and normalized independently
using the $Q_{99}$-based procedure described in
Section~\ref{sec:stabilization_indicator}.
At each sampled time, the hybrid indicator is
constructed according to
Eq.~\eqref{eq:hybrid_indicator_ns} as
\begin{equation}
    I_\omega(\mathbf{x},t_k)
    =
    \omega\widehat{I}_H(\mathbf{x},t_k)
    +
    \frac{1-\omega}{2}
    \left[
        \widehat{I}_{\mathrm{PSPG}}(\mathbf{x},t_k)
        +
        \widehat{I}_{\mathrm{LSIC}}(\mathbf{x},t_k)
    \right],
    \label{eq:cylinder_hybrid_indicator}
\end{equation}
with $\omega=0.25$.

For the final-time adaptation strategy, the monitor
is constructed exclusively from the indicator
evaluated at $t=t_\mathrm{f}=8$,
\begin{equation}
    m_\omega^{\mathrm{FT}}(\mathbf{x})
    =
    1+
    \alpha
    \left[I_\omega(\mathbf{x},t_\mathrm{f})\right]^{\tilde{p}}.
    \label{eq:cylinder_final_time_monitor}
\end{equation}
The pretrained UM2N model is applied once to
redistribute the original mesh vertices.
For the time-aggregated adaptation strategy,
a single indicator is constructed by taking the
nodal maximum of the hybrid indicators over
the sampled times,
\begin{equation}
    I_\omega^{\mathrm{TA}}(\mathbf{x})
    =
    \max_{k=1,\ldots,8}
    I_\omega(\mathbf{x},t_k).
    \label{eq:cylinder_aggregated_indicator}
\end{equation}
The associated monitor is defined as
\begin{equation}
    m_\omega^{\mathrm{TA}}(\mathbf{x})
    =
    1+
    \alpha
    \left[I_\omega^{\mathrm{TA}}(\mathbf{x})\right]
    ^{\tilde{p}}.
    \label{eq:cylinder_aggregated_monitor}
\end{equation}
The pretrained UM2N model is again applied 
once to the original mesh.

For assessing the effect of periodic mesh redistribution,
a complementary online mesh-movement strategy is
also considered.
In this case, UM2N is applied after every $100$
solved time steps, corresponding to the adaptation
interval
\begin{equation}
    \varDelta t_{\mathrm{adapt}}
    =
    100\varDelta t
    =
    0.5.
    \label{eq:cylinder_adaptation_interval}
\end{equation}
The adaptation time instants are
$t=0.5,1.0,\ldots,8.0$.
The indicators and inter-mesh solution transfer are handled
according to Algorithm~\ref{alg:online_adaptation}.
All three indicators are normalized independently
using the same $Q_{99}$-based procedure employed
for the final-time and time-aggregated strategies.
The instantaneous hybrid indicator is constructed
according to Eq.~\eqref{eq:cylinder_hybrid_indicator},
with $\omega=0.25$, and the associated monitor
is obtained as
\begin{equation}
    m_\omega^{\mathrm{online}}(\mathbf{x},t_n)
    =
    1+
    \alpha
    \left[I_\omega(\mathbf{x},t_n)\right]^{\tilde{p}},
    \label{eq:cylinder_online_monitor}
\end{equation}
with $\alpha=2$ and $\tilde{p}=0.30$.
A total of $16$ mesh-adaptation operations are
performed during the online computation.
However, only the first $15$ adapted meshes are
used in subsequent time steps.
The final adaptation operation at $t=t_\mathrm{f}=8$ is
performed solely for diagnostic purposes.
Consequently, the reported final-time solution,
mesh-quality measures, and quantities of interest
associated with the solved mesh correspond to
the mesh used in the final Crank--Nicolson step,
rather than the mesh obtained after the final
diagnostic adaptation. All four computations complete all
$1600$ time steps.

\begin{figure}[!htbp]
    \centering
    \begin{subfigure}[t]{\textwidth}
        \centering
        \includegraphics[width=\linewidth]
        {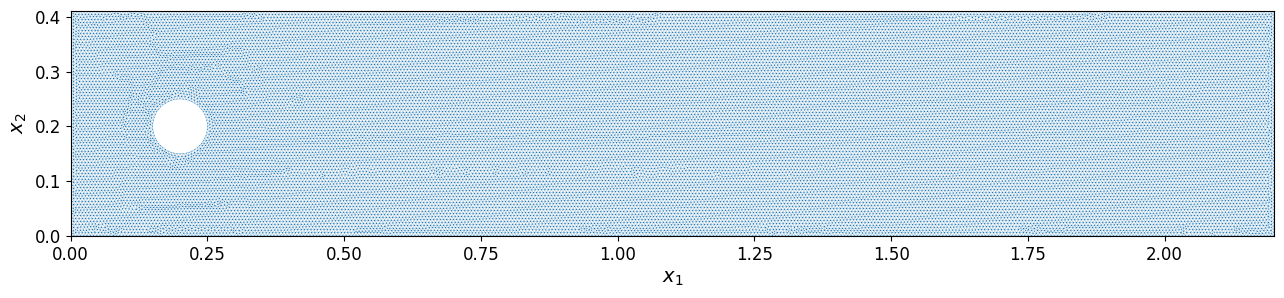}
        \caption{Original mesh}
        \label{fig:fig_seventh_a}
    \end{subfigure}

    \begin{subfigure}[t]{\textwidth}
        \centering
        \includegraphics[width=\linewidth]
        {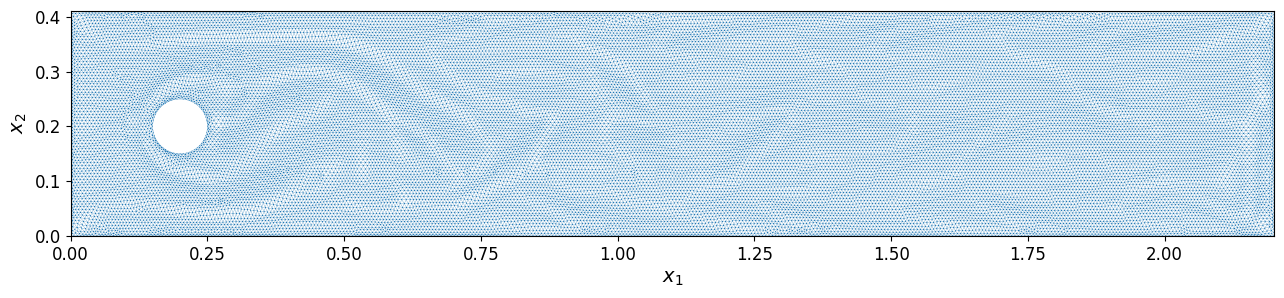}
        \caption{Final-Time}
        \label{fig:fig_seventh_b}
    \end{subfigure}

    \begin{subfigure}[t]{\textwidth}
        \centering
        \includegraphics[width=\linewidth]
        {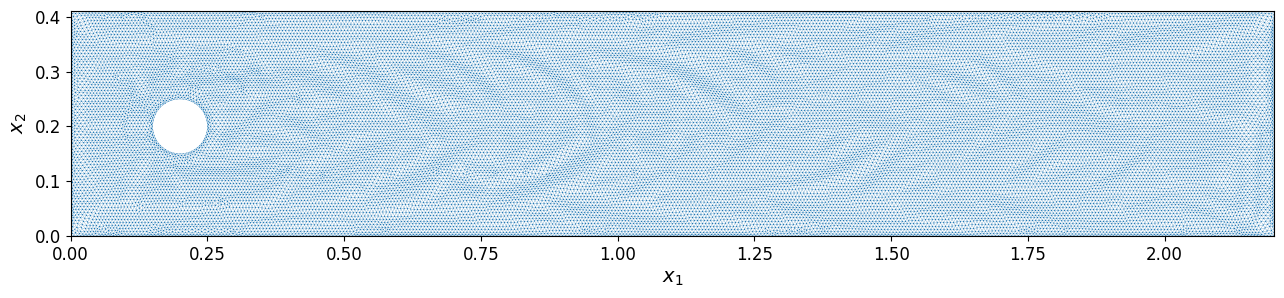}
        \caption{Time-Aggregated}
        \label{fig:fig_seventh_c}
    \end{subfigure}

    \caption{Comparison of the original and UM2N-moved
    meshes for the unsteady flow around a circular cylinder
    in~\textit{Test~4}:
    (a) original mesh,
    (b) final-time adaptation, and
    (c) time-aggregated adaptation.
    All meshes contain $29782$ vertices and
    $58636$ triangular elements.}
    \label{fig:fig_seventeen}
\end{figure}

\begin{figure}[!htbp]
    \centering
    \begin{subfigure}[t]{\textwidth}
        \centering
        \includegraphics[width=\linewidth]
        {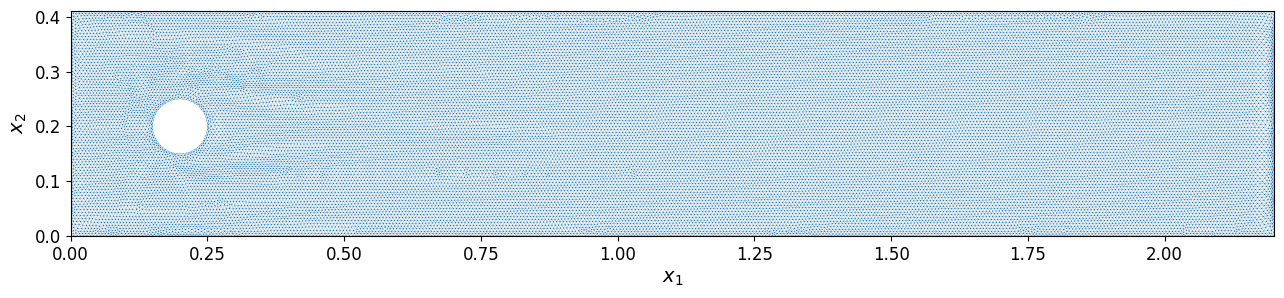}
        \caption{$t=2$}
    \end{subfigure}

    \begin{subfigure}[t]{\textwidth}
        \centering
        \includegraphics[width=\linewidth]
        {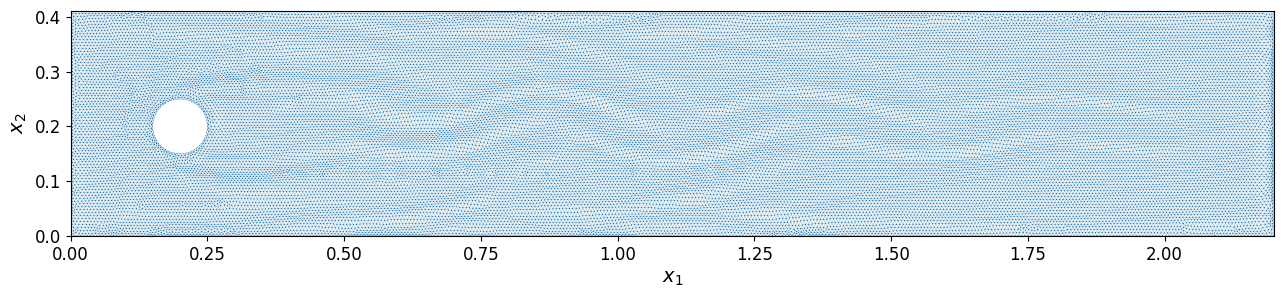}
        \caption{$t=5$}
    \end{subfigure}

    \begin{subfigure}[t]{\textwidth}
        \centering
        \includegraphics[width=\linewidth]
        {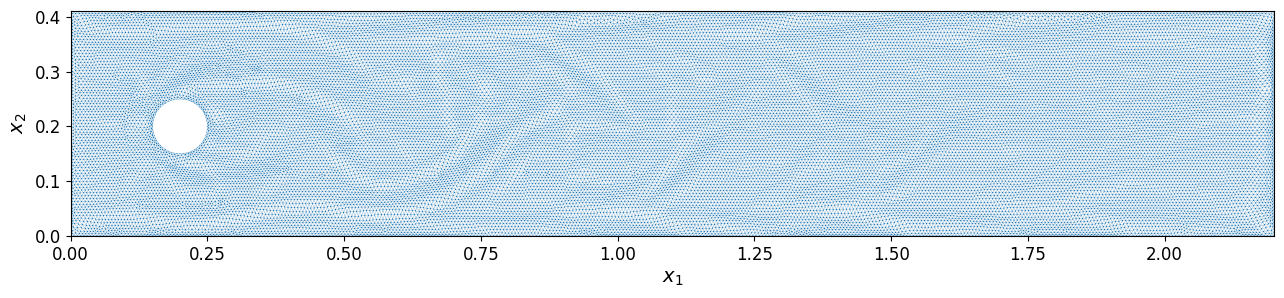}
        \caption{$t=8$}
    \end{subfigure}

    \caption{Meshes used in the UM2N-Online/SUPS computations
in~\textit{Test~4} at (a) $t=2$, (b) $t=5$, and
(c) $t=8$. All meshes contain $29782$ vertices and
$58636$ triangular elements.}
    \label{fig:cylinder_online_meshes}
\end{figure}

Figure~\ref{fig:fig_seventeen} compares the original
mesh with the meshes obtained using the final-time
and time-aggregated adaptation strategies.
All meshes contain $29782$ vertices and
$58636$ triangular elements, yielding
$89346$ physical degrees of freedom.
The original mesh connectivity and boundary
geometry are preserved throughout the mesh-movement
procedure (see also Table~\ref{tab:cylinder_mesh_quality}).
To illustrate the evolution of the mesh under periodic
online adaptation, Figure~\ref{fig:cylinder_online_meshes}
shows the meshes used in the SUPS computations at three
selected time instants.
As the flow evolves, the spatial distribution of mesh
vertices changes, particularly in the wake region
downstream of the cylinder.

\begin{figure}[!htbp]
    \centering
    \begin{subfigure}[t]{1.0\textwidth}
        \centering
        \includegraphics[width=\linewidth]
        {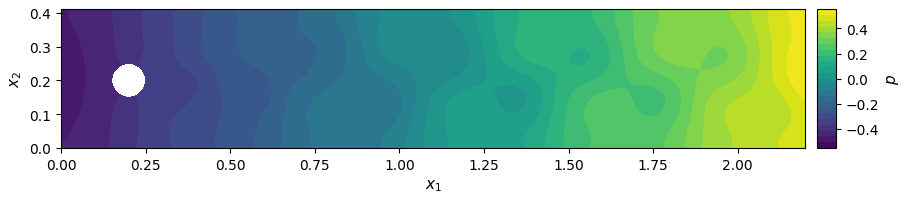}
        \caption{Pressure}
        \label{fig:fig_eighteen_a}
    \end{subfigure}
    \begin{subfigure}[t]{1.0\textwidth}
        \centering
        \includegraphics[width=\linewidth]
        {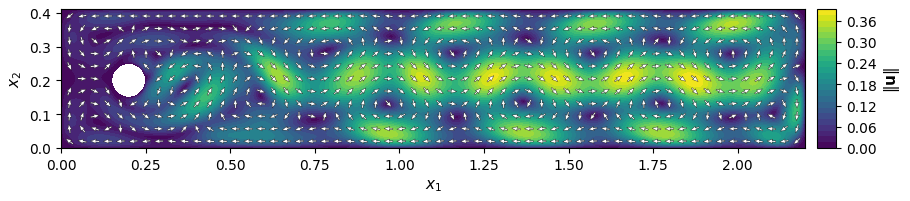}
        \caption{Velocity magnitude and flow direction}
        \label{fig:fig_eighteen_b}
    \end{subfigure}
    \caption{Final-time ($t=8$) flow fields obtained
    with UM2N/SUPS using the time-aggregated
    adaptation strategy in~\textit{Test~4}:
    (a) pressure and (b) velocity magnitude with
    normalized velocity vectors indicating the local
    flow direction.}
    \label{fig:fig_eighteen}
\end{figure}

\begin{figure}[!htbp]
    \centering
    \begin{subfigure}[t]{0.6\textwidth}
        \centering
        \includegraphics[width=\linewidth]
        {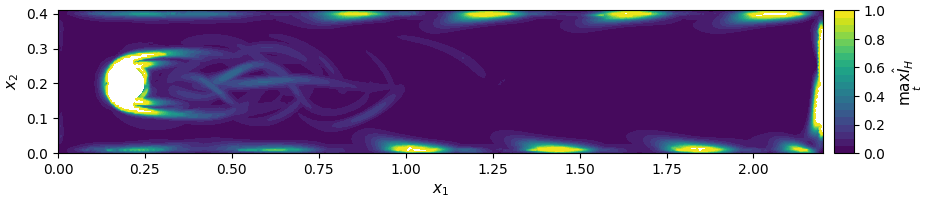}
        \caption{Temporal maximum of $\widehat{I}_H$}
        \label{fig:fig_nineteen_a}
    \end{subfigure}
    \hfill
    \begin{subfigure}[t]{0.6\textwidth}
        \centering
        \includegraphics[width=\linewidth]
        {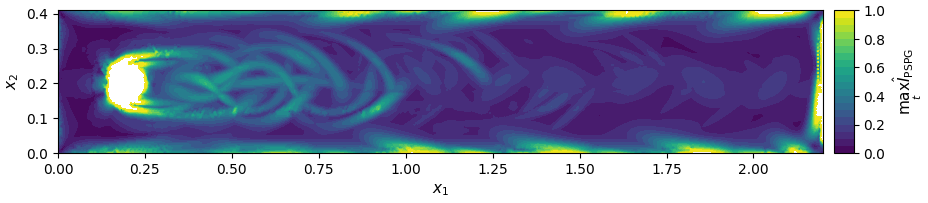}
        \caption{Temporal maximum of $\widehat{I}_{\mathrm{PSPG}}$}
        \label{fig:fig_nineteen_b}
    \end{subfigure}
    \hfill
    \begin{subfigure}[t]{0.6\textwidth}
        \centering
        \includegraphics[width=\linewidth]
        {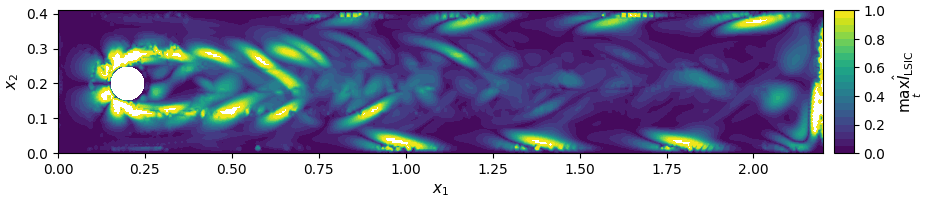}
        \caption{Temporal maximum of $\widehat{I}_{\mathrm{LSIC}}$}
        \label{fig:fig_nineteen_c}
    \end{subfigure}
    \hfill
    \begin{subfigure}[t]{0.6\textwidth}
        \centering
        \includegraphics[width=\linewidth]
        {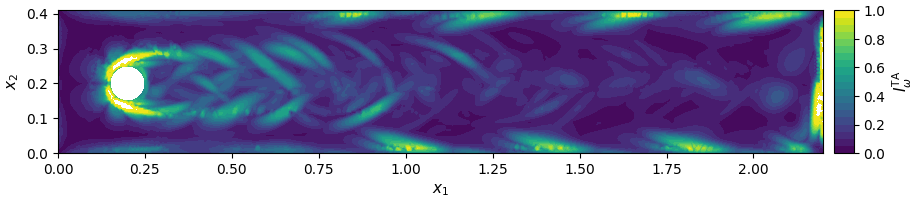}
        \caption{Time-aggregated hybrid indicator}
        \label{fig:fig_nineteen_d}
    \end{subfigure}
    \hfill
    \begin{subfigure}[t]{0.6\textwidth}
        \centering
        \includegraphics[width=\linewidth]
        {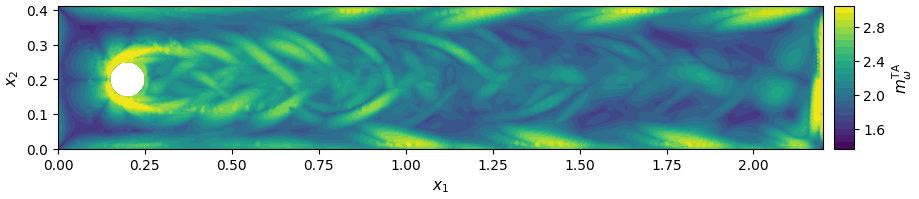}
        \caption{Time-aggregated monitor function}
        \label{fig:fig_nineteen_e}
    \end{subfigure}
    \caption{Time-aggregated quantities associated with
    the hybrid mesh-movement monitor in~\textit{Test~4}:
    temporal nodal maxima of the normalized
    (a) Hessian-, (b) PSPG-, and (c) LSIC-informed
    indicators,
    (d) time-aggregated hybrid indicator,
    $I_\omega^{\mathrm{TA}}$, and
    (e) time-aggregated monitor function,
    $m_\omega^{\mathrm{TA}}$.}
    \label{fig:fig_nineteen}
\end{figure}

Figure~\ref{fig:fig_eighteen} shows the pressure field
and velocity magnitude at the final time $t=8$ obtained
with the time-aggregated UM2N/SUPS computation.
The normalized velocity vectors indicate the local
flow direction. Although the prescribed inlet and
outlet velocities vanish at this instant, since
$U(t_\mathrm{f})=0$, non-negligible motion remains
within the computational domain as a consequence of
the preceding unsteady evolution of the flow.
The resulting fields illustrate the vortical structures
in the transient wake downstream of the cylinder.
Figure~\ref{fig:fig_nineteen} illustrates the
time-aggregated information contributing to the
mesh-movement monitor for the unsteady cylinder
problem.
Panels (a)--(c) show the temporal nodal maxima
of the independently normalized Hessian-,
PSPG-, and LSIC-informed indicators, respectively.
These fields serve as diagnostic views of the
spatial regions in which each contribution becomes
strongly active during the transient evolution.
The three indicators provide complementary
information associated with the recovered velocity
curvature, weighted momentum residual, and weighted
incompressibility residual, respectively.
The time-aggregated
hybrid indicator in Figure~\ref{fig:fig_nineteen}(d)
is not obtained by combining the three temporally
maximized fields shown in panels (a)--(c).
Instead, the normalized Hessian-, PSPG-, and
LSIC-informed contributions are combined at each
sampled time according to
Eq.~\eqref{eq:cylinder_hybrid_indicator}.
The nodal maximum of the resulting hybrid indicators
is subsequently taken over $t=1,2,\ldots,8$.
This procedure allows the monitor to retain
spatial regions that become important at different
stages of the transient evolution.
The power-law transformation of the aggregated
indicator produces the monitor shown in
Figure~\ref{fig:fig_nineteen}(e), which is supplied
once to the pretrained UM2N model.

\begin{figure}[!htbp]
    \centering
    \begin{subfigure}[t]{0.49\textwidth}
        \centering
        \includegraphics[width=\linewidth]
        {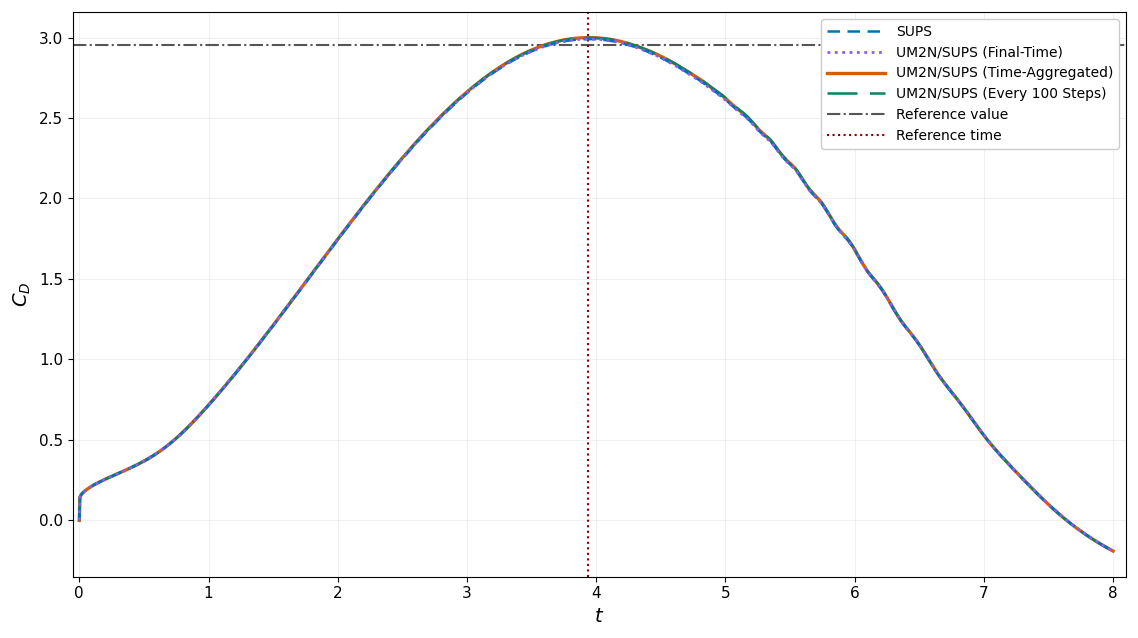}
        \caption{Volume evaluation of $C_D$}
        \label{fig:fig_twenty_a}
    \end{subfigure}
    \hfill
    \begin{subfigure}[t]{0.49\textwidth}
        \centering
        \includegraphics[width=\linewidth]
        {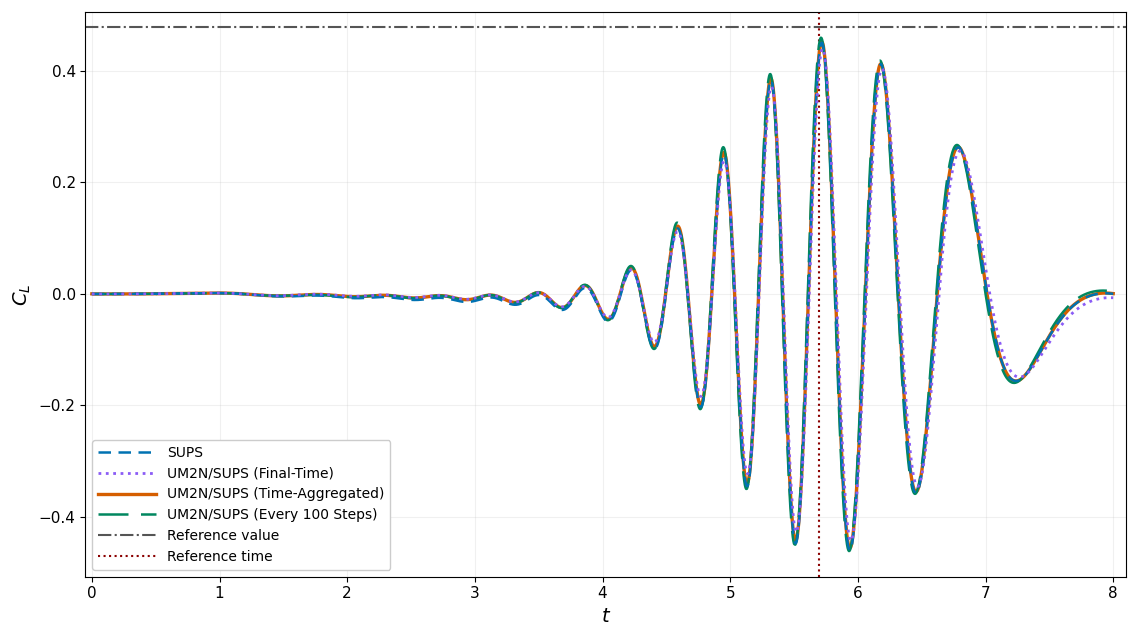}
        \caption{Volume evaluation of $C_L$}
        \label{fig:fig_twenty_b}
    \end{subfigure}

    \begin{subfigure}[t]{0.49\textwidth}
        \centering
        \includegraphics[width=\linewidth]
        {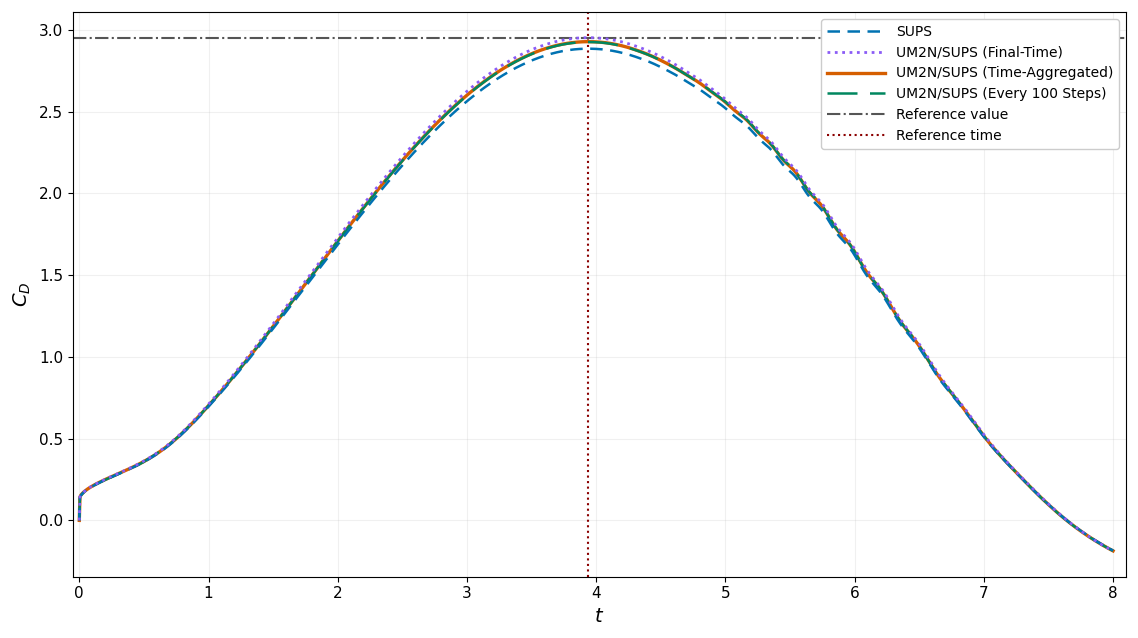}
        \caption{Surface evaluation of $C_D$}
        \label{fig:fig_twenty_c}
    \end{subfigure}
    \hfill
    \begin{subfigure}[t]{0.49\textwidth}
        \centering
        \includegraphics[width=\linewidth]
        {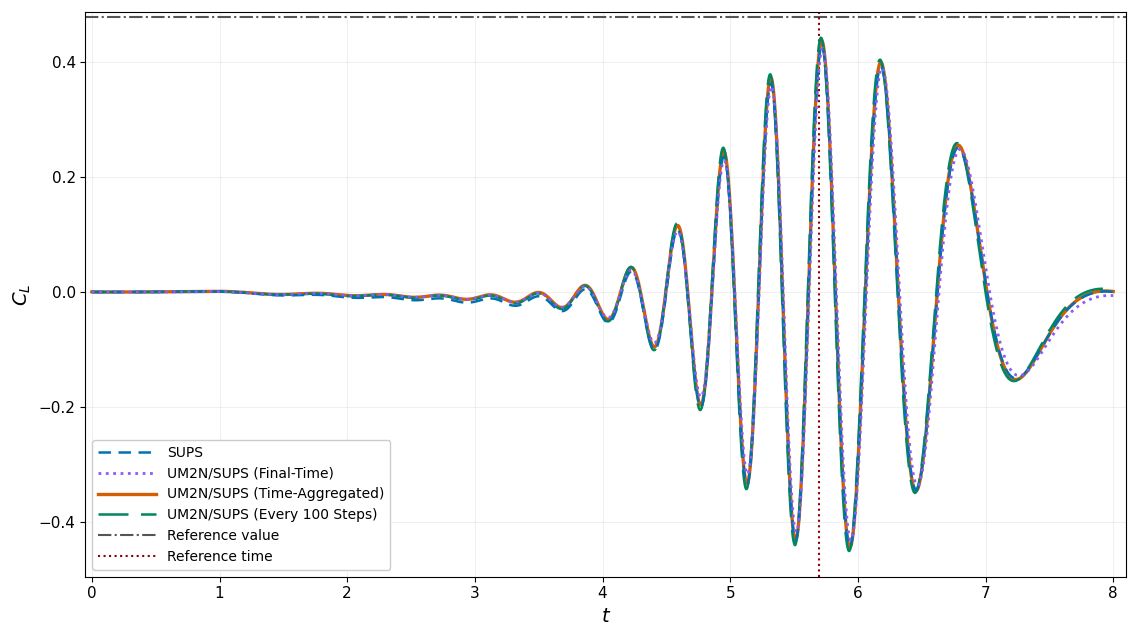}
        \caption{Surface evaluation of $C_L$}
        \label{fig:fig_twenty_d}
    \end{subfigure}

    \begin{subfigure}[t]{0.49\textwidth}
        \centering
        \includegraphics[width=\linewidth]
        {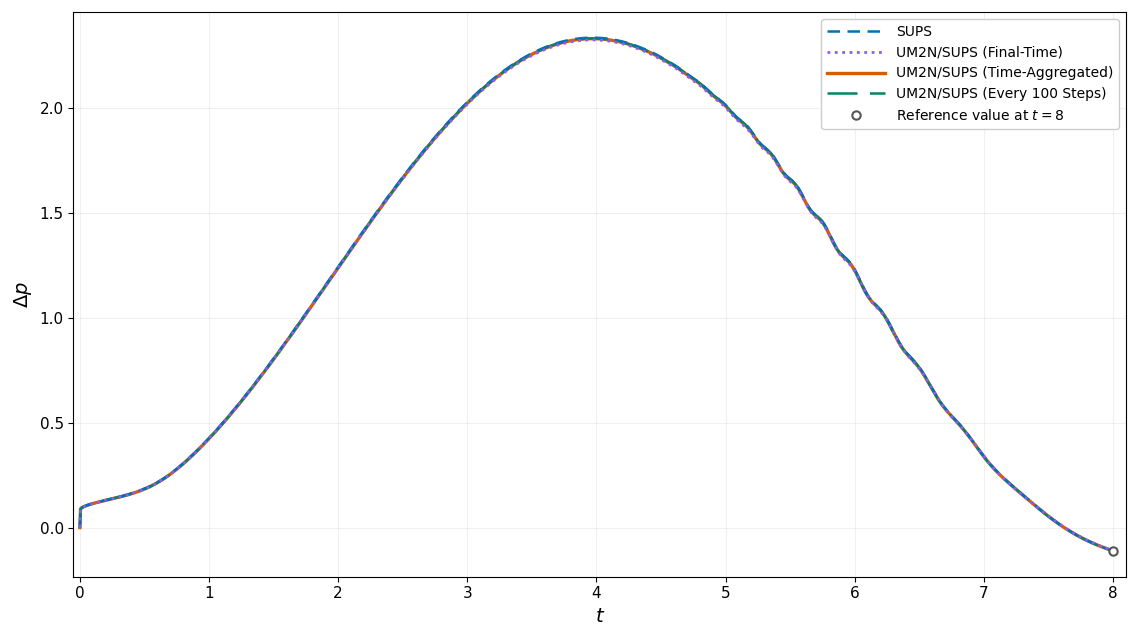}
        \caption{Pressure difference, $\Delta p$}
        \label{fig:fig_twenty_e}
    \end{subfigure}
    \hfill
    \begin{subfigure}[t]{0.49\textwidth}
        \centering
        \includegraphics[width=\linewidth]
        {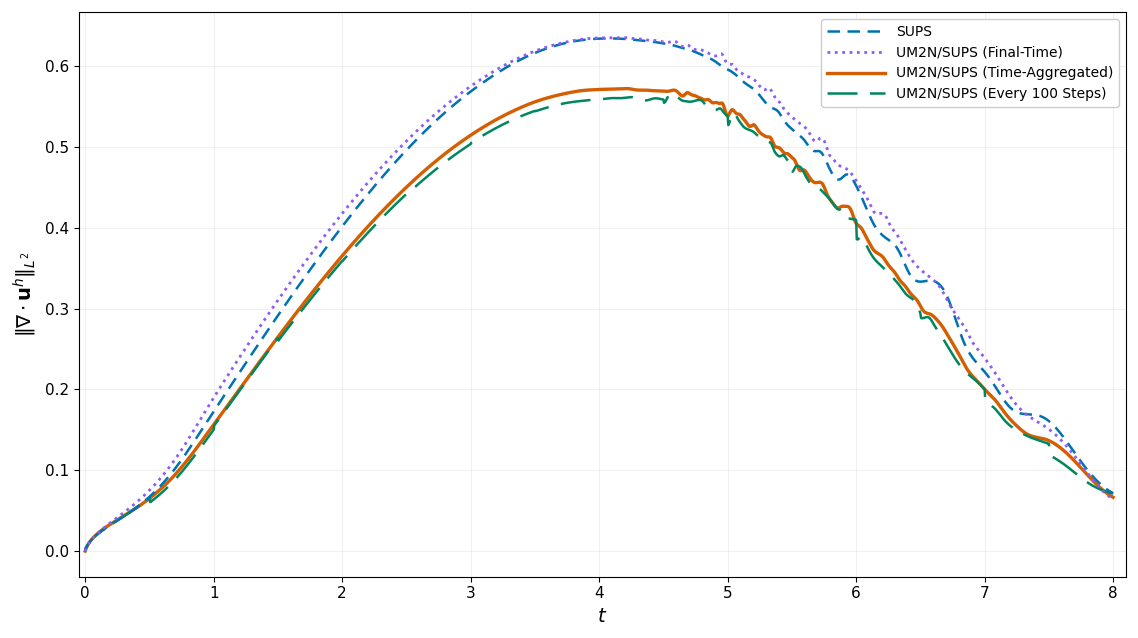}
        \caption{Discrete continuity residual norm}
        \label{fig:fig_twenty_f}
    \end{subfigure}

    \caption{Time histories of the quantities of
    interest for the unsteady cylinder benchmark
    in~\textit{Test~4}, comparing the original-mesh
    SUPS computation with the final-time,
    time-aggregated, and online UM2N/SUPS
    adaptation strategies:
    (a,b) drag and lift coefficients evaluated
    using the John--Rang~\cite{John2010} unsteady
    volume functionals;
    (c,d) drag and lift coefficients evaluated
    from the direct cylinder-surface traction;
    (e) pressure difference; and
    (f) discrete continuity residual norm. The reference values and times are taken from John~\cite{John2004}.}
    \label{fig:fig_twenty}
\end{figure}

Figure~\ref{fig:fig_twenty} compares the time
histories of the quantities of interest obtained
with the original-mesh SUPS computation and the
three UM2N/SUPS adaptation strategies.
The drag and lift coefficients are evaluated
using both the John--Rang~\cite{John2010} unsteady
volume functionals and the direct cylinder-surface
traction.
The pressure difference and the discrete continuity residual
norm are additionally monitored throughout the
transient evolution.

To assess the discrete satisfaction of the
incompressibility constraint over the entire time
interval, we define the temporal RMS continuity
residual norm as
\begin{equation}
    D_{\mathrm{RMS}}
    =
    \left[
        \frac{1}{t_\mathrm{f}}
        \int_0^{t_\mathrm{f}}
        \left\|
            \nabla\cdot\mathbf{u}^h(t)
        \right\|_{L^2(\Omega)}^2
        \,\mathrm{d}t
    \right]^{1/2}.
    \label{eq:cylinder_divergence_rms}
\end{equation}
The temporal integral is approximated using the composite
trapezoidal rule over the time levels $t_n$, including
$t_0=0$ and $t_{1600}=8$. The peak force coefficients and
maximum continuity residual norm are evaluated over the same
discrete time levels.

\begin{figure}[!htbp]
    \centering
    \begin{subfigure}[t]{0.49\textwidth}
        \centering
        \includegraphics[width=\linewidth]
        {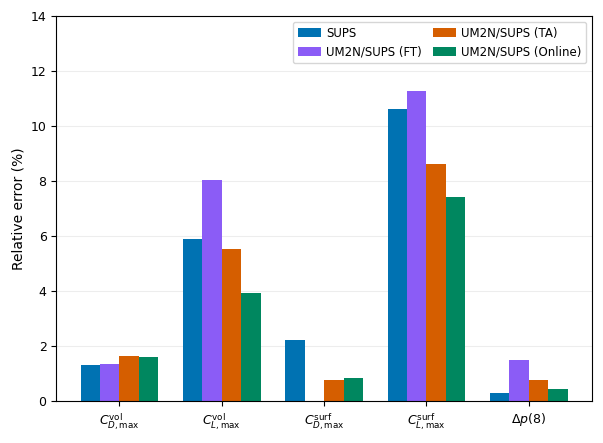}
        \caption{Relative errors}
        \label{fig:cylinder_error_comparison_a}
    \end{subfigure}
    \hfill
    \begin{subfigure}[t]{0.49\textwidth}
        \centering
        \includegraphics[width=\linewidth]
        {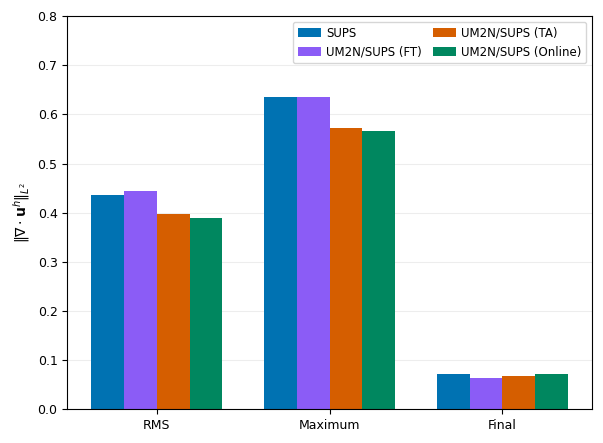}
        \caption{Discrete continuity residual norms}
        \label{fig:cylinder_error_comparison_b}
    \end{subfigure}
    \caption{Quantitative comparison of the original-mesh
    SUPS computation and the three UM2N/SUPS
    adaptation strategies in~\textit{Test~4}:
    (a) relative errors in the maximum drag and lift
    coefficients and the final-time pressure difference;
    (b) temporal root-mean-square, maximum, and
    final-time values of the discrete continuity residual norm.}
    \label{fig:cylinder_error_comparison}
\end{figure}

\begin{table}[!htbp]
    \centering
    \caption{Quantities of interest for the unsteady
    flow around a circular cylinder in~\textit{Test~4}.
    Drag and lift coefficients are evaluated using
    both the John--Rang~\cite{John2010} unsteady volume
    functionals and direct cylinder-surface traction.
    Relative errors with respect to the reference
    values reported by John~\cite{John2004} are given
    in parentheses as percentages.}
    \label{tab:cylinder_qoi}

    \begingroup
    \small
    \setlength{\tabcolsep}{0.8em}
    \renewcommand{\arraystretch}{1.4}
    \begin{adjustbox}{max width=\textwidth}
    \begin{tabular}{lccccc}
        \hline
        Quantity
        & Ref.~\cite{John2004}
        & SUPS
        & FT
        & TA
        & Online \\
        \hline

        $C_{D,\max}^{\mathrm{vol}}$
        & 2.950922
        & 2.990541
        & 2.990817
        & 2.999339
        & 2.998738 \\

        &
        & (1.3426\%)
        & (1.3520\%)
        & (1.6407\%)
        & (1.6204\%) \\

        $t(C_{D,\max}^{\mathrm{vol}})$
        & 3.93625
        & 3.940
        & 3.940
        & 3.940
        & 3.940 \\

        \hline

        $C_{L,\max}^{\mathrm{vol}}$
        & 0.477950
        & 0.449766
        & 0.439412
        & 0.451472
        & 0.459137 \\

        &
        & (5.8968\%)
        & (8.0633\%)
        & (5.5399\%)
        & (3.9362\%) \\

        $t(C_{L,\max}^{\mathrm{vol}})$
        & 5.693125
        & 5.715
        & 5.725
        & 5.715
        & 5.710 \\

        \hline

        $C_{D,\max}^{\mathrm{surf}}$
        & 2.950922
        & 2.884574
        & 2.951957
        & 2.927603
        & 2.925358 \\

        &
        & (2.2484\%)
        & (0.0351\%)
        & (0.7902\%)
        & (0.8663\%) \\

        $t(C_{D,\max}^{\mathrm{surf}})$
        & 3.93625
        & 3.940
        & 3.940
        & 3.940
        & 3.940 \\

        \hline

        $C_{L,\max}^{\mathrm{surf}}$
        & 0.477950
        & 0.427176
        & 0.424033
        & 0.436796
        & 0.442419 \\

        &
        & (10.6233\%)
        & (11.2809\%)
        & (8.6106\%)
        & (7.4341\%) \\

        $t(C_{L,\max}^{\mathrm{surf}})$
        & 5.693125
        & 5.715
        & 5.725
        & 5.715
        & 5.710 \\

        \hline

        $\Delta p(t_\mathrm{f})$
        & $-0.111600$
        & $-0.111256$
        & $-0.109937$
        & $-0.110736$
        & $-0.111115$ \\

        &
        & (0.3081\%)
        & (1.4898\%)
        & (0.7739\%)
        & (0.4349\%) \\

        \hline

        $D_{\mathrm{RMS}}$
        & --
        & 0.436257
        & 0.444119
        & 0.396267
        & 0.388831 \\

        $\displaystyle\max_n\|\nabla\cdot\mathbf{u}^{h,n}\|_{L^2}$
        & --
        & 0.634572
        & 0.635496
        & 0.572447
        & 0.566476 \\

        $\|\nabla\cdot\mathbf{u}^h(t_\mathrm{f})\|_{L^2}$
        & --
        & 0.071557
        & 0.064293
        & 0.066532
        & 0.071283 \\

        \hline
    \end{tabular}
    \end{adjustbox}
    \endgroup
\end{table}
The quantitative results summarized in
Table~\ref{tab:cylinder_qoi} and
Figure~\ref{fig:cylinder_error_comparison}
demonstrate that the effectiveness of neural mesh redistribution
is both quantity- and strategy-dependent.
For the John--Rang~\cite{John2010} volume functionals,
the original-mesh SUPS computation yields the smallest relative
error in the maximum drag coefficient ($1.3426\%$).
The corresponding errors for FT, TA, and online adaptation
are $1.3520\%$, $1.6407\%$, and $1.6204\%$, respectively.
In contrast, TA and online adaptation reduce the relative error
in the maximum volume-based lift coefficient from $5.8968\%$
to $5.5399\%$ and $3.9362\%$, respectively, whereas FT
adaptation increases it to $8.0633\%$.
For the surface-traction evaluations, all three adaptation
strategies reduce the relative error in the maximum drag
coefficient. The most substantial improvement is obtained with
FT adaptation, for which the error decreases from $2.2484\%$
to $0.0351\%$. For the maximum surface-based lift coefficient,
the online strategy yields the smallest relative error of
$7.4341\%$, followed by TA with $8.6106\%$, compared with
$10.6233\%$ on the original mesh. The FT strategy increases
this error to $11.2809\%$.

The predicted peak times remain close to the reference values
for all four computations (see Figure~\ref{fig:fig_twenty}). For both force-evaluation approaches,
the maximum drag coefficient occurs at $t=3.94$, while the
maximum lift coefficient occurs between $t=5.710$ and $t=5.725$.
All three adaptation strategies yield larger relative errors
in the final-time pressure difference than the original-mesh
computation ($0.3081\%$), although these errors remain below
$1.5\%$. Among the adapted computations, the online strategy
produces the smallest error in this quantity ($0.4349\%$).

Regarding incompressibility, the TA and online strategies
reduce all three reported continuity residual measures relative to the
original-mesh computation. Online adaptation reduces the temporal RMS continuity
residual norm by approximately 10.87\% and the
maximum norm by 10.73\%. For TA, these reductions
are 9.17\% and 9.79\%, respectively. In contrast, FT adaptation
slightly increases these two measures, yet yielding the
largest reduction in the final-time continuity residual norm
($10.15\%$). This distinction is consistent with the
construction of the FT monitor using only the final-time
solution rather than the evolving flow field.

No single adaptation strategy consistently outperforms
the others across all the considered diagnostics. The FT strategy
is particularly effective for the maximum surface-based drag
coefficient, whereas the online strategy provides the greatest
improvements in the maximum lift coefficients and the temporal
RMS continuity residual norm. The TA strategy offers improvements in
selected force quantities and continuity residual measures through a
single mesh redistribution.

\begin{table}[!htbp]
    \centering
    \caption{Element-quality measures for the original
    and UM2N-adapted meshes in~\textit{Test~4}.
    Here, $q_{01}$ denotes the first percentile
    of the element-quality distribution.
    The online mesh used in the final time step
    is generated at $t=7.5$.}
    \label{tab:cylinder_mesh_quality}

    \begingroup
    \small
    \setlength{\tabcolsep}{0.8em}
    \renewcommand{\arraystretch}{1.4}
    \begin{adjustbox}{max width=\textwidth}
    \begin{tabular}{lcccc}
        \hline
        Mesh strategy
        & $q_{\min}$
        & $q_{\mathrm{mean}}$
        & $q_{01}$
        & $N_{\mathrm{inv}}$ \\
        \hline

        Original mesh
        & 0.7600 & 0.9967 & 0.9351 & 0 \\

        Final-Time
        & 0.4646 & 0.9851 & 0.8458 & 0 \\

        Time-Aggregated
        & 0.6326 & 0.9845 & 0.8316 & 0 \\

        Online (final solved mesh)
        & 0.5709 & 0.9843 & 0.8366 & 0 \\

        Online (diagnostic mesh at $t=8$)
        & 0.4669 & 0.9859 & 0.8703 & 0 \\

        \hline
    \end{tabular}
    \end{adjustbox}
    \endgroup
\end{table}
Table~\ref{tab:cylinder_mesh_quality} displays the
element-quality measures for the original and
UM2N-adapted meshes.
Although the redistribution of the existing vertices
reduces the minimum element quality relative to
the original mesh, all reported meshes retain
mean element-quality values above $0.98$ and
contain no inverted elements.
Among the three meshes used in the adaptive
computations at the final time, the time-aggregated
mesh yields the highest minimum element quality,
with $q_{\min}=0.6326$, compared with $0.4646$
and $0.5709$ for the final-time and online
strategies, respectively.
Across the $15$ online adaptation operations
whose resulting meshes are used in subsequent
time steps, the lowest recorded minimum element
quality is $0.4355$, occurring at $t=0.5$.
The final diagnostic adaptation at $t=8$ yields
$q_{\min}=0.4669$. All $16$ online mesh predictions
are geometrically valid after restoring the boundary
coordinates, without displacement relaxation.

Additional numerical experiments examine the transferability
of the common monitor parameters by comparing
$(\omega,\alpha,\tilde{p})=(0.25,2,0.30)$ with
$(0.75,2,0.30)$ and $(0.35,2,0.35)$ for FT and TA adaptation.
All six computations complete the prescribed time integration
on valid meshes. For the common configuration, the minimum
element qualities of the FT and TA meshes are $0.4646$ and
$0.6326$, respectively, compared with $0.4365$ and $0.6038$
for $(0.75,2,0.30)$, and $0.4378$ and $0.6190$ for
$(0.35,2,0.35)$. Although the common configuration yields the
highest minimum element quality among these three parameter
sets for both strategies, it does not minimize every error
measure. For example, the TA temporal RMS continuity residual norms
are $0.3963$, $0.3855$, and $0.3889$, respectively.
These comparisons support the use of a common parameter
configuration without establishing a problem-specific optimum.

\subsection{Computational cost analysis}
\label{sec:computational_cost}
In addition to solution accuracy and mesh quality, we investigate
the computational cost of the proposed framework and compare it
with classical Monge--Amp\`ere mesh adaptation. We distinguish
between the cost of mesh adaptation and the overall cost of
obtaining the finite element solution. Unless otherwise stated,
the hybrid monitor parameters are set as
$(\omega,\alpha,\tilde{p})=(0.25,2,0.30)$.

\subsubsection{Classical Monge--Amp\`ere mesh adaptation}
\label{sec:ma_comparison}
The classical mesh-movement approach introduced in
Section~\ref{sec:um2n} is investigated using the Monge--Amp\`ere relaxation solver available in Animate~\cite{animate}. The solver iteratively updates the mesh potential through pseudo-time integration. Two monitor-update strategies are considered:
\begin{itemize}
    \item MA-Frozen: The monitor is constructed from
    the original-mesh solution and interpolated onto the evolving
    mesh without recomputing the governing problem.
    \item MA-Iterative: The governing problem is
    recomputed on the evolving mesh, and the monitor is updated
    accordingly during the relaxation procedure.
\end{itemize}
In both strategies, the governing problem is recomputed on
the final adapted mesh. The relative residual tolerance of
the relaxation solver is set to $10^{-3}$.
The mesh connectivity, finite element spaces, and physical
discretization are preserved. For the square-domain benchmarks,
two boundary treatments are investigated for MA-Frozen:
restoring the original boundary-vertex positions and allowing
the vertices to slide along the boundary. Unlike the latter,
UM2N preserves the original boundary-vertex positions.
Convergence of the mesh-movement procedure, mesh validity,
and convergence of the physical PDE solver are assessed
separately. The Monge--Amp\`ere comparison is restricted to
\textit{Tests~1--3}, as no converged Monge--Amp\`ere
solution is available for \textit{Test~4}.

For \textit{Test~1}, restoring the original boundary-vertex
positions leads to inverted elements in all nine MA-Frozen
configurations, despite the convergence of the relaxation procedure.
The number of inverted elements ranges from $296$ to $426$.
In contrast, both MA-Frozen and MA-Iterative yield valid meshes
and successful finite element computations in all configurations
with sliding boundary vertices.
Table~\ref{tab:ma_transport_comparison} compares UM2N
and classical MA mesh adaptation using the hybrid indicator
for \textit{Tests~1--3}. For \textit{Test~1}, both MA
strategies yield higher minimum element qualities than UM2N.
For GFEM, they yield lower global RMSE values but larger
profile and layer RMSE values. For SUPG and SUPG-YZ$\beta$,
the global RMSE values are comparable, while UM2N yields
the smallest layer RMSE values.
\begin{table}[!htbp]
    \centering
    \caption{Comparison of UM2N and classical Monge--Amp\`ere (MA)
    mesh adaptation using the hybrid indicator.
    The UM2N results for \textit{Test~1} are obtained using the
    CPU implementation. The MA results correspond to sliding
    boundary vertices. For \textit{Test~2}, all RMSE values
    except $E_{\mathrm{ST}}$ are evaluated at the final time.}
    \label{tab:ma_transport_comparison}
    \begingroup
    \footnotesize
    \setlength{\tabcolsep}{0.8em}
    \renewcommand{\arraystretch}{1.4}
    \textbf{(a) Transport benchmarks (\textit{Tests~1 and 2})}
    \par\vspace{1.5mm}

    \begin{adjustbox}{max width=\textwidth}
    \begin{tabular}{lllrrrrr}
        \toprule
        Test & Formulation & Adaptation
        & Global RMSE & Profile RMSE & Layer RMSE
        & $E_{\mathrm{ST}}$ & $q_{\min}$ \\
        \midrule
        \textit{Test 1} & GFEM & UM2N
        & $2.5612\times10^{-2}$
        & $2.1743\times10^{-2}$
        & $5.3023\times10^{-3}$
        & -- & 0.3852 \\

        & & MA-Frozen
        & $2.3769\times10^{-2}$
        & $3.9271\times10^{-2}$
        & $6.1014\times10^{-3}$
        & -- & 0.4959 \\

        & & MA-Iterative
        & $2.3691\times10^{-2}$
        & $2.7560\times10^{-2}$
        & $7.8777\times10^{-3}$
        & -- & 0.4950 \\

        \addlinespace

        & SUPG & UM2N
        & $1.0495\times10^{-2}$
        & $5.7642\times10^{-3}$
        & $6.5812\times10^{-3}$
        & -- & 0.3337 \\

        & & MA-Frozen
        & $1.1021\times10^{-2}$
        & $5.5065\times10^{-3}$
        & $1.0957\times10^{-2}$
        & -- & 0.4448 \\

        & & MA-Iterative
        & $1.0292\times10^{-2}$
        & $5.0568\times10^{-3}$
        & $6.9400\times10^{-3}$
        & -- & 0.4889 \\

        \addlinespace

        & SUPG-YZ$\beta$ & UM2N
        & $3.7143\times10^{-2}$
        & $3.0067\times10^{-2}$
        & $1.5492\times10^{-2}$
        & -- & 0.3571 \\

        & & MA-Frozen
        & $3.7256\times10^{-2}$
        & $2.9492\times10^{-2}$
        & $1.6014\times10^{-2}$
        & -- & 0.4742 \\

        & & MA-Iterative
        & $3.7295\times10^{-2}$
        & $3.0065\times10^{-2}$
        & $1.7894\times10^{-2}$
        & -- & 0.4898 \\

        \midrule

        \textit{Test 2} & GFEM & UM2N-FT
        & $8.3211\times10^{-3}$
        & $7.0741\times10^{-3}$
        & $1.5763\times10^{-2}$
        & $1.5288\times10^{-2}$ & 0.4973 \\

        & & MA-Frozen (FT)
        & $6.6902\times10^{-3}$
        & $1.0461\times10^{-2}$
        & $2.3369\times10^{-2}$
        & $1.3277\times10^{-2}$ & 0.4754 \\

        \addlinespace

        & SUPG & UM2N-FT
        & $4.2879\times10^{-3}$
        & $5.1789\times10^{-3}$
        & $1.1582\times10^{-2}$
        & $1.1490\times10^{-2}$ & 0.3682 \\

        & & MA-Frozen (FT)
        & $4.3119\times10^{-3}$
        & $5.4052\times10^{-3}$
        & $1.2088\times10^{-2}$
        & $1.1197\times10^{-2}$ & 0.4809 \\

        \addlinespace

        & SUPG-YZ$\beta$ & UM2N-FT
        & $9.5264\times10^{-3}$
        & $1.3781\times10^{-2}$
        & $3.0820\times10^{-2}$
        & $1.4005\times10^{-2}$ & 0.3400 \\

        & & MA-Frozen (FT)
        & -- & -- & -- & -- & 0.5245 \\
        \bottomrule
    \end{tabular}
    \end{adjustbox}

    \par\vspace{4mm}

    \textbf{(b) Stationary incompressible flow (\textit{Test~3})}
    \par\vspace{1.5mm}
    \setlength{\tabcolsep}{0.8em}
    \renewcommand{\arraystretch}{1.4}
    \begin{adjustbox}{max width=\textwidth}
    \begin{tabular}{llrrrrr}
        \toprule
        Formulation & Adaptation
        & Velocity $L^2$ error
        & Pressure $L^2$ error
        & Continuity residual norm
        & $q_{\min}$
        & Composite objective \\
        \midrule

        SUPS & UM2N
        & $4.0197\times10^{-2}$
        & $6.1746\times10^{-3}$
        & 0.8254 & 0.3771 & 0.7799 \\

        & MA-Frozen
        & $3.9831\times10^{-2}$
        & $6.0628\times10^{-3}$
        & 0.9266 & 0.5091 & 0.8004 \\

        & MA-Iterative
        & $3.9990\times10^{-2}$
        & $6.0171\times10^{-3}$
        & 0.9316 & 0.5079 & 0.8004 \\

        \bottomrule
    \end{tabular}
    \end{adjustbox}

    \endgroup
\end{table}

For \textit{Test~2}, only the FT strategy with sliding
boundary vertices yields valid meshes among the twelve
MA-Frozen configurations. Restoring the original boundary
vertices results in $224$, $187$, and $173$ inverted elements
for GFEM, SUPG, and SUPG-YZ$\beta$, respectively.
The TA16 relaxation procedure fails to converge with either
boundary treatment, even after reducing the pseudo-time step
from $0.1$ to $0.05$ for the sliding-boundary configurations.
On the valid FT meshes, the GFEM and SUPG computations
complete all $400$ time steps, whereas the SUPG-YZ$\beta$
computation fails at $t=1.885$ due to nonconvergence. For GFEM, MA-Frozen yields lower global
and space-time RMSE values but larger profile and layer RMSE
values than UM2N-FT. For SUPG, the global RMSE values are
comparable, while MA-Frozen yields a slightly lower
space-time RMSE and higher minimum element quality.
The MA-Frozen adaptation times are $12.923$, $13.140$,
and $11.780$~s for GFEM, SUPG, and SUPG-YZ$\beta$,
respectively. The MA-Iterative/GFEM computation is terminated
after approximately $2853$~s and $42$ additional PDE solves
($16800$ physical time steps) due to its computational cost,
before reaching the prescribed relaxation tolerance.

For \textit{Test~3}, restoring the original boundary-vertex
positions results in $350$, $382$, and $418$ inverted elements
for the stabilization-only, hybrid ($\omega=0.75$), and
Hessian-only MA-Frozen configurations, respectively.
For the sliding-boundary configurations, a small
correction to the normal velocity is applied to
ensure zero net boundary flux, thereby satisfying
the global compatibility condition for incompressible
flow, while preserving the tangential velocity
and corner values. This correction is not required for UM2N.
As shown in Table~\ref{tab:ma_transport_comparison}(b),
both MA strategies yield slightly lower velocity and
pressure $L^2$ errors and higher minimum element qualities
than UM2N. In contrast, UM2N yields a smaller continuity
residual norm and a lower composite objective.
The latter comparison depends on the equal weighting
of the three measures in
Eq.~\eqref{eq:araya_composite_objective}.

\subsubsection{Computational efficiency of mesh adaptation}
\label{sec:mesh_adaptation_efficiency}
Three UM2N implementations are considered in the computational
environment described in Section~\ref{sec:implementation}:
\begin{itemize}
    \item CPU-Original: the original CPU implementation;
    \item CPU-Optimized-Reuse: memory-efficient CPU
    inference with mesh-topology reuse;
    \item GPU-Optimized-Reuse: memory-efficient GPU
    inference with mesh-topology reuse.
\end{itemize}
The optimized implementations avoid the explicit construction
of attention weights that are not required for coordinate
prediction. Mesh-topology reuse eliminates the need for
repeated independent mesh construction. The pretrained network
and its parameters remain unchanged, and all finite element
computations are performed on the CPU.
Each timing configuration consists of one warm-up run (involving time used by the compiler and assembly)  followed
by five measured runs. A total of $90$, $90$, $30$, and $75$
measurements are performed for \textit{Tests~1--4},
respectively. The median values are reported to reduce the
influence of timing fluctuations.
For the stationary problems, the timing experiments include
both the original- and adapted-mesh finite element computations.
For the transient problems, only the mesh-adaptation operations
are timed using previously computed solution states or monitors.
In \textit{Test~4}, archived monitors are used, and monitor
reconstruction and inter-mesh solution transfer are excluded.
Model loading and post-processing are excluded from all
measurements, while GPU data transfers are timed separately
from inference.
As shown in Table~\ref{tab:controlled_inference},
memory-efficient inference reduces the computational cost
even on the CPU. The optimized GPU implementation further
reduces the inference time by factors of approximately
$24$--$34$ relative to CPU-Original.
\begin{table}[!htbp]
    \centering
    \caption{Comparison of UM2N inference times (in seconds)
for the four benchmarks.}
    \label{tab:controlled_inference}
    \begingroup
    \small
    \setlength{\tabcolsep}{0.8em}
    \renewcommand{\arraystretch}{1.2}
    \begin{adjustbox}{max width=\textwidth}
    \begin{tabular}{lrrrr}
        \toprule
        Test & CPU-Original & CPU-Optimized-Reuse & GPU-Optimized-Reuse
        & Inference speedup \\
        \midrule
        \textit{Test 1} & 9.8105--9.9206 & 6.7691--6.8032 & 0.2936--0.2945 & 33.40--33.68 \\
        \textit{Test 2} & 1.1152--1.1858 & 0.9704--1.0103 & 0.0466--0.0474 & 23.78--25.04 \\
        \textit{Test 3} & 7.4117 & 5.4580 & 0.2418 & 30.65 \\
        \textit{Test 4} & 7.6336--7.7264 & 5.5436--5.6582 & 0.2401--0.2501 & 30.83--32.18 \\
        \bottomrule
    \end{tabular}
    \end{adjustbox}
    \endgroup
\end{table}

Table~\ref{tab:controlled_adaptation_all} reports mesh-adaptation costs. For \textit{Test~2},
the FT adaptation time decreases from $1.354$--$1.434$~s
to $0.098$--$0.099$~s, while the TA16 adaptation time
decreases from $2.060$--$2.078$~s to $0.799$--$0.800$~s.
The smaller speedup for TA16 reflects the cost of monitor
construction from multiple solution states.
For \textit{Test~4}, mesh-topology reuse reduces the
mesh-creation time from $0.780$--$0.810$~s to
$0.0016$--$0.0018$~s. The adaptation time decreases
from $8.474$--$8.590$~s to $0.304$--$0.316$~s,
corresponding to speedups of $27.20$--$28.27$.
These speedups concern mesh adaptation rather than
the complete transient computations.
\begin{table}[!htbp]
    \centering
    \caption{Mesh-adaptation costs (in seconds) for the three
UM2N implementations. 
Monitor construction is included in \textit{Tests~1--3}.
For \textit{Test~4}, archived monitors are used, and solution
transfer is excluded.}
    \label{tab:controlled_adaptation_all}
    \begingroup
    \small
        \setlength{\tabcolsep}{0.8em}
    \renewcommand{\arraystretch}{1.2}
    \begin{adjustbox}{max width=\textwidth}
    \begin{tabular}{llrrr}
        \toprule
        Test & Strategy & CPU-Original & CPU-Optimized-Reuse & GPU-Optimized-Reuse \\
        \midrule
        \textit{Test 1} & Hybrid & 9.893--10.005 & 6.853--6.886 & 0.393--0.394 \\
        \textit{Test 2} & FT & 1.354--1.434 & 1.022--1.070 & 0.098--0.099 \\
               & TA16 & 2.060--2.078 & 1.725--1.735 & 0.799--0.800 \\
        \textit{Test 3} & Hybrid & 8.252 & 5.635 & 0.434 \\
        \textit{Test 4} & FT, TA, online states & 8.474--8.590 & 5.606--5.719 & 0.304--0.316 \\
        \bottomrule
    \end{tabular}
    \end{adjustbox}
    \endgroup
\end{table}

\begin{figure}[!htbp]
    \centering
    \includegraphics[width=\textwidth]
    {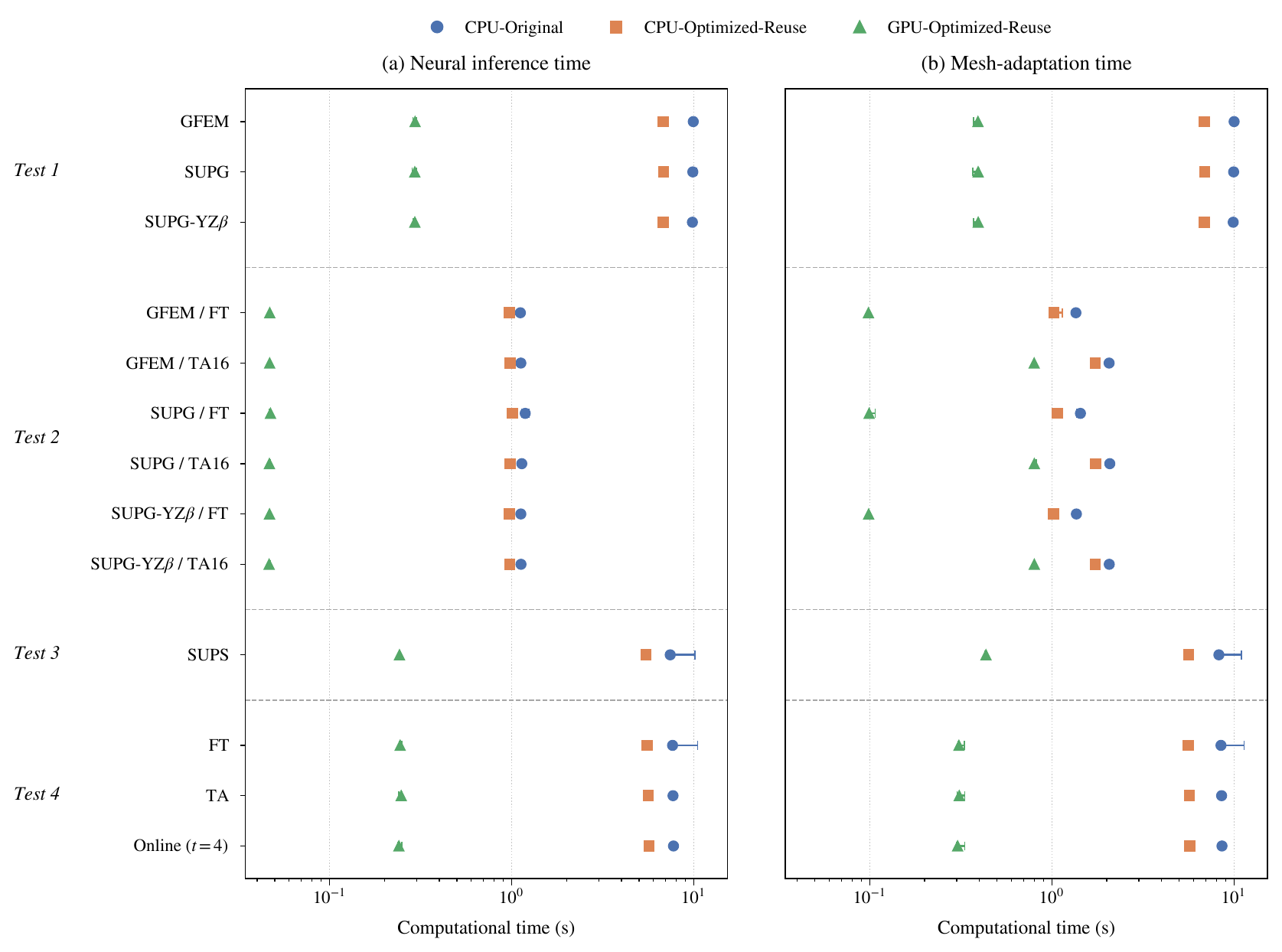}
    \caption{Comparison of (a) neural inference time
    and (b) mesh-adaptation time for the three UM2N
    implementations across the controlled timing
    configurations. }
    \label{fig:computational_efficiency}
\end{figure}
Figure~\ref{fig:computational_efficiency} provides
a visual comparison of the computational costs
and their measurement variability.
Markers represent the median values of five measurements, and horizontal error bars indicate the corresponding minimum
and maximum values. Warm-up runs are excluded.
For the online strategy in \textit{Test~4},
the representative adaptation state at $t=4$
is shown. It is clearly seen that the GPU-Optimized-Reuse implementation consistently
reduces both inference and mesh-adaptation times
across the investigated configurations.
The difference in adaptation times between the FT and
TA16 strategies in \textit{Test~2} reflects the relative
importance of monitor construction once neural inference
is accelerated.

\subsubsection{Overall computational cost}
\label{sec:overall_computational_cost}
For single-pass adaptation, the cumulative finite element
cost is given by
\begin{equation}
    t_{\mathrm{FEM}}=t_{\mathrm{orig}}+t_{\mathrm{moved}},
    \label{eq:cost_fem}
\end{equation}
where $t_{\mathrm{orig}}$ and $t_{\mathrm{moved}}$ denote
the computational costs of the original- and adapted-mesh
finite element solutions, respectively. The adaptation cost
is defined as
\begin{equation}
    t_{\mathrm{adapt}}=t_{\mathrm{monitor}}+t_{\mathrm{graph}}
    +t_{\mathrm{infer}}+t_{\mathrm{mesh}}+t_{\mathrm{transfer}}
    +t_{\mathrm{setup}},
    \label{eq:cost_adaptation}
\end{equation}
where the terms denote the costs of monitor construction,
graph preparation and device transfers, neural inference,
mesh processing and validation, inter-mesh solution transfer,
and solver reconstruction, respectively. The last two terms
are relevant to online adaptation.
For online adaptation, $t_{\mathrm{FEM}}$ represents the
cumulative finite element cost over the prescribed time
interval. The total accounted computational cost is
\begin{equation}
    t_{\mathrm{total}}=t_{\mathrm{FEM}}+t_{\mathrm{adapt}}.
    \label{eq:cost_total}
\end{equation}
The relative adaptation overhead and total cost ratio
are defined, respectively, as
\begin{equation}
    R_{\mathrm{adapt}}=100\frac{t_{\mathrm{adapt}}}
    {t_{\mathrm{orig}}}\%,
    \label{eq:cost_overhead}
\end{equation}
and
\begin{equation}
    R_{\mathrm{cost}}=\frac{t_{\mathrm{total}}}
    {t_{\mathrm{orig}}}.
    \label{eq:cost_ratio}
\end{equation}
The accounted computational costs are distinguished from
elapsed wall-clock times, which may also include diagnostic
evaluation and output.

Table~\ref{tab:stationary_controlled_cost} compares the
overall computational costs for the stationary benchmarks
(\textit{Tests~1 and 3}). All entries are medians of five measurements. Original denotes
the original-mesh finite element computation. The remaining
columns include mesh adaptation and both finite element
computations. MA-Iterative also includes the additional
PDE solves during mesh movement. Parenthesized values exclude
the independently measured mesh-creation costs. For \textit{Test~1}, the optimized
GPU implementation reduces the total computational cost
by factors of $7.7$--$17.2$ relative to CPU-Original.
Nevertheless, the total cost remains approximately
$3.2$--$6.0$ times that of the original-mesh computation.
For \textit{Test~3}, the total cost decreases from
$12.093$ to $4.111$~s, corresponding to $2.23$ times
the cost of the original-mesh computation.
\begin{table}[!htbp]
    \centering
    \caption{Total computational costs (in seconds)
for the stationary benchmarks.}
    \label{tab:stationary_controlled_cost}
    \begingroup
    \footnotesize
        \setlength{\tabcolsep}{0.8em}
    \renewcommand{\arraystretch}{1.2}
    \begin{adjustbox}{max width=\textwidth}
    \begin{tabular}{llrrrrrr}
        \toprule
        Test & Formulation & Original & CPU-Original & CPU-Optimized
        & GPU-Optimized & MA-Frozen & MA-Iterative \\
        \midrule
        \textit{Test 1} & GFEM & 0.099 & 10.206 & 7.052 & 0.592 & 10.256 (9.481) & 13.112 (12.358) \\
         & SUPG & 0.104 & 10.150 & 7.094 & 0.599 & 10.362 (9.612) & 13.624 (12.870) \\
         & SUPG-YZ$\beta$ & 0.448 & 10.922 & 7.898 & 1.426 & 11.670 (10.910) & 29.685 (28.930) \\
        \midrule
        \textit{Test 3} & SUPS & 1.846 & 12.093 & 9.313 & 4.111 & 11.460 (10.132) & 111.263 (86.834) \\
        \bottomrule
    \end{tabular}
    \end{adjustbox}
    \endgroup
\end{table}
The optimized GPU implementation also yields lower computational
costs than the two Monge--Amp\`ere implementations.
For \textit{Test~1}, the total computational costs range from
$10.256$ to $11.670$~s for MA-Frozen and from $13.112$ to
$29.685$~s for MA-Iterative, compared with $0.592$--$1.426$~s
for GPU-optimized UM2N. For \textit{Test~3}, MA-Frozen requires 11.460~s
and MA-Iterative 111.263~s, compared with 4.111~s
for GPU-optimized UM2N.
The high computational cost of MA-Iterative is largely
attributed to repeated finite element computations and
monitor updates during mesh movement.
Even when the independently measured mesh-creation costs
are excluded, both Monge--Amp\`ere implementations remain
computationally more expensive than GPU-optimized UM2N.
These comparisons, however, should be interpreted in view
of the different boundary treatments and the accuracy and
mesh quality obtained by each approach.

Table~\ref{tab:computational_cost} reports the computational
costs of the final optimized GPU runs for all four benchmarks.
For the stationary problems (\textit{Tests~1 and 3}),
the total cost ratios range from $3.08$ to $6.58$ for
\textit{Test~1}, while the corresponding ratio is $2.27$
for \textit{Test~3}. The relatively high cost ratios
in \textit{Test~1} are attributed to the low computational
cost of the original-mesh finite element solutions,
relative to which the adaptation cost is substantial.
For \textit{Test~2}, the FT and TA16 strategies require
two complete transient computations, resulting in total
cost ratios ranging from $2.01$ to $2.13$.
In both strategies, the adaptation cost is small relative
to the finite element cost.
For online adaptation, the total cost ratio is 1.34
for GFEM, with a space-time RMSE reduction of 35.8\%,
and 1.35 for SUPG, with a reduction of 30.3\%.
The adaptation cost is mainly associated with monitor
reconstruction and inter-mesh solution transfer, while
the cumulative inference time is approximately $0.70$~s
in both computations. 
A similar behavior is observed in
\textit{Test~4}, for which the FT and TA strategies yield
total cost ratios of approximately $2.01$, whereas the
corresponding ratio for online adaptation is $1.09$.
Monitor reconstruction and inter-mesh solution transfer
account for approximately $87\%$ of the online adaptation
cost, while the cumulative neural inference time is
approximately $3.99$~s.
\begin{table}[!htbp]
    \centering
    \caption{Computational costs (in seconds)
    for the final optimized GPU runs of the four benchmarks.}
    \label{tab:computational_cost}
    \begingroup
    \footnotesize
    \setlength{\tabcolsep}{0.8em}
    \renewcommand{\arraystretch}{1.2}
    \begin{adjustbox}{max width=\textwidth}
    \begin{tabular}{lllrrrrrr}
        \toprule
        Test & Formulation & Strategy
        & $t_{\mathrm{orig}}$
        & $t_{\mathrm{FEM}}$
        & $t_{\mathrm{adapt}}$
        & $t_{\mathrm{infer}}$
        & $t_{\mathrm{total}}$
        & $R_{\mathrm{cost}}$ \\
        \midrule

        \textit{Test 1} & GFEM & Hybrid
        & 0.158 & 0.260 & 0.779
        & 0.505 & 1.039 & 6.58 \\

        & SUPG & Hybrid
        & 0.120 & 0.223 & 0.358
        & 0.277 & 0.581 & 4.83 \\

        & SUPG-YZ$\beta$ & Hybrid
        & 0.452 & 1.020 & 0.372
        & 0.292 & 1.392 & 3.08 \\

        \midrule

        \textit{Test 2} & GFEM & FT
        & 64.297 & 129.185 & 0.467
        & 0.282 & 129.652 & 2.02 \\

        & & TA16
        & 64.297 & 129.559 & 0.916
        & 0.048 & 130.476 & 2.03 \\

        & & Online
        & 64.297 & 65.559 & 20.666
        & 0.701 & 86.224 & 1.34 \\

        \addlinespace

        & SUPG & FT
        & 94.705 & 200.317 & 0.110
        & 0.047 & 200.427 & 2.12 \\

        & & TA16
        & 94.705 & 200.832 & 0.814
        & 0.048 & 201.646 & 2.13 \\

        & & Online
        & 94.705 & 106.644 & 20.864
        & 0.702 & 127.507 & 1.35 \\

        \addlinespace

        & SUPG-YZ$\beta$ & FT
        & 278.674 & 559.862 & 0.116
        & 0.047 & 559.978 & 2.01 \\

        & & TA16
        & 278.674 & 572.502 & 0.816
        & 0.048 & 573.318 & 2.06 \\

        \midrule

        \textit{Test 3} & SUPS & Hybrid
        & 2.049 & 3.894 & 0.751
        & 0.363 & 4.645 & 2.27 \\

        \midrule

        \textit{Test 4} & SUPS & FT
        & 1237.857 & 2487.228 & 2.711
        & 0.441 & 2489.938 & 2.01 \\

        & & TA
        & 1237.857 & 2490.239 & 2.524
        & 0.250 & 2492.763 & 2.01 \\

        & & Online
        & 1237.857 & 1246.199 & 103.526
        & 3.990 & 1349.724 & 1.09 \\

        \bottomrule
    \end{tabular}
    \end{adjustbox}
    \endgroup
\end{table}

Overall, the total computational cost of the proposed
framework depends on the cost of the underlying finite
element computation and the adopted adaptation strategy.
While single-pass adaptation requires an additional
finite element computation on the adapted mesh, periodic
online adaptation avoids this recomputation at the expense
of repeated monitor construction and inter-mesh solution
transfer. Following GPU acceleration and mesh-topology
reuse, these latter operations constitute the dominant
cost components of online adaptation. The computational
efficiency of each adaptation strategy should therefore
be assessed jointly with solution accuracy, mesh quality,
and numerical robustness.

\section{Conclusions}
\label{sec:conclusions}
This study introduced a curvature- and stabilization-informed
neural mesh-adaptation framework for finite element computations
of convection-dominated transport and incompressible-flow problems.
The proposed approach retains the finite element method as the
underlying physical solver and employs a publicly available
pretrained UM2N model exclusively as an $r$-adaptive mesh-movement
operator. The hybrid indicator combines recovered solution curvature
with the YZ$\beta$ shock-capturing parameter for transport problems
and with the PSPG-weighted momentum and LSIC-weighted
incompressibility residuals for incompressible flows. The same
pretrained network is employed in a strictly zero-shot setting,
without problem-specific retraining or fine-tuning, while preserving
the original mesh connectivity, boundary-vertex coordinates,
and number of discrete unknowns.

For the stationary convection-diffusion and transient viscous
Burgers benchmarks, the global RMSE reductions obtained with the
UM2N/SUPG computations were approximately $62.1\%$ and $57.8\%$,
respectively, with the latter evaluated at the final time using
final-time adaptation. The corresponding reductions for the
SUPG-YZ$\beta$ computations are $23.7\%$ and $19.7\%$.
Unlike final-time adaptation, the time-aggregated strategy reduces
the space-time RMSE for all three finite element formulations in
the Burgers benchmark. Online adaptation yields further reductions,
with space-time RMSE values decreasing by $35.8\%$ and $30.3\%$
relative to the original-mesh GFEM and SUPG computations,
respectively. However, the online SUPG-YZ$\beta$ computation failed to converge within the prescribed nonlinear iteration limit at
time step $45$, despite the geometric validity of the adapted mesh.

In the stationary incompressible-flow problem,
the hybrid UM2N/SUPS configuration reduces the
global velocity and pressure RMSE values by
28.06\% and 4.35\%, respectively, while the
boundary-layer velocity RMSE and the discrete
continuity residual norm decrease by 27.96\%
and 30.90\%, respectively.
The original-mesh GFEM computation exhibits severe pressure errors
despite algebraic convergence, illustrating the need for
stabilization in equal-order velocity--pressure approximations.
All three indicator configurations improve the global velocity and
pressure RMSE values relative to the original-mesh SUPS computation.
The stabilization-only indicator yields the lowest composite
objective, whereas the hybrid indicator provides the highest
minimum element quality among the three adapted meshes.
The sensitivity investigations across the benchmarks illustrate
an accuracy--mesh-quality trade-off and support the adoption of
a common hybrid parameter configuration
$(\omega,\alpha,\tilde{p})=(0.25,2,0.30)$,
without establishing a universally optimal choice.

For the unsteady cylinder-flow benchmark, final-time adaptation
reduces the relative error in the maximum surface-based drag
coefficient from $2.2484\%$ to $0.0351\%$.
Online adaptation yields the lowest relative errors in the maximum
lift coefficient for both the volume and surface evaluations,
and reduces the temporal RMS and maximum continuity residual norms by
approximately $10.87\%$ and $10.73\%$, respectively.
Nevertheless, no adaptation strategy consistently
improves all force, pressure, and continuity residual
diagnostics.

The comparisons with classical Monge--Amp\`ere mesh adaptation
show that the relative accuracy depends on the finite element
formulation and error measure. The successful sliding-boundary
Monge--Amp\`ere computations generally provide competitive
solution accuracy and, in the stationary benchmarks, higher minimum
element qualities than the corresponding hybrid UM2N computations.
However, the tested classical procedures require substantially
more computational time than the optimized neural approach in
the controlled stationary-problem experiments. In particular,
repeated physical PDE solves increase the cost of the iterative
Monge--Amp\`ere procedure. These comparisons must be interpreted
in view of the differing boundary-vertex constraints and the
incomplete classical computations in the transient Burgers benchmark.
No converged classical comparison is available for the cylinder-flow
benchmark.
Memory-efficient inference and mesh-topology reuse
substantially reduced the computational cost of neural
mesh movement, yielding approximately 24--34-fold
inference speedups over the original
single-threaded CPU implementation. For the cylinder-flow
benchmark, online adaptation reduces the temporal RMS
continuity residual norm by 10.87\% at an additional
accounted computational cost of approximately 9.04\%.

Local stabilization-related quantities provide useful
information for pretrained neural mesh movement, either
independently or in combination with recovered solution
curvature. Neural $r$-adaptation should be interpreted
as a redistribution of a fixed spatial-resolution budget rather
than as a mechanism expected to improve every diagnostic uniformly.
Its effectiveness must therefore be assessed jointly in terms of
accuracy, mesh quality, robustness, and computational cost.

Several directions remain for future investigation. The adaptation
frequency and triggering criterion for transient problems could be
selected dynamically from the evolving solution rather than prescribed
a priori. Inter-mesh solution transfer may introduce additional
numerical errors during online adaptation. Similarly, the monitor parameters $\omega$, $\alpha$, and
$\tilde{p}$ could be determined adaptively. Further investigations
should address robust and efficient inter-mesh solution transfer,
monitor reconstruction, scalability to larger discretizations, and
comparisons with additional classical adaptation methods under more
closely matched geometric constraints.
More extensive assessments on irregular geometries, strongly
separated flow features, and compressible-flow configurations would
help establish the range of problems for which zero-shot neural mesh
redistribution is effective. Finally, extension to three-dimensional
mesh movement will require a pretrained model whose architecture and
training data explicitly support three-dimensional spatial coordinates.

		\section*{Author declarations}
		\subsection*{CRediT authorship contribution statement}
		\textbf{SC:} Conceptualization; Formal analysis; Investigation; Methodology; Software; Validation; Visualization;  Writing - original draft; Writing - review \& editing. 
		\textbf{BEA:} Conceptualization; Formal analysis; Investigation; Methodology; Software; Validation; Writing - review \& editing.
		
		\subsection*{Conflict of interest}
		The authors have no conflicts to disclose.
		
		\subsection*{Acknowledgment}
        The first author gratefully acknowledges partial financial
        support from the Scientific and Technological Research
        Council of T\"urkiye (T\"UB\.ITAK) under Grant No. 225M468, as well as financial support for visiting Uppsala University under the 2219 International Postdoctoral Research Fellowship Program (Grant No. 1059B192501709).

		\bibliographystyle{elsarticle-num-names}
		\bibliography{myBiblio}
		
	\end{document}